\documentclass[camera,letterpaper,nomarginnotes,nonarrowgutter]{jpaper}

\usepackage{graphicx}
\usepackage{textcomp}
\usepackage{enumitem}

\usepackage{rotating}
\usepackage{pdflscape}

\usepackage{amssymb}
\usepackage{siunitx}
\usepackage{multirow}
\usepackage{glossaries}
\usepackage{adjustbox}
\usepackage{tablefootnote}
\usepackage{subcaption}
\usepackage{setspace}
\usepackage{balance}
\usepackage{datetime}
\usepackage{dblfloatfix}
\usepackage[utf8]{inputenc}
\usepackage{dsfont}

\usepackage{fvextra}

\usepackage{lipsum}
\usepackage{makecell}

\usepackage[table]{xcolor}
\usepackage{marginnote, soul}
\usepackage{xspace}
\usepackage{tabularx}

\usepackage[bottom,hang,flushmargin]{footmisc}

\usepackage[most]{tcolorbox}
\usepackage{pifont}

\usepackage[sort,compress]{cite}
\usepackage{booktabs} %

\usepackage{algorithm}
\usepackage{algpseudocode}

\usepackage{soul,xcolor}  %

\usepackage{fancyhdr}
\usepackage{mathtools}

\usepackage{xurl}

\definecolor{citeblue}{HTML}{1A56DB}    %
\definecolor{refmaroon}{HTML}{800000}   %
\definecolor{urlmagenta}{HTML}{A21CAF}  %
\usepackage[bookmarks=true,breaklinks=true,colorlinks=true,
  citecolor=citeblue,linkcolor=refmaroon,urlcolor=urlmagenta]{hyperref}

\usepackage[colorinlistoftodos,prependcaption,textsize=scriptsize]{todonotes}

\usepackage{tikz}
\definecolor{darkspringgreen}{rgb}{0.09, 0.45, 0.27}
\definecolor{denim}{rgb}{0.08, 0.38, 0.74}
\definecolor{darkolivegreen}{rgb}{0.33, 0.42, 0.18}
\definecolor{tangerine}{rgb}{0.95, 0.52, 0.0}
\definecolor{mahogany}{rgb}{0.75, 0.25, 0.0}
\definecolor{coolblack}{rgb}{0.0, 0.18, 0.39}
\definecolor{yellow}{rgb}{1.1, 0.85, 0.1}
\definecolor{darkblue}{rgb}{0.0, 0.0, 0.7} %
\definecolor{lightmahogany}{rgb}{0.87, 0.45, 0.33}
\definecolor{cerulean}{rgb}{0.0, 0.48, 0.65}
\definecolor{violet}{rgb}{0.56, 0.0, 1.0}
\definecolor{lightorange}{rgb}{1.0, 0.9, 0.8}
\definecolor{seagreen}{rgb}{0.7, 0.9, 0.85}
\definecolor{skyblue}{rgb}{0.24, 0.6, 0.85}

\definecolor{darkspringgreen}{rgb}{0.09,0.45,0.27}
\definecolor{denim}{rgb}{0.08,0.38,0.74}
\definecolor{darkolivegreen}{rgb}{0.33,0.42,0.18}
\definecolor{tangerine}{rgb}{0.95,0.52,0.00}
\definecolor{mahogany}{rgb}{0.75,0.25,0.00}
\definecolor{uglyyellow}{rgb}{0.99,0.93,0.00}
\definecolor{nbs}{rgb}{0.8, 0.25, 0.33}
\definecolor{CheckGreen}{HTML}{8CB369}
\definecolor{ArithUnits}{HTML}{DDD6FE}
\definecolor{csprng}{HTML}{BFDBFE}
\definecolor{lightorange}{HTML}{FED7AA}
\definecolor{lightblue}{HTML}{A5F3FC}
\definecolor{lightgreen}{HTML}{BBF7D0}
\definecolor{cuteyellow}{HTML}{FEF08A}
\definecolor{darkbrown}{HTML}{6a4c93}
\definecolor{darkpink}{HTML}{dd2d4a}
\definecolor{goodgreen}{HTML}{006d77}
\definecolor{cadmiumgreen}{rgb}{0.0, 0.42, 0.24}
\definecolor{chocolate}{rgb}{0.92, 0.41, 0.12}
\definecolor{burgundy}{rgb}{0.5, 0.0, 0.13}
\definecolor{darkmagenta}{rgb}{0.55, 0.0, 0.55}
\definecolor{darkblue}{rgb}{0.0, 0.5, 1.0}
\definecolor{lavender}{RGB}{150, 120, 190}
\definecolor{lightred}{HTML}{FFCED0}

\newif\ifshowcomments
\showcommentstrue   %

\ifshowcomments
  \newcommand{\agycomment}[1]{%
    \todo[size=\scriptsize,
      linecolor=black,
      bordercolor=black,
      backgroundcolor=white]{\scriptsize\textcolor{red}{\textbf{@gy:} #1}}}
\else
  \newcommand{\agycomment}[1]{}
\fi

\ifshowcomments
  \newcommand{\mkcomment}[1]{%
    \todo[size=\scriptsize,
      linecolor=black,
      bordercolor=black,
      backgroundcolor=white]{\scriptsize\textcolor{blue}{\textbf{@mk:} #1}}}
\else
  \newcommand{\mkcomment}[1]{}
\fi

\newcommand{\pw}[1]{\textcolor{black}{#1}}
\newcommand{\hghpca}[1]{\textcolor{black}{#1}}
\newcommand{\mkc}[1]{\textcolor{black}{#1}} %
\definecolor{hgcgreen}{rgb}{0.0, 0.55, 0.42}
\newcommand{\hgc}[1]{\textcolor{black}{#1}}
\definecolor{absred}{rgb}{0.60, 0.05, 0.15}
\newcommand{\abs}[1]{\textcolor{black}{#1}} %
\definecolor{shortenviolet}{rgb}{0.45, 0.15, 0.70}
\newcommand{\shorten}[1]{\textcolor{black}{#1}} %
\definecolor{fixcyan}{rgb}{0.0, 0.42, 0.58}
\newcommand{\fix}[1]{\textcolor{black}{#1}} %

\newcommand{\agy}[1]{\textcolor{black}{#1}}

\definecolor{lightpink}{rgb}{1.0, 0.9, 0.95}
\definecolor{lightgray}{rgb}{0.83, 0.83, 0.83}
\definecolor{lightgreen}{rgb}{0.8, 1.0, 0.8}
\definecolor{lightred}{rgb}{1,0.85,0.85}
\definecolor{lightblue}{rgb}{0.85, 0.92, 1}

\renewcommand{\footnoterule}{%
  \kern-3pt
  \hrule width 0.4\columnwidth height 0.4pt
  \kern 2.6pt
}

\makeatletter
\@ifundefined{algrenewcommand}{}{%
  \algrenewcommand{\algorithmiccomment}[1]{\hfill\textcolor{darkgreen}{\# #1}}%
}
\makeatother

\DeclareRobustCommand*\circled[1]{\tikz[baseline=(char.base)]{\node[shape=circle,fill,inner sep=0.4pt] (char) {\fontsize{8.5pt}{8.5pt}\selectfont\textcolor{white}{#1}};}}

\DeclareRobustCommand*\circledd[1]{%
  \tikz[baseline=(char.base)]{
    \node[shape=circle,fill,inner sep=0.2pt,minimum size=9.5pt] (char) {\fontsize{7.5pt}{7.5pt}\selectfont \textcolor{white}{#1}};
  }%
}

\DeclareRobustCommand*\circleddcolor[1]{\tikz[baseline=(char.base)]{
    \node[shape=circle, draw=black, fill=white, line width=0.4pt, inner sep=0.4pt, minimum size=8.5pt] (char) {\fontsize{8.5pt}{8.5pt}\selectfont\bfseries#1};
}}

\newcommand{\mkl}[1]{\textcolor{black}{#1}}

\newcommand{\mkcr}[1]{\textcolor{black}{#1}}

\newcommand{\mkrev}[1]{\textcolor{black}{#1}}

\definecolor{hs}{rgb}{0.529, 0.298, 0.384}
\newcommand{\hs}[1]{\textcolor{black}{#1}}

\sethlcolor{lightblue}

\usepackage{chngcntr}
\usepackage{caption}

\newcommand{\tklbl}{Key Takeaway}
\newcounter{take}
\newcommand\takeaway[1]{%
    \refstepcounter{take} %
    \noindent %
    \colorbox{cyan!20}{\textbf{\tklbl{} \thetake. }} %
    \textit{#1}\par\medskip %
}

\newcounter{fea}
\definecolor{darkgreen}{rgb}{0.0, 0.7, 0.0} %

\newcolumntype{Y}{>{\centering\arraybackslash}X}
\usepackage{tikz}

\newcommand{\squishlist}{
 \begin{list}{$\circ$}
  { \setlength{\itemsep}{0pt}
     \setlength{\parsep}{0pt}
     \setlength{\topsep}{3pt}
     \setlength{\partopsep}{0pt}
     \setlength{\leftmargin}{1em}
     \setlength{\labelwidth}{1em}
     \setlength{\labelsep}{0.5em} } }

\newcommand{\squishend}{
  \end{list}  }

\usepackage{blindtext,graphicx}
\usepackage[absolute]{textpos}

\usepackage{datetime}

\newcommand{\mksnp}[1]{\textcolor{black}{#1}}

\definecolor{fbblue}{rgb}{0.0, 0.35, 0.80}
\newcommand{\mkfb}[1]{\textcolor{black}{#1}}

\definecolor{revblue}{RGB}{0,0,0}
\definecolor{purple}{RGB}{0,0,0}
\makeatletter
\DeclareRobustCommand{\mkrev}[1]{{\color{revblue}%
  \let\mkfb\@firstofone\let\mksnp\@firstofone\let\mkc\@firstofone\let\hgc\@firstofone%
  \let\abs\@firstofone\let\shorten\@firstofone\let\fix\@firstofone\let\agy\@firstofone%
  \let\mkl\@firstofone\let\pw\@firstofone\let\hghpca\@firstofone#1}}
\makeatother

\newtcolorbox{summarybox}{enhanced, colback=orange!8, colframe=orange!75!black, boxrule=0.6pt,
  arc=2mm, left=3pt, right=3pt, top=2pt, bottom=2pt, before skip=4pt, after skip=4pt}

\input{HEcategories}

\providecommand{\keysGRAPH}{li2020ordering,danisch2018listing,kaushik2021gretch,besta2021graphminesuite,yan2019alleviating,basak2019analysis,qiu2018real,harshvardhan.pact14,tian.vldb13,nguyen2013lightweight,beamer-SC-2012,low.vldb12,hong.asplos12,kyrola2012graphchi,gonzalez.osdi12,luo2010effective,malewicz.sigmod10,ligra}
\providecommand{\citeGRAPH}{\expandafter\cite\expandafter{\keysGRAPH}}

\providecommand{\keysCKKS}{ebel2025orion,kim2025anaheim,bae2024bootstrapping,bts22,craterlake22,ark22,lu2021pegasus,f1_21,cheon2017homomorphic,ozcan2024heongpu,drucker2024bleach,Jung21CKKS100x,mouchet2020lattigo,boura2020chimera,ding2026apache,TensorFHEPlus25TC,fan2025fast,park2025fhendi,alexandru2025general,jayashankar2025cinnamon,WarpDrive25HPCA,Neo25ISCA,WPC25CCS,CHKS25SHIP,Grafting25CCS,cheon2024dacapo,BKSS24DiscreteCKKS,Trinity24MICRO,Alchemist24DAC,KSS24BFVBootCKKS,NeuJeans23CRYPTO,agrawal2023fab,sharp23,TensorFHE23HPCA,Shen23CARM,poseidon23,MAD23,HERMES23CRYPTO,CHKKS18Bootstrap,CHKKS18FullRNS,Bossuat21EUROCRYPT,lee2021high,Bae22MetaBTS}
\providecommand{\citeCKKS}{\expandafter\cite\expandafter{\keysCKKS}}

\providecommand{\keysTFHE}{nam2025affinity,bon2024optimized,liu2023amortized,lu2021pegasus,chillotti2021improved,bourse2018fast,chillotti2017faster,chillotti2016faster,ducasfhew,aziz2024secure,stoian2023deep,chillotti2021programmable,chillotti2020tfhe,boura2020chimera,sanyal2018tapas,micciancio2018ring,ding2026apache,MNEMOS26ISCA,TFHEAutomorphBoot25ASIACRYPT,Trinity24MICRO,Alchemist24DAC,NTRU4ms24TCHES,LMK23EfficientFHEWBoot,XZDDF23FastBlindRot,LMP22LargePrecSign,CGGI20TFHE,MP21BootstrappingFHEW,chillotti2020concrete}
\providecommand{\citeTFHE}{\expandafter\cite\expandafter{\keysTFHE}}

\providecommand{\keysDBANALYTICS}{nambiar2006making,chan1998bitmap,wu-icde-1998,oneil-ideas-2007,shao2007bitmap,hsieh2018focus,huang2020tidb,ankerdb,goodwin-SIGIR-2017,lee2017parallel,htap-survey,batchdb,peloton,pelkonen2015gorilla,sql-htap,lahiri2015oracle,li-vldb-2014,wu2014q100,yustaring,kocberber2013meet,li-sigmod-2013,le2012memory,Teubner:2013:MHJ:2510649.2511320,wu2013navigating,ChungDL13,sap-hana-evolution,balkesen2013multi,stonebraker2013bigdata,RDD,labrinidis2012challenges,hyper,Abadi_2009,bloom1970space,boncz.1999,ailamaki1999dbmss,wu2009fastbit,idreos2012monetdb}
\providecommand{\citeDBANALYTICS}{\expandafter\cite\expandafter{\keysDBANALYTICS}}

\providecommand{\keysGENOMICS}{cali-micro-2020,ghiasi2026sage,firtina2024rawhash2,alonso2024bimsa,bingol2024gatekeeper,mutlu2023accelerating,lindegger2023scrooge,cali2022segram,alser2020accelerating,firtina2024aphmm,marco2023optimal,doblas2023gmx,alser2019shouji,alser-bioinformatics-2017,xin.oss.bioinformatics15,xin-bioinformatics-2015,firtina2024rawsamble,eris2025rawbench,lindegger2024rawalign,firtina2023rawhash,hanhan2022edam,marco2021fast,lou2020helix,chen2020parc,alser2022molecules,lindegger2022algorithmic,cavlak2024targetcall,singh2024rubicon,rautiainen2019bit,li2018minimap2,turakhia2018darwin,fujiki2018genax,li2009fast,altschul-jmb-1990,Needleman1970Ageneral,alser2021technology}
\providecommand{\citeGENOMICS}{\expandafter\cite\expandafter{\keysGENOMICS}}

\providecommand{\keysCRYPTO}{kipnis1999cryptAnalysis,canteaut2005symmetric,daemen1999aes,kim-hpca-2018,devadas2022designing,hellman2002overview,paillier1999public,rivest1978method,barrett1987implementing,elgamal1985public}
\providecommand{\citeCRYPTO}{\expandafter\cite\expandafter{\keysCRYPTO}}

\providecommand{\keysPIMDATAMOVE}{mutlu2023dac,mutlu.nsfpim20,gholami2020ai,mutlu2019enabling,boroumand.asplos18,mutlu2025memory,mutlu2024memory,ghiasi2022alp,devic2022pim,mutlu2021intelligent,tang.micro17,wang.micro2016,balasubramonian-micro-2014,weinberg2005quantifying,saulsbury1996missing,jino1978magnetic,wulf1995hitting,ghose2019processing,mutlu2019processing,ghose2022road,Kim2018HowMC}
\providecommand{\citePIMDATAMOVE}{\expandafter\cite\expandafter{\keysPIMDATAMOVE}}

\providecommand{\keysHEFOUND}{cheon2017homomorphic,chillotti2016faster,ducasfhew,Brakerski12ScaleInv,lpr10,Regev09LWE,chillotti2020tfhe,boura2020chimera,bgv12,cryptoeprint:2024/1587,mankali2025glitchfhe,KimPolyakovZucca21,lyubashevsky2013toolkit,GSW13,GHS12AES,gentry2011implementing,BV11LWEFHE,BV11RLWE,DGHV10,gentry09,aharonov2005lattice,bossuat2024security,RAD78PrivacyHomo,Marcolla22Survey,AAUC18Survey,Peikert16Decade}
\providecommand{\citeHEFOUND}{\expandafter\cite\expandafter{\keysHEFOUND}}

\providecommand{\keysPIMPNM}{gomez2022benchmarking,singh2021fpga,wang2024ndsearch,park2024lpddr,li2024stream,ham2024low,schwedock2024leviathan,tianndpbridge2024,seo2024ianus,wang2023affinity,zhou2023dimm,eggermann202316,orenes2023dalorex,boroum2019conda,ahn2015scalable,ahn2015pim,denzler2021casper,niu2022isscc,ke2021near,kim2022aquabolt,lee20221ynm,feng2022menda,lee2021hardware,kwon202125,asgarifafnir,park2021trim,sun2021abc,sadredini2021sunder,gu2020ipim,newtonpim,oliveira2021anew,rezaei2020nom,jang2019charon,huang2019active,zhang2018minnow,drumond-isca-2017,patterson-ieeemicro-1997,kogge1994,gokhale1995processing,devaux2019true,kwon2022system,kim2021aquabolt,impica,oskin1998active,gao2016hrl,kim2016isca,asghari2016chameleon}
\providecommand{\citePIMPNM}{\expandafter\cite\expandafter{\keysPIMPNM}}

\providecommand{\keysPIMPUM}{yuksel2024simultaneous,olgun2022pidram,mutlu2024memory,oliveira2024mimdram,yuksel2024functionally,hajinazar2021simdram,orosa2021codic,seshadri-micro-2017,GS-DRAM,seshadri-micro-2013,gao2022fracdram,rohbani-dac-2022,lee20223d,zahedi2022system,wan2022compute,jung2022crossbar,zhang2021max,truong-micro-2021,lin-vlsidat-2021,huang2021mixed,leitersdorf2021efficient,jain2020rxnn,kim2021colonnade,caminal2021cape,yuan2021forms,wen2020ckfo,lenjani_fulcrum_2020,xin-hpca-2020,ramanathan-micro-2020,wang-micro-2020,kim2020mvid,ankit2020panther,zha2020hyper,su202015,luo2020accelerating,luo2020benchmark,jiang2020c3sram,imani2020dual,jia2020programmable,challapalle2020gaas,angizi2019mrima,ankit2019puma,gao-micro-2019,fujiki-isca-2019,imani2019floatpim,deng-dac-2018,song2018graphr,fujiki-asplos-2018,eckert-isca-2018,angizi2018pima,li2018scope,li-micro-2017,aga-hpca-2017,song2017pipelayer,li-dac-2016,Shafiee-isca-2016,ping-isca-2016,gao2016draf,xin2019rocdrambased,borghetti2010memristive,kvatinsky2014imply,de2025proteus,leitersdorf2023aritpim,seshadri2017simple,seshadri-ieeecal-2015,ma20232,garzon20234,stone-tc-1970,kautz-tc-1969,angizi2019redram}
\providecommand{\citePIMPUM}{\expandafter\cite\expandafter{\keysPIMPUM}}

\providecommand{\keysHEACCEL}{ciphermatch25,nam2025affinity,kim2025anaheim,gupta2023evaluating,bts22,craterlake22,ark22,gupta2021accelerating,f1_21,zhou2025fhemem,ozcan2024heongpu,mwaisela2024evaluating,Jung21CKKS100x,ding2026apache,Falcon26ASPLOS,MNEMOS26ISCA,HierarchicalGPUFHE26ISCA,NTPFPGA26HPCA,Libra26Security,TensorFHEPlus25TC,BitwiseNTT26TCAD,BarrettMult25TCAD,fan2025fast,park2025fhendi,jayashankar2025cinnamon,WarpDrive25HPCA,Neo25ISCA,HAWK25MICRO,AllMod25DAC,chen2024hmc,Trinity24MICRO,Alchemist24DAC,agrawal2023fab,pal2023fully,sharp23,poseidonndp24,TensorFHE23HPCA,Shen23CARM,poseidon23,FxHENN23HPCA,MAD23,basalisc23,bpntt,park2023ntt,barik2026long,reagen2021cheetah,HEAX20,gupta2022memfhe,SoKFHEAccel24,dramaton,hexl,wang2012accelerating}
\providecommand{\citeHEACCEL}{\expandafter\cite\expandafter{\keysHEACCEL}}

\providecommand{\keysSTORISP}{flashcosmos22,AresFlash24,parabit21,ghiasi2026grains,Chen2025REIS,ghiasi2024megis,ghiasi2022genstore,Park_ASPLOS2025,kim2025crossbit,lee2025aif,mahapatra2025rag,pan2024instattention,wong2025anvil,lincoln-hpca,jang2024smart,gouk2024dockerssd,kang2024isp,wang2024beacongnn,chen2024search_tcad,leepresto2024,mahapatra2024storage,Duffy_PVLDB2023,Kim_HPCA2023,li2023ecssd,yang2023lambda,li2023optimizing,ghiasi2026enabling,Soysal2025MARS,Lee_ISCA2022,Liang_DAC2022,hu2022ice,kang-tc-2021,kang-micro-2021,kim-fast-2021,park2021sas,Matam_ISCA2019,mailthody2019deepstore,jun-isca-2018,koo2017summarizer,lee2017extrav,istvan2017caribou,gu2016biscuit,jo-vldb-2016,jun2015bluedbm,seshadri2014willow,do-sigmod-2013,tiwari-fast-2013,acharya-asplos-1998,keeton-sigmod-1998,riedel-vldb-1998,lee2020smartssd,insider19,barbalace2021computational}
\providecommand{\citeSTORISP}{\expandafter\cite\expandafter{\keysSTORISP}}

\providecommand{\keysBFV}{ciphermatch25,gupta2023evaluating,iz21,chen2018homomorphic,juvekar2018gazelle,chen2017fast,Brakerski12ScaleInv,ozcan2024heongpu,wibawa2022bfv,mouchet2020lattigo,boura2020chimera,halevi2019improved,bajard2016full,RelaxedFuncBootBGV24,KSS24BFVBootCKKS,Shen23CARM,GIKV23PolyModBoot,KimPolyakovZucca21,chen2019efficient,RoyTuran19HPCA,roy2018hepcloud,Badawi18GPUFV,SlotCoeffBGVBFV24,ozcan2023homomorphic,GV23BGVBootRevisited,kabra2026hulk}
\providecommand{\citeBFV}{\expandafter\cite\expandafter{\keysBFV}}

\providecommand{\keysPIMDATAMOVE}{boroumand.asplos18,mutlu2019processing,ghiasi2022alp,mutlu2019enabling,alsop2024pim,devic2022pim,ghose2019processing,mckee2004reflections,mutlu2024memory,mutlu2025memory,wang.micro2016,asifuzzaman2023survey,balasubramonian-micro-2014,singh2018review,mutlu2021intelligent,nair2015evolution,pandiyan2014,jino1978magnetic,wilkes.can01,shaw1981non,loh2013processing,wulf1995hitting,zhang2013new,mutlu.nsfpim20,wen2017rebooting,ivanov2021data,mutlu2023dac,ghose2022road,weinberg2005quantifying,kestor.iiswc2013,chishti2019memory,gholami2020ai,clapp.2015,tang.micro17,saulsbury1996missing,sites1996,Kim2018HowMC}
\providecommand{\citePIMDATAMOVE}{\expandafter\cite\expandafter{\keysPIMDATAMOVE}}

\providecommand{\keysPIMPUM}{ankit2019puma,de2025proteus,deng-dac-2018,gao-micro-2019,gao2022fracdram,hajinazar2021simdram,leitersdorf2023aritpim,lenjani_fulcrum_2020,li-dac-2016,li-micro-2017,oliveira2024mimdram,seshadri-ieeecal-2015,seshadri-micro-2013,seshadri-micro-2017,song2018graphr,xin-hpca-2020,yuksel2024functionally,zhang2021max,aga-hpca-2017,fujiki-isca-2019,fujiki-asplos-2018,eckert-isca-2018,ramanathan-micro-2020,han-ieeetcas-2019,bayat-ieeetnnls-2017,kang-jproc-2020,angstadt-micro-2018,Shafiee-isca-2016,imani2019floatpim,truong-micro-2021,ali-tcas-2019,wang-micro-2020,zhang-jssc-2017,lin-vlsidat-2021,alhawaj-iscas-2020,rohbani-dac-2022,ping-isca-2016,kautz-tc-1969,stone-tc-1970,deng2019lacc,gao2016draf,marinella2018multiscale,xi2020memory,zheng2016tcam,elliott1999computational,kim2020mvid,sun2020one,8645905,cho2020mcdram,shin2018mcdram,jain2018computing,feinberg2018enabling,prezioso2015training,alves2015reconfigurable,alves2015opportunities,kvatinsky2014imply,ankit2020panther,hasan2017fast,hamdioui2015memristor,xie2015fast,hamdioui2017myth,yu2018memristive,gaillardon2016plim,angizi2018cmp,elliott1992computational,GS-DRAM,saikia2019k,morad.taco15,kang.icassp14,zha2020hyper,ambrosi2018hardware,huang2021mixed,cheng2018time,jiang2019cimat,su202015,li20203d,luo2020accelerating,luo2020benchmark,levy.microelec14,seshadri2017simple,truong2022adapting,leitersdorf2021efficient,li2018scope,sutradhar2021look,wang20211t2c,slesazeck20192tnc,ma20232,lee20223d,sutradhar2020ppim,orosa2021codic,si2019dual,long2018reram,bhattacharjee2017revamp,angizi2018pima,jain2020rxnn,liu2014reduction,charan2020accurate,long2019design,liu2015vortex,klachko2019improving,chen2017accelerator,zahedi2022system,jeloka201628,jiang2020c3sram,kim2021colonnade,agrawal2018x,kang2018multi,kvatinsky.tcasii14,lin2022all,jain2017computing,kang2017memory,kvatinsky.iccd11,zhou2022flexidram,burr2015large,chen2015optimized,kim2015reconfigurable,vadivel2020tdo,CASES_MVX,vieira2021compute,imani2020dual,xia2016switched,song2017pipelayer,yavits2014resistive,fan2016lowpower,siegl2016datacentric,angizi2017design,angizi2017energy,angizi2017rimpa,fan2017inmemory,he2017exploring,he2017leveraging,parveen2017hybrid,parveen2017lowpower,gao2018adesign,parveen2018hielm,parveen2018imcs2,rakin2018pimtgan,angizi2019redram,shin2019indram,xin2019rocdrambased,caminal2021cape,garzon20234,morad2016resistive,wu2022dramcam_generalpurpose,borghetti2010memristive,li2013memristor,holmes1993use,hu2012hardware,alibart2012high,jeong2017parasitic,lee2019exploring,ielmini2018memory,linn2012beyond,wan2022compute,jung2022crossbar,sebastian2020memory,cai2019fully,le202364,joshi2020accurate,li2019long,valavi201964,le2018mixed,yang2019sparse,jia2020programmable,tang2017binary,yuan2021forms,wen2020ckfo,wen2019memristor,chou2019cascade,feinberg2018making,challapalle2020gaas,angizi2019mrima,wang2018snrram,zhu2019configurable,yang2020retransformer,gao2016demonstration,tang2017aepe,xia2017fault,huang2017highly,cheng2017time,bojnordi2016memristive,chen2018regan,cai2018training,mao2018lergan,nag2018newton,yao2017face,hu2016dot,lehtonen2009stateful,kim2011field,lehtonen2012applications,mahmoudi2013implication,kim2019single,xie2017scouting}
\providecommand{\citePIMPUM}{\expandafter\cite\expandafter{\keysPIMPUM}}

\providecommand{\keysPIMPNM}{wang2024ndsearch,ahn2015scalable,ahn2015pim,doty1980magnetic,gao2016hrl,gokhale1995processing,kang1999flexram,nider2020processing,oskin1998active,patterson-ieeemicro-1997,pugsley2014ndc,singh2021fpga,drumond-isca-2017,farmahini-hpca-2015,tang-aspdac-2017,devaux2019true,niu2022isscc,ke2021near,lee2021hardware,kwon202125,draper2002architecture,farmahini2014drama,yitbarek2016exploring,kim2021aquabolt,kim2022aquabolt,kwon2022system,gu2020ipim,asgarifafnir,denzler2021casper,kim2016isca,park2021trim,nair2015active,gokhale2015rearr,lloyd2018dse,rodrigues2016scattergather,lloyd2015memory,zhu2013,akin2015,kogge1994,jeon2017hmc,kaxiras.1997,jeddeloh2012hybrid,Mai:2000:SMM:339647.339673,akin2014hamlet,hassan.memsys15,asghari2016chameleon,sun2021abc,newtonpim,lee20221ynm,kim1999assessing,gebis2000trends,wang2023affinity,NIM,lim2017triple,HIVE,jang2019charon,smc_sim,santos2018processing,rezaei2020nom,impica,park2024lpddr,azarkhish2016logic,HughesA05,hsieh.tr16,Asghari-Moghaddam_2016,huang2019active,kersey2017lightweight,sim2022computational,de2018design,guo2014wondp,eckert.wondp14,zhou2023dimm,sadredini2021sunder,kim2015understanding,zhang2018minnow,li2024stream,chen2024bridge,feng2022menda,hall1999mapping,ham2024low,schwedock2024leviathan,IRAM_WML_1997,LiM_3D_FFT_MM,eggermann202316,orenes2023dalorex,kim2017heterogeneous,hong2016accelerating,baskaran2020decentralized,azarkhish2016design,akin2019case,nai2015instruction,tianndpbridge2024,seo2024ianus,fromm1997theenergy,pawlowski2011hybrid,agrawal2017amanycore,boroum2019conda,oliveira2021anew}
\providecommand{\citePIMPNM}{\expandafter\cite\expandafter{\keysPIMPNM}}

\providecommand{\keysPIMSYSTEMS}{ahmed2019compiler,boroumand2019conda,chen2022offload,hadidi2017cairo,hsieh.isca16,jiang20243,kim2017toward,maity2024coat,maity2025offload,maity2025unguided,olgun2022pidram,peng_chopper_2023,silentpim,singh2019napel,wei2022pimprof,wu2020tuning,yan2001codemap,boroumand-ieeecal-2017,zhang-hpdc-2014,santos-date-2017,gomez2021benchmarking,item2023transpimlibispass,gomez2022benchmarking,nider2021case,giannoula2021.SLS,cordeiro2021machine,sura2015data,gokhale2015hmc,shelor2019reconfigurable,liu2017,pattnaik2016,lee.hpca01,fraguela.ppopp03,bruel2017generalize,falevoz2024energy,son2025pimnet,hyun2024pathfinding,chen2023simplepim,jonatan2024scalability,abumpimp2023,boroumand2016lazypim,wang2023infinity,mosanu2022pimulator,lenjani2021supporting,siddique2024architectural,zhao2024pim,lee2024pim,lockerman2020livia,sandia,oliveira2017generic,picorel2017near,sokulski2022spec,qu2024cim,farzaneh2024c4cam,baekpsyncpim2024,cilasunpim2024,kim2023virtual,noh2024pid,lopes2024pim,leitersdorf2024pypim,xu2019cuckoopim}
\providecommand{\citePIMSYSTEMS}{\expandafter\cite\expandafter{\keysPIMSYSTEMS}}

\providecommand{\keysPIMAPPS}{augusta2015jafar,besta2021sisa,dai2018graphh,fernandez2020natsa,gao.pact15,gomezluna2022isvlsi,gu2025pim,guz-ndp-2014,he2025papi,huang2020heterogeneous,kim-genomics-2018,medal2019,mirzadeh2015sort,nai2017graphpim,nejatollahi2020cryptopim,park2024attacc,roy-2021-jetcas,singh2025scalable,vermij2017sorting,zhang2018graphp,zhuo2019graphq,angizi-glsvlsi-2019,giannoula-pomacs-2022,li-jcst-2021,kim-hpca-2021,boroumand-icde-2022,gomez2023evaluating,diab2023aim,lee2022improving,oliveira2022accelerating,shahroodi2023case,mao2022genpip,lim2023design,kwon2019tensordimm,diab2022hicomb,herruzo2021enabling,singh2021accelerating,boroumand2021icde,liu2018processing,gu2020dlux,park2021high,lee2021task,lloyd2017keyvalue,Zois2018,lavenier2020,lavenier2016,nag2019gencache,azarkhish2017neurostream,gao2017tetris,singh2020nero,ke2020recnmp,sun2020energy,rhyner2024pim,bssync,giannoula2022sigmetrics,chen2023uppipe,bernhardt2023pimdb,baumstark2023adaptive,baumstark2023accelerating,das2022implementation,kim2024optimal,kang2023pim,dai2022dimmining,fernandez2024matsa,shahroodi2023swordfish,angizi2019dna,nider2022bulk,li2019pims,JAFAR,samsunghc23,wu2021sieve,wang2015association,wang2016sequential,sadredini2019eap,sadredini2020flexamata,zhou2021ultra,lenjani2022pulley,jaiyeoba2023acts,subramaniyan2017parallel,yun2023grande,zhou2022gnnear,chen2023metanmp,min2019neuralhmc,huo2024pifs,glova2019near,asgari2020mahasim,pugsley2014comparing,xu2015scaling,xie2017processing,zhou2022transpim,abecassis2023gapim,angizi2019graphs,heo2024neupims,liuisca2024,yueisca2024,lee2024spid,li2024pim,kim2016genome,angizi2017imcenergyefficient,fan2017energy,fan2017leveraging,angizi2018dima,angizi2018imce,angizi2019deep,angizi2019parapim,angizi2020pimassembler,yang2020aflexible,caminal2022accelerating,garzon2022aida,yavits2023drama,khalifa2023clapim,jahshan2024majork,gogineni2024swiftrl,li2020timely,giannoula2024pygim}
\providecommand{\citePIMAPPS}{\expandafter\cite\expandafter{\keysPIMAPPS}}

\providecommand{\keysSTORNAND}{kang201913,maejima2018512gb,cho20221,cai2013program,cai2017error,cai2015data,cai2013threshold,cai-date-2012,cai-dsn-2015,cai-insidessd-2018,cheong2018flash,grupp2009characterizing,luo-sigmetrics-2018,luo2015warm,luo2018heatwatch,tanakamaru-jssc-2013,cai-iccd-2012,cai-sigmetrics-2014,hatanaka2012nand,luo2016enabling,takeuchi2009novel,cai-inteltechj-2013,cai-hpca-2017,mohan2013modeling,pekny2022isscc,lee20043,cho2001dual,park-dac-2016,kim-dac-2017,ha-ieeetcad-2015,kim-ieeejssc-2012,cha-etrij-2013,lee-ieeejssc-2002,suh-ieeejssc-1995,kim-glsvlsi-2018,kim-ieeejssc-2018,dong-ieeetcas-2010,Wang-ieeetcom-2016,feng-iccd-2017,lee-isscc-2002,dong-tcas-2010,zuolo-imw-2015,hu-fms-2012,jimenez-date-2013,cao-elecletters-2022,lu-jet-2018,cai2018reliability,park2000new,chen2019performance,ravindra1992fowlernordheim,bez2003introduction,cooke2007theinconvenient,cho2024aero,koh2009nand,maislos2011anew,meza2015alargescale,park2015technology,park2015threedimensional,z2015amathematical,courbon2016reverse,schroeder2016flash,fukami2017improving,kang2017256gb,z2017biterrors}
\providecommand{\citeSTORNAND}{\expandafter\cite\expandafter{\keysSTORNAND}}

\providecommand{\keysSTORSSD}{chen2011caftl,chung2009survey,goodson2010design,park2009design,lee2007log,meijer2019self,lightnvm,picoli2020open,das2013cpu,jaliminche2023enabling,liu2021self,wang2018oc,kwon2020dc,min2023multi,tavakkol2018flin,kim2018utilitarian,huang2017flashblox,agrawal2008design,hu2012exploring,hu2011performance,gal2005mapping,ma2014survey,kim2002space,bang2011memory,xie2014adaptive,yang2014garbage,min2021isolating,sun2023leaftl,yang2011efficient,hu2010achieving,chen2011essential,zhao2013ldpc,qi2017cdf,jin2017kaml,luo2013s,gonzalez2017multi,gupta2009dftl,li2018femu,tavakkol2018mqsim,kim2023nvmevirt,kwak2018cosmos,choi2018parallelizing,dirik2009performance,jung2012taking,kim2022networked,lim2010faster,ma_lazyftl_2011,park2006high,shahidi2016exploring,shin2009ftl,wang2024learnedftl,wu2016gcar,zhou2015efficient,park-asplos-2021,nadig2023venice,gal2005algorithms,kim2015ops,kim2020evanesco,chang2007wear,zheng2013power,ajdari-hpca-2019,cho2015design,do2019improving,harris2020ultra,kim2021decoupled,lee2013preemptible,lee2015external,liao2012multi,myung2020efficient,park2025selective,stoica2019understanding,wang-eurosys-2019,wu2012reducing,prabhakaran2008txflash,liu2017vst,wei2011reliably,tavakkol2014design,li-iccad-2019,hong-nvmsa-2019,wu-dac-2018,cox-fms-2018,jeong-fast-2014,shim-micro-2019,coughlin2011solid,park2018improving,li2018access,VSSIM,cai2011fpga,lu2013lighttx,narayanan2016ssdfailures}
\providecommand{\citeSTORSSD}{\expandafter\cite\expandafter{\keysSTORSSD}}

\providecommand{\keysSTORISP}{Soysal2025MARS,ghiasi2024megis,ghiasi2022genstore,Li_ATC2021,Matam_ISCA2019,Lee_ISCA2022,Liang_DAC2022,Duffy_PVLDB2023,Park_ASPLOS2025,Bisson_IPCCC2018,Chen2025REIS,Kim_HPCA2023,AresFlash24,flashcosmos22,parabit21,gu2016biscuit,wang2016ssd,park2016storage,insider19,ghiasi2026enabling,ghiasi2026grains,kang-micro-2021,heydarigorji2022storage,jang2024smart,gouk2024dockerssd,lee2020smartssd,acharya-asplos-1998,bae-cikm-2013,boboila-msst-2012,chen2024search,do-sigmod-2013,hu2022ice,jun-isca-2018,kang-msst-2013,keeton-sigmod-1998,liang-atc-2019,pei-tos-2019,riedel-computer-2001,riedel-vldb-1998,tiwari-fast-2013,torabzadehkashi-pdp-2019,wang2016ssd1,chun2022pif,jo-vldb-2016,kang-tc-2021,kang2024isp,kim-fast-2021,kim2025crossbit,koo2017summarizer,lee2017extrav,lee2025aif,li2023ecssd,mahapatra2025rag,mailthody2019deepstore,pan2024instattention,seshadri2014willow,shim2022gp3d,wang2024beacongnn,wong2025anvil,yang2023lambda,barbalace2021computational,barbalace_blockndp_2020,chen2024search_tcad,cho-wondp-2013,choi2015energy,choi2020flash,fakhry2023review,istvan2017caribou,jaliminchecs,jeong-tpds-2019,jun-hpec-2016,jun2014scalable,jun2015bluedbm,kim-infosci-2016,kim-sigops-2020,lee2016activesort,li2018cisc,li2023optimizing,liang-fpl-2019,lim-icce-2021,lincoln-hpca,okafor2023fusing,quero2015self,salamat2021nascent,salamat2022nascent2,tiwari-hotpower-2012,torabzadehkashi-ipdpsw-2018,wang2018three,wu2015data,yavits2021giraf,zaman2025cord,tseng-iedm-2020,lue-iedm-2019,wang-edtm-2022,han-aisy-2021,park2021sas,kim2011fast,park2014query,jun2016bluedbm,Cho_2013,De_2013,leepresto2024,mahapatra2024storage,kaplan2018prins}
\providecommand{\citeSTORISP}{\expandafter\cite\expandafter{\keysSTORISP}}

\providecommand{\keysSTORSYSTEMS}{nadig2026harmonia,lerner2020networking,sun2025fleetio,mao2012cache,narasimhamurthy2019sage,odun2017overview,lee-atc-2009,jacob2010journaled,yang2023end,bongiovanni1980magnetic,fitzpatrick2004distributed,singh2022sibyl,park2022deepsketch,AtikogluXFJP12,LimMSRW13,ghemawat.sosp03,rodeh.tos13,frank1969analysis,teorey1972acomparative,abbott1988offtrack,chang1999automatic,cardarilli2000development,fan2000summary,jiang2003crosstrack,bairavasundaram2007ananalysis,pinheiro2007failure,schroeder2007disk,schroeder2007understandingdisk,bairavasundaram2008ananalysis,tang2008understanding,wood2009thefeasibility,vasudevan2012using}
\providecommand{\citeSTORSYSTEMS}{\expandafter\cite\expandafter{\keysSTORSYSTEMS}}

\providecommand{\keysFORMAL}{qiao2019formal,chang2020determinizing,bodenmuller2021flashix,sel4,compcert,certikos,goguen1982security,ileri2018disksec,chajed2019argosy,chajed2019perennial,murray2013sel4,chen2015fscq,chen2017dfscq,sigurbjarnarson2016yggdrasil,reif1995kiv,amani2016cogent,tripathy2023formal,chajed2021gojournal,hance2020storage,schierl2009ubifs,schellhorn2014verified,ernst2015inside,joshi2007mini,butterfield2009mechanising,kang2008alloy,damchoom2009eventb,taverne2009raffs,pfahler2013erase,kim2008flashdriver,tripathy2019nand,prasad2005asurvey,demoura2008z3an,gomes2008satisfiability,brummayer2009boolector,sulflow2009wolfram,cimatti2010satisfiability,dillig2012minimum,bjorner2015nuzan}
\providecommand{\citeFORMAL}{\expandafter\cite\expandafter{\keysFORMAL}}

\providecommand{\keysMEMDRAM}{chang-hpca-2016,chang.hpca14,chargecache,ghose2018your,ghose2019demystifying,kim-hpca-2019,lee.hpca13,lee.hpca15,lee.sigmetrics17,lee201425,lee2016simultaneous,mutlu.superfri15,oh20143,olgun2021quactrng,salp,yuksel2025dram,pandey2016power,feng2013system,desrochers2016validation,olgun2024sectored,kim2014hbm,fujun2020stacked,weber2005current,peng2015design,kwak2017refresh,kwon2017wearable,hasan2019crow,koppula2019eden,donghyuk-ddma,chang.sigmetrics16,facchini2009system,Ani2010,loh2008stacked,mandelman.ibmjrd02,migration-cell,shim201816gb,bostanci2022dr,luo2020clr,kim2018solar,wang2018cal,mutlu2018recent,das.dac18,mukundan.isca13,chang.sigmetrics17,zhang2000permutation,rockicki1996indexing,yauglikcci2022hira,lee2021greendimm,lee2016reducing,son2013reducing,choi2015multiple,sato1998fast,lee2017partial,ha2016improving,zhang2014half,cooper2010fine,kim20121,chatterjee2017architecting,oconnor2017fine,son2014microbank,zheng2008minirank,yoon2012dynamic,yoon2011adaptive,ahn2009multicore,alawneh2021dynamic,zhang2017enabling,kim1998dram,itoh1997limitations,radulovic2015another,kim2013memory,patel2024rethinkingieee,seongil2014row,chatterjee1979leakage,smith1981laser,frailong1985xorschemes,nakagome1988theimpact,yoshihara1988atwisted,konishi1989analysis,lu1989advanced,min1990wordline,henkels1991a4mb,tanabe1992a30ns,horiguchi1997redundancy,hamamoto1998onthe,hiraiwa1998localfieldenhancement,lieneweg1998assessment,ohsawa1998optimizing,huang1999aprogrammable,katayama1999faulttolerant,kimura199964mb,naritake1999a12ns,vandegoor1999industrial,kim2000dynamic,rosar2000anew,saino2000impact,yamaguchi2000theoretical,amrutur2001fast,kim2001blockbased,lee2001anew,lee2001novel,lin2001reducing,mori2001anew,zhang2001cached,redeker2002aninvestigation,sekiguchi2002alowimpedance,gu2003challenges,kim2003blockbased,alars2004effects,jin2004modeling,sim2004chargetransferred,wada2004postpackaging,wicht2004yield,yi2004offstate,jin2005prediction,mori2005theorigin,mueller2005challenges,patel2005energyefficient,weber2005data,yi2005numerical,ahn2006adaptive,cho2006analysis,kim2006an8gbspin,ohyu2006quantitative,venkatesan2006retentionaware,yu2006leakage,ditali2007xray,sim2007circuit,takemura2007longretentiontime,emma2008rethinking,kong2008analysis,schloesser20086f2buried,isen2009eskimo,kim2009rtslike,chia2010newdram,kim2010random,lee2010amechanism,stuecheli2010elastic,vogelsang2010understanding,cha2011dram_and,kim2011characterization,kim2011study,lee2011simultaneous,li2011dram_yield,liu2011flikker,liu2011hardwaresoftware,oh2011characterization,chatterjee2012leveraging,lee2012dram_data,lim2012a12v,lin2012secret,malladi2012towards,baek2013refresh,bhati2013coordinated,hou2013anfpgabased,nair2013acase,agrawal2014mosaic,arahmati2014refreshing,bacchini2014characterization,bacchini2014total,cui2014dtail,han2014dataaware,jung2014optimized,lee2014a12v,nair2014refresh,wang2014proactivedram,zhang2014cream,bhati2015flexible,jung2015omitting,mutlu2015themain,parkin2015memory,shin2015dramlatency_optimization,weis2015thermal,zhang2015exploiting,zhang2015hifi,bauer2016lest,bhati2016dram_refresh,cha2017defect,jones2017holistic,jun2017hbmhigh,kotra2017hardwaresoftware,mathew2017using,seyedzadeh2017mitigating,sharifi2017online,tannu2017cryogenicdram,tovletoglou2017accessaware,weis2017dramspec_a,yang2017scanning,zhang2017onthe,cho2018aninnovative,chun2018a16gb,kraft2018improving,liu2018getout,nguyen2018anapproximate,nguyen2018nonblocking,seyedzadeh2018mitigating,tu2018rana,bahartalukder2019prelatpuf,balasubramonian2019innovations,hur2019adaptive,lee2019anevaluation,lee2019exploiting,pan2019hiding,pan2019thecolored,talukder2019exploiting,jafri2020refresh,kim2020chargeaware,wang2020dramdig_a,gurumurthi2021hbm3,lee2021cryoguard,mathew2021thermoelectric,nabavilarimi2021understanding,nguyen2021zemzerocycle,bai2022alowcost,kaur2022workinprogress,shi2022exploiting,nam2023xray}
\providecommand{\citeMEMDRAM}{\expandafter\cite\expandafter{\keysMEMDRAM}}

\providecommand{\keysMEMRELIAB}{yuksel2024simultaneous,yuksel2025columndisturb,yuksel2025pudhammer,girard2020survey,yauglikcci2021blockhammer,binarystar,kim2009new,chou2015reducing,luo2014characterizing,qiao2016new,bhattacharya2016curious,jang2017sgx,aga2017good,tatar2018defeating,cojocar19exploiting,zhang2018triggering,barenghi2018software,patel2019understanding,patel2020bit,patel2017reaper,kim2020revisiting,raidr,khan.sigmetrics14,khan.dsn16,kim-isca2014,mutlu2017rowhammer,sridharan.asplos15,meza.dsn15,khan.cal16,vanderveen.2016,orosa2021deeper,hassan2021uncovering,patel2021harp,throwhammer,cloudflops,anotherflip,cojocar2020susceptible,frigo2020trr,mutlu2020retrospective,olgun2024read,qureshi.dsn15,qureshi2024impress,schroeder.sigmetrics09,khan.micro17,luo2023rowpress,razavi.2016,rowhammer-topinhes18,binder1975satellite,pickel1978cosmic,may1979alphaparticleinduced,bossen1980asystem,yaney1987ametastable,wyns1988temperature,kirton1989noise,dekker1990arealistic,kalter1990a50ns,saleh1990reliability,restle1992dram_variable,mazumder1993design,agrawal1994aproposed,ogorman1994theeffect,hamamoto1995well,hiraiwa1996statistical,lantz1996soft,baker1997shmoo,dell1997awhite,johnston2000scaling,locklear2000chipkill,cheng2002neighborhood,kim2002dram_reliability,vandegoor2002address,maiz2003characterization,messer2004susceptibility,mukherjee2004cache,baumann2005radiationinduced,chen2005modeling,radaelli2005investigation,alars2006dramspecific_space,slayman2006impact,tang2006assessment,bajura2007models,cha2007high,kim2007alow,li2007amemory,seifert2007onthe,borucki2008comparison,dell2008system,lavery2008discriminating,richter2008newlinear,autran2009altitude,chao2009fault,wang2009soft,li2010arealistic,mrozek2010analysis,seong2010safer,yoon2010virtualized,nightingale2011cycles,white2011astudy,huang2012alternate,hwang2012cosmic,tol2023don,rakin2019bit,sridharan2012astudy,udipi2012lotecc,chen2013e3cc,jian2013adaptive,jian2013lowpower,ladbury2013useof,nair2013archshield,siddiqua2013analysis,sridharan2013feng,chen2014memguard,kwon2014understanding,park2014activeprecharge,shirley2014copula,chen2015eecc,gong2015cleanecc,kim2015avert,kim2015bamboo,kim2015frugal,wang2015radar,wang2015theory,weis2015retention,baseman2016improving,bautistagomez2016unprotected,chen2016rattecc,chen2016using,edri2016siliconproven,fiala2016flipsphere,kim2016allinclusive,kim2016eccaspirin,kim2016relaxfault,lim2016active,liu2016compilerdirected,lu2016voltage,memory2016imecc,nair2016xedexposing,park2016experiments,sfikas2016testing,cho2017anovel,duan20172dtcad,gong2017dram_scaling,jung2017aplatform,kline2017sustainable,malek2017oddecc,ryu2017overcoming,chen2018configurableecc,gong2018duoexposing,hong2018eareccaided,kolditz2018ahead,levy2018lessons,pfaffli2018tcad,wang2018content,wang2018dram_retention,yeleswarapu2018sscmsdsinglesymbol,zhang2018exploring,chen2019care,goiffon2019radiationinduced,mukhanov2019workloadaware,nguyen2019stdrc,wang2019detect,zhang2019boosting,boixaderas2020costaware,choi2020reducing,criss2020improving,jeong2020pair,kline2020flower,kwong2020rambleed,mukhanov2020dstress,yao2020deephammer,chen2021care,jiang2021trrscope,longofono2021predicting,nguyen2021obet,pae2021minimal,sullivan2021characterizing,bepary2022dram_retention,kogler2022halfdouble,liu2022generating,loughlin2022moesiprime,manzhosov2022revisiting,rakin2022deepsteal,roohi2022efficient,staudigl2022neurohammer,tomita2022extracting,yang2022sociallyaware,kwon2023temperature,marazzi2023protrr,yaglikci2024spatial,brasser2017cant,vanderveen2018guardion,ji2019pinpoint,zhang2020pthammer,deridder2021smash,jattke2022blacksmith,zhang2022implicit,cohen2022hammerscope,fahrjr2022when,tobah2022spechammer,aydin2022cyber,wang2022research,france2022modeling,kim2014architectural,aichinger2015ddrmemory,aweke2016anvil,gomez2016dram_rowhammer,yang2016suppression,son2017making,seyedzadeh2017counterbased,you2019mrloc,lee2019twice,park2020graphene,kang2020cattwo,qureshi2022hydra,saileshwar2022randomized,konoth2018zebram,vig2018rapid,gautam2019rowhammering,kim2022mithril,zhang2022softtrr,joardar2022learning,juffinger2023csirowhammercryptographic,saxena2022aqua,joardar2022machine,zhang2020leveraging,loughlin2021stop,olgun2024abacus,mutlu2019rowhammer,luo2024rowpress,canpolat2024breakhammer,canpolat2025chronus,bostanci2024comet,saxena2023ptguard,bennett2021panopticon,france2022reducing,guha2022criticality,han2021surround,fakhrzadehgan2022safeguard,saroiu2022theprice,saroiu2022howto,zhou2022ltpim,mutlu2023fundamentally,marazzi2022rega,didio2023copyonflip,sharma2022areview,woo2023scalable,park2022rowhammer_reduction,wi2023shadow,kim2023a11v,guderamarao2023defending,park2016statistical,lim2018study,yun2018study,yang2019trapassisted,walker2021ondram,jiang2021quantifying,khan2018analysis,agarwal2018rowhammer_for,he2023whistleblower,baeg2022estimation,zhou2023doublesided,kurmus2017from,orosa2024spyhammer,BitFlipEncNN25ICPADS,CorrosionHammer25CF,CorrosionHammer25Cybersec}
\providecommand{\citeMEMRELIAB}{\expandafter\cite\expandafter{\keysMEMRELIAB}}

\providecommand{\keysMEMCTRL}{gupta2024relief,mutlu2007stall,rixner2000memory,rixner2004memory,weiner2022tmo,kim2010atlas,muralidhara2011reducing,david2011memdvfs,deng2011memscale,kim2016bounding,kim2014bounding,kim2010thread,pa-micro08,Ipek2008,subramanian-hpca2013,usui-taco2016,moscibroda-usenix2007,hashemi2016accelerating,lee-tc2011,kang.memoryforum14,807426,subramanian-micro2015,mutlu-isca2008,lee2009improving,jeong2012balancing,hur2004adaptive,ebrahimi2011parallel,moscibroda2008distributed,xie2014improving,wang2014memory,das2013application,Khalifa_HMC,shingari2015characterization,ghose.isca13,bird1991using,rau1991pseudorandomly,sohi1991highbandwidth,farkas1997memorysystem,carter1999impulse,hong1999access,lebeck2000power,lee2000eager,mckee2000dynamic,tremaine2001pinnacle,zhang2001theimpulse,suh2002anew,lin2003qualityaware,briggs2004microarchitecture,lee2005anefficient,huan2006processor,nesbit2006fair,conway2007theamd,diniz2007limiting,ghosh2007smart,rafique2007effective,shao2007aburst,aggarwal2008powerefficient,bitirgen2008coordinated,hur2008acomprehensive,owen2008northbridge,blagodurov2010contentionaware,cheng2010memory,stuecheli2010thevirtual,zhuravlev2010addressing,kaseridis2011minimalist,mutlu2011memory,tang2011theimpact,udipi2011combining,bojnordi2012pardis,liu2012asoftware,goossens2013conservative,suzuki2013coordinated,ding2014compiler,hussain2014pmss,shin2014nuat,wang2015xchange}
\providecommand{\citeMEMCTRL}{\expandafter\cite\expandafter{\keysMEMCTRL}}

\providecommand{\keysMEMCACHE}{ayers2018memory,liang2025ariadne,li-asplos19,vijaykumar2018xmem,vijaykumar2018locality,hajinazar2020virtual,qureshi2006case,khan2014improving,seshadri2012evicted,ganapathy1998general,pekhimenko2013lcp,mosaic-osr,seshadri-taco2015,ebrahimi-isca2011,basu2013efficient,jaleel2010high,ebrahimi2009,roth1998,seshadri2014dirty,power.hpca14,bhattacharjee.micro13,bhattacharjee.asplos10,pichai.asplos14,bhattacharjee.hpca10,srikantaiah.micro10,lustig.taco13,goodman.isca83,wang2021stream,wang2022near,wang2019bit,simon2020blade,abali2001mxt,pekhimenko2012lcp,daley1968virtual,bensoussan1972multics,qureshi-hpca07,samira2014improving,karakostas2014performance,LipastiSKR95,LukM96,JosephG97,RothS99,YangL00,KarlssonDS00,CollinsWTHLLS01,SolihinTL02,Wu02,CollinsSCT02,CookseyJG02,DBLP:conf/hpca/HuMK03,SrinathMKP07,ebrahimi.micro09,DBLP:conf/micro/YuHSD15,kanellopoulos2023utopia,kanellopoulos2023victima,qureshi.isca07,ishii2009access,fu1992stride,bakhshalipour2018domino,bera2019dspatch,zhang2000frequent,hallnor2005unified,islam2009zero,yang2000frequent,kadjo2014b,dusser2009zero,pekhimenko2012base,gonzalez1997speculative,cao1995study,tyson1995modified,hashemi2018learning,kim2002adaptive,sembrant2014direct,memik2003just,johnson1997run,johnson1999run,kharbutli2008counter,gupta2013adaptive,sridharan2016discrete,tsai2019compress,tsai2017jenga,gaur2016base,pekhimenko2015exploiting,pekhimenkoenergy,pekhimenko2015toggle,pekhimenko2016case,zhang2007accelerating,annavaram2001data,talatiprodigy,ekman2005robust,arelakis2014sc,schwedock2022tako,embedDRAM2,zhong2009program,gu2009component,ayers2020classifying,koo2017access,van2002memory,santos2016exploring,tsai2018rethinking,miguel2015doppelganger,tuck2006scalable,palacharla1994evaluating,wilkes1965slave,gindele1977buffer,smith1978sequential,denning1980working,kroft1981lockupfree,chang1987cache,lee1987data,baer1988onthe,so1988cache,kessler1989inexpensive,mcfarling1989program,gupta1990improving,hidaka1990thecache,alex1991anarchitecture,baer1991aneffective,mcfarling1991procedure,chen1992anefficient,dubnicki1992adjustable,kessler1992page,mowry1992design,smith1992prefetching,wada1992ananalytical,agarwal1993columnassociative,chen1993theeffect,gosmann1993code,seznec1993acase,wolfe1993twoported,bershad1994avoiding,jouppi1994tradeoffs,mendlson1994compile,wilton1994anenhanced,austin1995streamlining,calder1995next,dahlgren1995sequential,lee1995instruction,mekhiel1995multilevel,seznec1995dasc,calder1996predictive,juan1996thedifferencebit,mehrotra1996examination,pierce1996wrongpath,rivers1996reducing,wilson1996increasing,xia1996instruction,charney1997prefetching,chen1997instruction,hashemi1997efficient,hashemi1997procedure,ki1997adaptive,wilson1997designing,kumar1998exploiting,luk1998cooperative,wilson1999thecase,zhang2000hardwareonly,zhang2000highlyassociative,lai2001deadblock,karkhanis2002aday,peir2002bloom,wang2002using,balasubramonian2003adynamically,zhuang2003ahardwarebased,iacobovici2004effective,iyer2004cqos,jnesbit2004acdc,kim2004fair,hsu2006communist,hur2006memory,rafique2006architectural,iyer2007qospolicies,nesbit2007virtual,jaleel2008adaptive,lin2008gaining,wilkerson2008trading,herdrich2009ratebased,xie2009pipp,zhao2009variationtolerant,lee2010dramaware_lastlevel,wilkerson2010reducing,alameldeen2011energyefficient,agrawal2013refrint,kang2015amnesic,seshadri2015page,son2015cidra,danger2018ccficache,hong2018attaché,bera2021pythia,enomoto2022efficient}
\providecommand{\citeMEMCACHE}{\expandafter\cite\expandafter{\keysMEMCACHE}}

\providecommand{\keysMEMNVM}{bender2015memsys,song2020improving,zhang2009exploring,ramos2011page,yu2017banshee,meza2012enabling,li2017utility,yoon2012row,yoon-taco2014,tsai:micro:2018:ams,su2015hpmc,lee-isca2009,mikolajick2001feram,scott2007applications,bondurant1990ferroelectronic,scott1989ferroelectric,DBLP:conf/hpca/MeswaniBRSIL15,che2016challenges,qureshi.isca09,kultursay.ispass13,wong.procieee10,naeimi.itj13,lee.ieeemicro10,zhou.isca09,lee.cacm10,meza.weed13,zhao.micro14,ren.micro15,salkhordeh2019analytical,phadke2011mlp,patel2023xfm,nalli2017analysis,Liu:2017:HCC:3079079.3079089,deoliveira2021optane,pirovano2004reliability,kim2005reliability,lee2005lowenergy,kang2006a01um,huai2008spintransfer,kim2008future,raoux2008phasechange,condit2009better,lee2013clock,raybuck2021hemem,wang2019panthera,dhiman2009pdram,dong2009leveraging,qureshi2009enhancing,raychowdhury2009design,chen2010advances,ipek2010dynamically,ishigaki2010amultilevelcell,kong2010improving,schechter2010useecp,atwood2011current,coburn2011nvheaps,park2011power,qureshi2011payasyougo,volos2011mnemosyne,yoon2011freep,awasthi2012efficient,meza2012acase,narayanan2012wholesystem,zhang2012multilevel,apalkov2013spintransfer,wen2013cdecc,bishnoi2014read,li2014write,lu2014looseordering,meena2014overview,ren2015dualgranularity,vatajelu2015sttmrambased,zhang2015optimizating,chauhan2016nvmove,guo2017sanitizer,hamdioui2017test,tavana2017remap,zhang2017dphsim,zhang2017dynamic,khan2018test,ni2018write,vatajelu2018state,nair2019sudoku,pal2019design,wang2020characterizing,yavits2020wolfram,genssler2022onthe,zhang2011stt,chen2014rram,bock2011analyzing,burr2008overview,du2013bit,ferreira2010increasing,jiang2012fpb,jiang2013hardware,kannan2016energy,qureshi2010improving,qureshi2010morphable,sebastian2017temporal,wang2015exploit,yue2013accelerating,zhou2012writeback,zhou2013writeback,song2019enabling,song2021aging,akinaga2010resistive,wang2013low,diao2007spin,hosomi2005novel}
\providecommand{\citeMEMNVM}{\expandafter\cite\expandafter{\keysMEMNVM}}

\providecommand{\keysARCHCORE}{halpern2016mobile,janapa2010web,reddi2011mobile,wang2013architectural,wang2017xpro,zhu2013high,suggs2020amd,yuffe2011,christy2020,singh2017,saini1993design,jaggar1997arm,flynn1966very,gustafson1988reevaluating,amdahl1976validity,burtonsmith1978,smith1982architecture,haj2020sysscale,haj2020techniques,friedrich2014power8,lotfi-kamran.2012,mesi1984,lim-isca09,smith1982decoupled,rogers1995supporting,glew1998mlp,black3dstack,Turbo,SCD,Coarse-grain,HSC,SCT,streamRegister,multi-grain,phillips2014m7,barroso2009datacenter,lim2008understanding,sanchez.micro07,dmp,bulksc,censier.tc78,arch-os,os-hardware,hashemi2016continuous,gillespie2014steam,howard201048core,jowani2010x8664,kilburn1962one,fotheringham1961dynamic,kung1982systolic,kumar.isscc2009,sriraman2019softsku,ferdman.asplos12,MutluKP05,ZillesS01,Luk01,DBLP:conf/hpca/MutluSWP03,DBLP:conf/isca/CragoP11,DBLP:conf/isca/KurianHC92,DBLP:journals/micro/MutluSWP03,DBLP:conf/isca/MutluKP05,DBLP:journals/tc/MutluKP06,DBLP:journals/micro/MutluKP06,tcc,smith.tc86,smith.computer89,joao.isca09,tomasulo.ibmjrd67,patt.hps.micro85,patt.critical.micro85,muzahid.isca09,pokam.micro09,lamport.tc79,lopes2015shrink,lopes2013isa,arafa2019cascade,jacob2009memory,hammerstrom1977information,kirman2005checkpointed,ceze2006cava,austin1995zero,lipasti1996exceeding,goeman2001differential,endo2017interactions,eickemeyer1993load,yazdanbakhsh2016rfvp,tuck2005multithreaded,tune2002quantifying,tullsen1999storageless,sazeides1997predictability,sato2002low,nakra1999global,burtscher1999exploring,lipasti1996value,yazdanbakhsh2016mitigating,orosa2018avpp,farrens1994study,mutlu2004cache,mutlu2005using,fallin2011chipper,moscibroda2009case,das2010aergia,besta2018slim,benini2002networks,grot2011kilo,nychis2012chip,das2009application,tyson1994effects,luo2001balancing,michaud2012demystifying,snavely2000symbiotic,kozyrakis2010server,ausavarungnirun2014design,yeh1991two,yuan2023rambda,shooman1960parallel,batcher1982bit,Kumar_2014,kuck1980structure,padua1986advanced,allen1987automatic,thornton1964parallel,trifunovic2009polyhedral,pohl2018cost,patsilaras2012efficiently,everman2007memory,ramirez2010efficient,van2009mlp,collins2001dynamic,AutoVectorization,kumar2015dasx,yuan2019halo,srinivasan2004continual,brewer2010instruction,instruction_scheduling,lukefahr2012composite,kim2007composable,suleman2009accelerating,chaudhry2009simultaneous,joao2012bottleneck,pohl2020vectorization,lattner2008llvm,pohl2019portable,padmanabha2017mirage,kumar2003single,alipour2019fiforder,kumar2019freeway,alipour2020delay,tarjan2008federation,joao2013utility,suleman2010data,ipek2007core,petrica2013flicker,fallin2014heterogeneous,wang1997highly,calder1999selective,oliveira2018employing,chou2004microarchitecture,avizienis1961signeddigit,riseman1972theinhibition,jayashree1976onbinary,keller1976lookahead,russel1978thecray1,dennis1980data,johnson1980adigital,fisher1981trace,smith1981astudy,harbison1982anarchitectural,allen1983conversion,lee1984branch,weiss1984instruction,young1984asimulation,gurd1985themanchester,smith1985implementation,hsu1986highly,mcfarling1986reducing,ferrante1987theprogram,hwu1987checkpointproc,melvin1987aclarification,smith1987thezs1,colwell1988avliw,ebciouglu1988some,melvin1988hardware,smith1988implementing,alex1989runtime,briggs1989coloring,dehnert1989overlapped,hwu1989comparing,jouppi1989available,nakatani1989``combining,rau1989thecydra,smith1989limits,weber1989exploring,arvind1990executing,butler1990anareaefficient,chow1990theprioritybased,colwell1990architecture,davidson1990reducing,golumbic1990instruction,grohoski1990machine,hswarren1990instruction,love1990aninvestigation,moon1990hardware,pettis1990profile,smith1990boosting,tirumalai1990parallelization,bernstein1991global,butler1991single,chang1991comparing,chang1991impact,kaeli1991branch,melvin1991exploiting,nemirovsky1991disc,papadopoulos1991multithreading,popescu1991themetaflow,stone1991computer,wall1991limits,austin1992dynamic,chen1992branch,fisher1992predicting,franklin1992register,franklin1992theexpandable,granlund1992eliminating,hirata1992anelementary,hwu1992efficient,lam1992limits,mahlke1992effective,mahlke1992sentinel,moon1992anefficient,mueller1992avoiding,pan1992improving,yeh1992acomprehensive,yeh1992alternative,abraham1993predictability,drach1993midee,hank1993superblock,hwu1993thesuperblock,moudgill1993register,perleberg1993branch,rau1993dynamically,rau1993instructionlevel,schlansker1993acceleration,silberman1993anarchitectural,warter1993reverse,windheiser1993ksr1,yeh1993acomparison,yeh1993branch,yeh1993increasing,calder1994fast,calder1994reducing,franklin1994afillunit,gwennap1994digital_leads,hao1994theeffect,hsu1994design,krall1994improving,mahlke1994characterizing,pnevmatikatos1994guarded,schlansker1994critical,schlansker1994height,smith1994powerpc,sprangle1994facilitating,vassiliadis1994interlock,vassiliadis1994scisma,young1994improving,chang1995alternative,chang1995profileguided,conte1995optimization,dutta1995control,farkas1995howuseful,gwennap1995intels,jourdan1995exploring,nair1995dynamic,sechrest1995therole,tullsen1995simultaneous,uhlig1995instruction,uht1995disjoint,young1995acomparative,bondi1996integrating,chang1996improving,chen1996analysis,evers1996using,franklin1996arba,gwennap1996digital_21264,gwennap1996intels,hao1996increasing,jacobsen1996assigning,jourdan1996theeffects,nagendra1996areatimepower,rotenberg1996trace,sechrest1996correlation,seznec1996multipleblock,soltis1996inside,tullsen1996exploiting,yeager1996themips,yung1996design,bugnion1997disco,chang1997predicting,dean1997profileme,friendly1997alternative,gieseke1997a600mhz,jacobson1997control,jacobson1997pathbased,jourdan1997recovery,lee1997thebimode,menezes1997path,michaud1997trading,moshovos1997dynamic,moshovos1997streamlining,nair1997exploiting,palacharla1997complexityeffective,patt1997onebillion,rotenberg1997trace,sodani1997dynamic,sprangle1997theagree,vajapeyam1997improving,wallace1997multiple,akkary1998adynamic,chrysos1998memory,colwell1998maintaining,evers1998ananalysis,farrell1998issue,friendly1998putting,gonzalez1998virtualphysical,gowan1998power,grohoski1998reining,hao1998increasing,lynch1998lowload,manne1998pipeline,onder1998superscalar,patel1998improving,skadron1998improving,sodani1998understanding,stark1998variable,austin1999diva,barnes1999a500mhz,bekerman1999correlated,bekerman1999early,chappell1999simultaneous,govil1999cellular,jacobson1999instruction,kessler1999thealpha,pai1999code,reinman1999ascalable,barroso2000piranha,canal2000alowcomplexity,henry2000circuits,jimenez2000theimpact,moon2000scalable,stark2000onpipelining,balasubramonian2001dynamically,dally2001route,folegnani2001energyeffective,goshima2001ahighspeed,hinton2001themicroarchitecture,jimenez2001dynamic,leenstra2001a18ghz,michaud2001dataflow,morancho2001recovery,patel2001replay,peh2001adelay,roth2001speculative,sager2001a018$mu$m,tendler2001power4,aragon2002dual,briggs2002intel,lebeck2002alarge,martinez2002cherry,snavely2002symbiotic,akkary2003checkpoint,akkary2003recycling,balakrishnan2003exploiting,barnes2003beating,cristal2003acase,raasch2003theimpact,towles2003throughputcentric,wang2003ybranches,zhou2003enhancing,bera2022hermes,armstrong2004wrong,cazorla2004dynamically,ceze2004cava,cristal2004outoforder,millberg2004guaranteed,mullins2004lowlatency,thottethodi2004exploiting,annavaram2005mitigating,borkar2005designing,chou2005store,kim2005alow,kim2005wish,kongetira2005niagara,mutlu2005onreusing,qureshi2005microarchitecturebased,reis2005swift,spracklen2005chip,gabor2006fairness,gratz2006implementation,gschwind2006synergistic,kim20062dprofiling,kim2006divergemerge,kim2006wish,laudon2006ultrasparc,wagner2006shielding,borkar2007thousand,choi2007modeling,constantinides2007softwarebased,hoskote2007a5ghz,hwu2007implicitly,joao2007dynamic,kim2007divergemerge,kim2007flattened,kim2007profileassisted,kim2007vpcprediction,kumar2007express,li2007applicationlevel,michelogiannakis2007approaching,neelakantam2007hardware,owens2007research,sarangi2007patching,shye2007using,wentzlaff2007onchip,cai2008meeting,cho2008interaction,constantinides2008online,grot2008regional,hill2008amdahls,lee2008globallysynchronized,nesbit2008multicore,shye2008plra,wagner2008using,constantinides2009aflexible,grot2009express,grot2009preemptive,kim2009virtual,li2009operating,eyerman2010modeling,grot2010topologyaware,li2010concurrent,mutlu2010asymmetry,neelakantam2010areal,nychis2010next,ware2010architecting,watanabe2010widget,borkar2011thefuture,das2011aergia,martinezalvarez2011compilerdirected,suleman2011data,warnock2011a52ghz,chang2012hatheterogeneous,elsayed2012temperature,fallin2012minbd,nachiappan2012applicationaware,dubois2013criticality,dubois2013perthread,mishra2013aheterogeneous,martinez2014xchange,fattah2015alowoverhead,zhu2015microarchitectural,ausavarungnirun2016acase,balasubramonian2017cacti,gustafson2017beating,sun2017study,tian2017approxlut,yahya2022darkgates}
\providecommand{\citeARCHCORE}{\expandafter\cite\expandafter{\keysARCHCORE}}

\providecommand{\keysARCHGPUHPC}{ampere,baghsorkhi2016flexvec,choquette2020nvidia,khadem2023vector,olivier2019hexo,huang2019gpu,xie2017cumf_sgd,rocki2020fast,catanzaro2014decomposition,van2013simulation,gomez2013atomics,dotsenko2008fast,sengupta2008efficient,yan2013streamscan,degonzalo2019automatic,harris2007optimizing,rabenseifner2004optimization,gomez2013optimized,blackford2002updated,liu2015csr5,gomez2016matrix,sung2014matrix,sung2012dl,merrill2015cuda,gomezluna2015ds,boyer2013,blelloch1989,sadi2019efficient,kanellopoulos2019smash,keckler2011gpus,li2019evaluating,werner2025towards,pattnaik2019opportunistic,rhu2013locality,chen2014adaptive,sadrosadati2019itap,wahib2014scalable,sadrosadati2018ltrf,mask,mosaic,jog.asplos2013,jog.isca2013,veynu.2011,nandita.2016,nandita.2015,jog.2016,sadrosadati2021highly,olabi2022compiler,pan2021exploring,darabi2022morpheus,chen2013guided,paul.2015,medic,sinclair_micro2015,kim2018coda,lindholm2008nvidia,im1999optimizing,sengupta2007scan,cole2004bringing,seitz1985thecosmic,gaffar2004unifying,liang2006bluegenel,bryant2007dataintensive,schroeder2007understanding,seiler2008larrabee,vangal2008an80tile,kelm2009rigel,chung2010singlechip,lan2010astudy,xiao2010interblock,brodtkorb2013graphics,cavus2014gpubased,hestness2014acomparative,kayiran2014managing,villa2014scaling,fang2017letgo,salami2018comprehensive}
\providecommand{\citeARCHGPUHPC}{\expandafter\cite\expandafter{\keysARCHGPUHPC}}

\providecommand{\keysARCHMLACCEL}{Yu2024CambriconLLM,boroumand2021google,sheng2023flexgen,mahajan2016tabla,de2017understanding,abts2020think,jouppi2017datacenter,jouppi2021ten,gondimalla2019sparten,hegde2019extensor,zhu2019sparse,cho2019fa3c,wang2019accelerating,chung2018serving,umuroglu2017finn,peccerillo2022survey,nori2021reduct,han2016eie,gupta2020architectural,zhao2022understanding,tangram,hauswald2015sirius,han2017ese,dnpu,zhang2021sara,kara2017fpga,Farabet2011,Du2015,eyeriss,sze2017efficient,chen2018tvm,wang2020neural,wang2020systematic,kim2018deeptrain,li2016optimizing,rhu2016vdnn,jain2018architectural,peemen2013memory,eyerissv2,scnn,esmaeilzadeh2012neural,wang2016anoverview,garofalo2020pulpnn}
\providecommand{\citeARCHMLACCEL}{\expandafter\cite\expandafter{\keysARCHMLACCEL}}

\providecommand{\keysARCHTOOLS}{oliveira2021damov,che2009rodinia,hara2008chstone,kanev.isca15,kim-cal-2016,luo2023ramulator2,olgun2023dram,khan2018rapl,hahnel2012measuring,gomezluna2017chai,roofline,matrixmarket,lattner2004llvm,mccalpin1995,luszczek_hpcc2006,yasin2014,hassan2017softmc,wang.hpca14,GEM5,gutierrez2014sources,DRAMSim2,zilles2001benchmark,zsim,ajayi2019openroad,shao2013isa,stengel2015quantifying,LiASBTJ13,gem5-gpu,gpgpusim,conte1991brief,Conte91,flexus,marss,yazdanbakhsh2016axbench,Venkata_iiswc2009,woo_isca1995,muralimanohar2007optimizing,pisa,narancic2014evaluating,corda2019memory,bienia2008parsec,limaye2018workload,hsia2020cross,lottarini2018vbench,wang2022characterizing,richins2020missing,sriraman2020accelerometer,gan2018architectural,jia2016understanding,kasture2016tailbench,hmc_sim,cashmc,SiNUCA_HPCC,Thomas_CortexSuite_IISWC_2014,hadidi2017demystifying,mcpat_bad,panda2001systemc,mathew2017bank,adolf2016fathom,energy-roofline-model,srivastava1994atom,moudgill1998anapproach,bhargava1999accurately,austin2002simplescalar,kleinosowski2002minnespec,sherwood2002automatically,skadron2003challenges,hamerly2005simpoint,luk2005pinbuilding,yi2005improving,bhansali2006framework,nagpurkar2008workload,fritts2009mediabench,li2009mcpat,li2010design,carlson2011sniper,gutierrez2011fullsystem,chatterjee2012usimm,poremba2012nvmain,ahn2013mcsima+,huang2014moby,parasyris2014gemfi,roberts2014faultsim,jung2015dramsys_a,khairy2020accel,francismezger2018araspberry,patel2021harpartifacts}
\providecommand{\citeARCHTOOLS}{\expandafter\cite\expandafter{\keysARCHTOOLS}}

\providecommand{\keysENERGYTECH}{mutlu.imw13,hong2010memory,strukov2008,wong2012,dennard1974design,sabry2015abundant,denning.2016,gonzalez1996energy,rotem2011power,haj2020flexwatts,wu2005voltage,mallik2006user,kim2008system,schmidt1998wafer,kagawa2016novel,gopireddy2019m3d,mitra2018vlse,hwang2018cmos,mitra2015nano,lau2023recent,kim2023van,ebrahimi2014monolithic,sabry2019n3xt,chua.tct71,lefurgy.2003,ware.2010,fong2015spin,TSV,sevilla2022compute,garello2014ultrafast,yu2016emerging,gallagher2019recent,schaller1997moore,sakurai1993closedform,mizuno1994experimental,frank2001device,roy2003leakage,wang2003electrical,chang2005stable,davis2005demystifying,friedberg2005modeling,wann2005sram,leung2006systeminpackage,zhao2006newgeneration,association2007process,chen2008thenext,guo2009largescale,kim2011variationaware,itrs2013international,yoon2013flash,itrs2015more,lee2016technology,yang2013memristive}
\providecommand{\citeENERGYTECH}{\expandafter\cite\expandafter{\keysENERGYTECH}}

\providecommand{\keysGENOMICS}{ghiasi2026sage,alkan.naturegenetics09,alser-bioinformatics-2017,altschul-jmb-1990,cali-micro-2020,eris2025rawbench,firtina2023rawhash,firtina2024rawhash2,firtina2024rawsamble,lander-nature-2001,lindegger2024rawalign,loving-bioinformatics-2014,papageorgiou2018genomic,xin-bioinformatics-2015,rautiainen2019bit,bhukya2011exact,dandass2008accelerating,alser2020accelerating,alser2022molecules,zook2016extensive,sayers2021database,goodwin2016coming,glenn2011field,reuter2015high,lappalainen2019genomic,Needleman1970Ageneral,li2018minimap2,turakhia2018darwin,fujiki2018genax,li2009fast,alser2019shouji,bitwise-alignment,gotoh1982improved,paten2017genome,pevzner2001eulerian,ameur2019goodbye,rakocevic2019fast,kaye2021genome,eizenga2020pangenome,cali2022segram,alonso2024bimsa,marco2023optimal,marco2021fast,cali2018nano,alser2021technology,mutlu2023accelerating,lindegger2023scrooge,lindegger2022algorithmic,xin.bmcgenomics13,xin.oss.bioinformatics15,lee.methods14,bingol2024gatekeeper,cavlak2024targetcall,firtina2024aphmm,singh2024rubicon,wood2019improved,lapierre2020metalign,chaisson2012mapping,liu20173d,ahmed2016comparison,appuswamy_ipdpsw2018,doblas2023gmx,treangen2012repetitive,kaplan2017aresistive,angizi2020exploring,angizi2020pimaligner,hanhan2022edam,lou2020helix,chen2020parc,hhrlich2011metahit,sunagawa2015structure,fierer2017embracing,FindeR19PACT}
\providecommand{\citeGENOMICS}{\expandafter\cite\expandafter{\keysGENOMICS}}

\providecommand{\keysDBANALYTICS}{bloom1970space,chan1998bitmap,goodwin-SIGIR-2017,graf2020xor,graf2022binary,idreos2012monetdb,jia2017understanding,kocberber2013meet,li-sigmod-2013,li-vldb-2014,myers-jacm-1999,oneil-ideas-2007,panda2014data,stonebraker2013voltdb,wu-icde-1998,wu2014q100,nambiar2006making,hsu2001characteristics,olson2020approach,shao2007bitmap,wu2009fastbit,pelkonen2015gorilla,koudas2004flexible,gadepally2016storage,erdem2016tree,le2012memory,ahmed2014hardware,tsai2015big,ceri1985translating,zhu2018matrix,baeza1992new,wu1992fast,yeh2016matrix,yustaring,Teubner:2013:MHJ:2510649.2511320,RDD,kallman2008h,boncz.1999,ailamaki1999dbmss,wu2013navigating,harizopoulos2008oltp,lehman1981efficient,bicompression,ChungDL13,sql-htap,lee2017parallel,snappy-data,sahay2008real,ta2016big,huang2020tidb,sap-hana-evolution,peloton,htap-survey,hyper,ankerdb,batchdb,lahiri2015oracle,awan.2015,awan.2016,yasin.2014,hsieh2018focus,balkesen_TKDE2015,yoo_iiswc2009,sirin_damon2017,balkesen2013multi,stonebraker2013bigdata,Copeland_1985,Manegold_2000,boncz_2005,boncz_2013,Abadi_2009,dhindsap_2012,chen2014big,labrinidis2012challenges,fang1998computing,cohen2003spectral,karp2003asimple,dean2004mapreduce,wu2005fastbit,bonomi2006animproved,ranger2007evaluating,vandurme2009probabilistic,cooper2010benchmarking,li2012compression}
\providecommand{\citeDBANALYTICS}{\expandafter\cite\expandafter{\keysDBANALYTICS}}

\providecommand{\keysGRAPH}{beamer-SC-2012,low.vldb12,danisch2018listing,li2020ordering,gianinazzi2021parallel,jabbour-kcsl-2018,salihoglu2013gps,shi2018graph,luo2010effective,rmat,graphgowalla,ligra,Seraph,harshvardhan.pact14,hong.asplos12,malewicz.sigmod10,tian.vldb13,kyrola2012graphchi,nguyen2013lightweight,qiu2018real,gonzalez.osdi12,umuroglu.2015,xu.2014,bulucc2011combinatorial,yan2019alleviating,basak2019analysis,ainsworth2016graph,kaushik2021gretch,nilakant2014prefedge,besta2021graphminesuite,west2015hybrid,zheng2020distdgl,graph_mining1,graph_mining2,graph_clustering,bron-kerbosch}
\providecommand{\citeGRAPH}{\expandafter\cite\expandafter{\keysGRAPH}}

\providecommand{\keysMLALGO}{LSTM,qlearning_ML_1992,reinforce1992,wang2020survey,aiolli2013efficient,rastegari2016xnor,hubara2016binarized,minaee2021image,maulud2020review,sarangdhar2017machine,akbar2017predictive,martin2022iot,sivasankari2022detection,dedeturk2020spam,chang2008partitioned,wijaya2016hybrid,han1995influence,bo2019cluster,breiman2001random,pedregosa2011scikit,hinton1987learning,abadi2016tensorflow,sutton1999policy,liang2016deep,mnih2013playing,silver2016mastering,silver2017mastering,geurts2006extremely,Lloyd82leastsquares,calinski1974dendrite,hubert1985comparing,baldi2014searching,elkan2003using,vassilvitskii2006k,dunner2018snap,he2016deep,lecun1998gradient,stich2018sparsified,bottou2010large,jiang2021towards,zhou2020towards,zinkevich2010parallelized,mcdonald2010distributed,dekel2012optimal,li2014communication,MAL-016_Boyd_ADMM,yu2019parallel,wang2017memory,chin2015fast,chin2015learning,geman1992neural,zhang2019mllib,liu2020distributed,lian2017can,lan2020communication,wang2023cocktailsgd,alistarh2017qsgd,strom2015scalable,dettmers2022gpt3,xi2023training,paszke2019pytorch,xue2024repeat,robbins1951stochastic,li2014efficient,boser1992training,cortes1995support,huang2005using,sirb2016consensus,zhou2017kunpeng,quah2008real,rosenblatt1958perceptron,varmedja2019credit,kannan2016smart,oliveira2016computer,lecun.cognitiva1985,gers.icann1999,lrcn,rcnn-google,karpathy2015deep,gru,kanai2017preventing,graves.icmlworkshop2012,transducer3,he.icassp2019,pinheiro.icml2014,liang.cvpr2015,vaswani2017attention,xingjian2015convolutional,xu2015show,sutskever2014sequence,srivastava2015unsupervised,graves2013hybrid,rcnn-caption,crnn2,crnn,rcnn-weather,greff.tnnls2017,hochreiter.neco1997,szegedy2015going,zeiler2014visualizing,russakovsky2015imagenet,lecun1989handwritten,gu2018recent,li2015convolutional,qin2016joint,jiang2017face,simonyan2015very,fukushima.biologicalcybernetics1980,alexnet2012,he2020sparse,zhang2016colorful,karpathy2015unreasonable,rumelhart.nature1986,xiang2017binary,qiao2020stbnn,chen2021bnn,lin2017towards,deng2012mnist,ren2015exploring,chen2015deepdriving,zhao.ietits2017,raffel2020exploring,milyaev2013image,denton2014exploiting,giurgiu2017predicting,hubara2017quantized,khoram2018adaptive,hong2019terminal,nguyen2020anapproximate,li2020sample,wang2014energy,hamilton2017inductive,goodfellow2014generative,liu2019fault}
\providecommand{\citeMLALGO}{\expandafter\cite\expandafter{\keysMLALGO}}

\providecommand{\keysHDC}{karunaratne-nature-2020,kanerva-congcomp-2009,imani-hpca-2017,lee-fnins-2020,ge2020classification,kang2015energy,roy2019towards,sharad2013ultra,fan2015hierarchical}
\providecommand{\citeHDC}{\expandafter\cite\expandafter{\keysHDC}}

\providecommand{\keysHEFOUND}{Brakerski12ScaleInv,bgv12,fauzi2022ind,marcedone2014obfuscation,cryptoeprint:2024/1587,lopez2017multikey,lee2019security,Regev09LWE,aharonov2005lattice,arora1997hardness,cheon2017homomorphic,fontaine-eurasipjis-2007,bossuat2024security,alaya2020homomorphic,lpr10,gentry09,moore2014practical,naehrig2011can,regev2010learning,chillotti2016faster,AAUC18Survey,KimPolyakovZucca21,pedrouzo2021revisiting,bonnoron2017somewhat,silverberg2013fully,DGHV10,gomathisankaran2011horns,gentry2011implementing,tourky2016homomorphic,chase2017security,ogburn2013homomorphic,chaudhary2019Analysis,lyubashevsky2013toolkit,chillotti2020tfhe,shihab2018design,ducasfhew,boura2020chimera,RAD78PrivacyHomo,BV11LWEFHE,GSW13,Peikert16Decade,BV11RLWE,CGGI20TFHE,Marcolla22Survey,smart2010fully,mankali2025glitchfhe,GHS12AES,SlotCoeffBGVBFV24,CKLS21LWEConvert}
\providecommand{\citeHEFOUND}{\expandafter\cite\expandafter{\keysHEFOUND}}

\providecommand{\keysHEALGO}{lu2021pegasus,chen2018homomorphic,li2018lazy,chen2019efficient,yasuda2015new,bon2024optimized,gentry2012better,gentry2012fully,chillotti2021improved,chillotti2021programmable,chillotti2017improving,halevi2019improved,bajard2016full,yasuda2014practical,chillotti2017faster,lee2021high,kim2022approximate,gai2017blend,qin2019addition,castryck2018homomorphic,smart2014fully,CHKKS18Bootstrap,micciancio2018ring,liu2023amortized,bae2024bootstrapping,drucker2024bleach,iz21,CHKKS18FullRNS,CCS19ImprovedBootstrap,HS15HElibBoot,MP21BootstrappingFHEW,HS14AlgorithmsHElib,HS18FasterLin,Bossuat21EUROCRYPT,satriawan2023conceptual,alexandru2025general,li2024evalcomp,han2020better,brakerski2013packed,Cheon19ChebyshevACrypt,Bae22MetaBTS,cheon2024dacapo,Kim22EvalRound,BKSS24DiscreteCKKS,AP13QuasilinearBoot,GV23BGVBootRevisited,GIKV23PolyModBoot,RelaxedFuncBootBGV24,KSS24BFVBootCKKS,HHC19ImprovedDFTBoot,LLKK22HighPrecErrVar,BTP22BootNegligibleFail,CHKS25SHIP,OverModRaise25CIC,NeuJeans23CRYPTO,HERMES23CRYPTO,Grafting25CCS,LMP22LargePrecSign,LMK23EfficientFHEWBoot,NTRU4ms24TCHES,BlockBinaryTFHE23ASIACCS,TFHEAutomorphBoot25ASIACRYPT,JW22LibTFHE,XZDDF23FastBlindRot,BootSurveyCybersec25,BootOptSurveyCybersec26}
\providecommand{\citeHEALGO}{\expandafter\cite\expandafter{\keysHEALGO}}

\providecommand{\keysHESW}{mouchet2020lattigo,ebel2025orion,chillotti2020concrete,polyakov2017palisade,dathathri2019chet,dathathri2020eva,ChenLainePlayer17SEAL,TenSEAL21,IbarrondoViand21Pyfhel,nGraphHE19,nGraphHE2_19,Cingulata15,Porcupine21PLDI,HECO23,Fhelipe24PLDI,ViandJattkeHithnawi21SoKCompilers,Marble18,singh2025efficient,GPUFHEFramework26ASPLOS,FHEFusion26CGO,FHECompilersSurvey25Cybersec}
\providecommand{\citeHESW}{\expandafter\cite\expandafter{\keysHESW}}

\providecommand{\keysHEAPPS}{pulido2021privacy,celsystems2021he,verma2022efficient,kim2021efficient,titus2018sig,park2019secure,mr2016homomorphic,mahato2023comparative,bonte2020homomorphic,kumar2022homomorphic,wang2015generalized,hariss2017fully,aziz2024secure,petrean2024homomorphic,kim2016efficiency,cheon2015search,kim2017private,yasuda2014privacy,barni2010privacy,ren2016secure,lu2014confidentiality,dawoud2014privacy,wood2020homomorphic,kim2015private,HEDA22,boneh2013private,el2015challenges,HE3DB23,zhang2024arcedb,wibawa2022bfv,ding2017encrypted,fiore2014efficiently,yaji2018privacy,catak2020practical,doroz2016homomorphic,al2020towards,pradel2021privacy,alexandru2020cloud,raj2020web,stoian2023deep,sanyal2018tapas,lagesse2021you,brutzkus2019low,juvekar2018gazelle,bourse2018fast,yasuda2013secure,Delphi20,LeeMPCNN22,engorgio25,SealPIR18,OnionPIR21,Spiral22,SimplePIR23,KimEtAl21Genotype,GraepelLauterNaehrig12,CryptoGCN22,SavPoseidon21,TawoseHE23,cheon2019polynomial,lee2022privacy,gilad2016cryptonets,Lee22PPMLCACM,Potey16HECloud,WPC25CCS,CipherPrune25ICLR}
\providecommand{\citeHEAPPS}{\expandafter\cite\expandafter{\keysHEAPPS}}

\providecommand{\keysHEACCEL}{ciphermatch25,ozcan2024heongpu,suzuki2023designing,reagen2021cheetah,gupta2023evaluating,ding2026apache,reis2020computing,gupta2021accelerating,zhou2025fhemem,mwaisela2024evaluating,nam2025affinity,fan2025fast,dai2016cuhe,dai2014accelerating,cousins2014fpga,su2022highly,bts22,al2020multi,cousins2016designing,ozturk2016custom,agrawal2023fab,meftah2022towards,mert2019design,syafalni2022efficient,de2021does,jayet2015polynomial,craterlake22,f1_21,Jung21CKKS100x,wang2014accelerating,chen2024hmc,wang2012accelerating,wang2013exploring,nabeel2023cofhee,wang2023he,morshed2020cpu,cao2014high,cao2015optimised,cao2013accelerating,roy2018hepcloud,RoyTuran19HPCA,ark22,pal2023fully,turan2020heaws,sharp23,gupta2022memfhe,chen2014high,wang2013fpga,poseidonndp24,park2025fhendi,kim2025anaheim,TensorFHE23HPCA,Shen23CARM,Badawi18GPUFV,HEAX20,TuranRoy20HEAWS,poseidon23,FxHENN23HPCA,FAST25FPGA,MAD23,basalisc23,SoKFHEAccel24,CiMHE19,wang2026fheins,barik2026long,hexl,heaan,bpntt,dramaton,park2023ntt,ozcan2023homomorphic,xiang2023fast,jayashankar2025cinnamon,sun2025sliding,Trinity24MICRO,Alchemist24DAC,WarpDrive25HPCA,Neo25ISCA,HAWK25MICRO,Falcon26ASPLOS,MNEMOS26ISCA,HierarchicalGPUFHE26ISCA,NTPFPGA26HPCA,LPHenn25Cybersec,FHEMultiChiplet25CASES,Libra26Security,UnderstandingGPUFHE25Cybersec,TensorFHEPlus25TC,BitwiseNTT26TCAD,BarrettMult25TCAD,FlexModMult26ISCAS,AllMod25DAC,BleakFutureStorageFHE25APPT}
\providecommand{\citeHEACCEL}{\expandafter\cite\expandafter{\keysHEACCEL}}

\providecommand{\keysPETOTHER}{ziegeldorf2017bloom,kales2019mobile,ion2017private,pu2019two,giraud2017practical,poh2017searchable,sedghi2010searching,wei2022secure,verma2019hybrid,moataz2018substring,grubbs2017leakage,faber2015rich,leontiadis2018storage,chase2015substring,guo2024gridse,goldreich1987towards,song2000practical,chen2018labeled,chor1998private,yaogenerate,essex2019secure,shahandashti2012private,yao,mainardi2019privacy,hahn2018practical,kerschbaum2015frequency,moataz2013boolean,tan2021cryptgpu,damgaard2012multiparty,de2013secure,hazay2010computationally,baron20135pm,zarezadeh2020efficient,pinkas2019efficient,chandran2022circuit,chen2017fast,PipeZK21ISCA,SecureML17,ABY3_18,VIPBench21,franklin1996design,melzi2024overview,aziz2022privacy,DSZ15ABY,ABY2_21,MOTION22,Keller20MPSPDZ,BGI15FSS,BGI16FSSImproved,CGRRS19EzPC,CrypTen21,HLHD22Cheetah,BCGI18PCG,GI14VOLE,Groth16SNARK,CBBZ23HyperPlonk,AST24Jolt,STW24Lasso,GLSTW23Brakedown,AHIV17Ligero,KST22Nova,KS24HyperNova,BBBPWM18Bulletproofs,LWYCFCWC23cuZK,DRG24SZKP,DMABKGR25zkSpeed,SHEAGDA24NoCap,Circom23,ZoKrates18,DMNS06DP,Mironov17RDP,Abadi16DPSGD,USCensusDP22,ErlingssonPK14RAPPOR,McMahan17FedAvg,McMahan18DPLM,Bonawitz17SecAgg,ANTACE24,RingORAM21HPCA}
\providecommand{\citePETOTHER}{\expandafter\cite\expandafter{\keysPETOTHER}}

\providecommand{\keysCRYPTO}{chang2011workload,daemen1999aes,devadas2022designing,han-spie-1999,kim-hpca-2018,manavski-spcom-2007,tuyls-springer-2005,canteaut2005symmetric,hellman2002overview,abdullah2017advanced,han1996improved,amounas2012ecc,banerjee2020ecc,biryukov-asiacrypt-2009,liestyowati2020public,mohsen2018performance,akleylek2016efficiency,bisheh2021high,fritzmann2019efficient,kipnis1999cryptAnalysis,tan2019ring,xor2,rivest1978method,elgamal1985public,paillier1999public,bosselaers1993comparison,barrett1987implementing,1802.shs,enc1,wolkerstorfer2002anasic,arnold2004theibm,zoltak2004vmpc,fiskiran2005onchip,taylor2011behind,yang2014163a,liu2015experimental,tehranipoor2015dram_based,yan2015anovel,ye2015opuf,zhang2015highly,anagnostopoulos2016lowtemperature,danger2016pufs,sutar2016dpuf,tehranipoor2016drambased_intrinsic,tehranipoor2016robust,vatajelu2016sttmrambased,xiong2016runtime,zeitouni2016remanence,aysu2017anew,eckert2017drng,liu2017acropuf,pang2017optimization,sutar2017memorybased,tang2017adram,tehranipoor2017investigation,wang2017current,anagnostopoulos2018anoverview,schaller2018decaybased,sutar2018dpuf,talukder2020towards,yue2020drambased_authentication,islam2022signature,li2023fphammer}
\providecommand{\citeCRYPTO}{\expandafter\cite\expandafter{\keysCRYPTO}}

\providecommand{\keysSECHWSYS}{zaddach2013backdoor,huang2017flashguard,baek2018ssdinsider,hajiabadi2025cassandra,lee2005architecture,lemay2021cryptographic,wang2022eager,chowdhuryy2023dshield,ahn2020sgxssd,juffinger2025secret,juffinger2025hmb,reidys2022rssd,shaikh2016attacks,duncan2015overview,moghaddam2013comparative,kumar2019review,gruschka2010attack,bella2022study,li2019leveraging,fathullah2022review,pessl2016drama,fournaris2017exploiting,poddebniak2018attacking,carre2018openssl,bostanci2025revisiting,glitch-vu,gu2016leveraging,shapiro.sosp99,shapiro.usenixatc02,bosman.2016,lofstrom2000icidentification,gutmann2001data,gassend2002silicon,pappu2002physical,govindavajhala2003using,suh2003efficient,lee2004atechnique,lim2005extracting,duc2006cryptopage,tuyls2006readproof,guajardo2007fpga,guajardo2007physical,holcomb2007initial,su2007a16pjbit,suh2007physical,safari2008tcgplatform,halderman2008lest,hammouri2008unclonable,kumar2008thebutterfly,maes2008intrinsic,majzoobi2008testing,mcgregor2008braving,ozturk2008physical,ozturk2008towards,halderman2009lest,helinski2009aphysical,holcomb2009powerup,pyo2009dram_as,ruhrmair2009onthe,torrance2009thestateoftheart,huang2010ivec,james2010silicon,majzoobi2010fpga,muller2010aesse,pabel2010frozencache,vanderleest2010hardware,chhabra2011invmm,lee2011correcting,maiti2011theimpact,simmons2011security,bhargava2012reliability,katzenbeisser2012pufs,wang2012flash,cortez2013adapting,gruhn2013onthe,koeberl2013memristor,rose2013foundations,ruhrmair2013pufmodeling,yin2013design,zheng2013resp,che2014anonvolatile,henson2014memory,herder2014physical,hilgers2014postmortem,iyengar2014dwmpuf,keller2014dynamic,liu2014atrustworthy,xiao2014bitselection,bacha2015authenticache,chen2015exploiting,das2015mram,gao2015memristive,gu2015ultracompact,guan2015protecting,hashemian2015arobust,lindenlauf2015cold,burleson2016invited,costan2016intel,irazoqui2016mascat,rahmati2016probable,yitbarek2017cold,bu2018srasa,kocher2018spectre,lipp2018meltdown,saileshwar2018morphable,saileshwar2018synergy,schilling2018pointing,cheng2019cattmew,seol2019amnesiac,vila2019theory,villanuevapolanco2019cold,ainsworth2020theguardian,arikan2022processor,cai2022onthe,witchel2005mondrix,hajyahya2021ichannels,ajorpaz2022evax,PinSeshia19TrustZone,Foreshadow18,SGXStepBulck17,Shaikh11CloudAttacks,Duncan12Insider}
\providecommand{\citeSECHWSYS}{\expandafter\cite\expandafter{\keysSECHWSYS}}

\providecommand{\keysSTANDARDSWEB}{snai_sdc2021,jedecddr6,guide2011intel,mcginnis2017pci,filippo2012technology,openCAPI,van2019hoti,coughlin2021higher,dagum1998openmp,mpi,reddy2008neon,lomont2011introduction,advancedvalidationlabsavltesting,memoryadvanced,technologies16mb,mipstechnologies1994r10000,gwennap1997klamath,diefendorff1998jalapeno,diefendorff1998k7challenges,diefendorff1998xeon,gwennap1998alpha,micron1999tn0430,jedec2001arrhenius,semiconductor2004soft,isaac2008theremarkable,amd2009bkdg,corporation2009intel,cavicchi2010patent,commission2010competition,flamm2010theimpact,association2012jedec,jedec2012double,jedec2012lowpower,ross2012migrating,amd2013bkdg,consortium2014hybrid,jedec2014lowpower,corporation2015mobile,hynix2015366ball,jedec2015annex,jedec2016graphics,kaplan2016amdmemory,nvidia2016p100,nvidia2017nvidia,amd2018amdopteron,electronics2018mobile,microntechnology2018mobile,issi20208gbx16,jedec2020jesd235b,jedec2021graphics,corporation2022radhard,infineon2022radiation,jedec2022high,xilinx2022axihigh}
\providecommand{\citeSTANDARDSWEB}{\expandafter\cite\expandafter{\keysSTANDARDSWEB}}

\providecommand{\keysOTHER}{wolski2008using,farhat1991lagrange,chen2017psi,paterson1973number,harrison1964classification,jain1997identity,smith2010fast,yanowitz1989new,chen2013face,organick2020probing,goldman2013towards,arrhenius-zpc-1889,bruce-yuv-2000,su2012linear,larson2008analysis,davidian1987variance,jacquier2003geometric,zhao2019approximating,eyupoglu2015performance,sontag1985real,moenck1976practical,harvey2017faster,chan2010optimal,harvey2022polynomial,bookstein2002generalized,voorsluys2011introduction,xiao2022real,cayley1858ii,knuth1971optimum,vanhateren1998,dean2013tail,waldvogel1997,buell2013methodology,manuel2008efficient,amato2016yfcc100m,yfcc100m,aysal2009broadcast,boyd2005gossip,carli2010gossip,cooley1965algorithm,walther1971unified,volder1959cordic,churin1988camac,Abril07,naylor1990,chisholm2014adopting,alaee2021time,berndt1994using,esling2012time,poletto1999,al2011artificial,knowlton1966programmer,John98,ho2017efficient,delimitrou2018amdahl,CHO1998161,garey1972worst,azmat2015self,kessler2015elon,harris2015documents,burns2013sustainable,tarjan1976edge,yan2015characterizing,pooch1973survey,hartigan1979algorithm,etude,wright1921correlation,bhattacharyya1943onameasure,hamming1950error,smith1956various,hocquenghem1959codes,bose1960onaclass,reed1960polynomial,berger1961anote,forney1965concatenated,knowlton1965afast,morris1978counting,carter1979universal,bird1980tabulation,james1980monte,taylor1980redundancy,fischer1982finding,misra1982finding,rousseeuw1987silhouettes,williamson1989thebox,baker1990opening,kitchen1992game,cover1994elements,waldspurger1994lottery,inacio1996thedsp,biran1998thecambridge,matocha1998extended,ch2000surplus,ch2001deadline,rai2003analysis,qin2005rxtreating,nyirongo2006concatenated,mansour2007efficient,mcneely2007lowpower,aven2009identification,navi2009twonew,baek2010green,ieee2010isoiecieee,sun2010apipelined,wang2010design,lastname12011yetanother,wilcox2011mesa,wilcox2011tool,alkaldy2014anovel,lastname12015another,lastname12016avery,gong2017asurvey,hofmann2017lettervalue,kobayashi2017highlyreliable,suresh2017compiletime,besnard2019aframework,pinto2021amethodology,kirchhoff1859uber,kirchhoff1978verhaltnis,kirchhoff1860relation,mishchenko2006dag}
\providecommand{\citeOTHER}{\expandafter\cite\expandafter{\keysOTHER}}

\providecommand{\keysBFV}{ciphermatch25,Brakerski12ScaleInv,mouchet2020lattigo,chen2018homomorphic,ozcan2024heongpu,chen2019efficient,gupta2023evaluating,reis2020computing,al2020multi,mert2019design,syafalni2022efficient,halevi2019improved,wibawa2022bfv,KimPolyakovZucca21,bajard2016full,roy2018hepcloud,RoyTuran19HPCA,turan2020heaws,polyakov2017palisade,juvekar2018gazelle,iz21,boura2020chimera,chen2017fast,ChenLainePlayer17SEAL,TenSEAL21,IbarrondoViand21Pyfhel,Cingulata15,Porcupine21PLDI,Shen23CARM,Badawi18GPUFV,TuranRoy20HEAWS,hexl,ozcan2023homomorphic,GV23BGVBootRevisited,GIKV23PolyModBoot,RelaxedFuncBootBGV24,SlotCoeffBGVBFV24,KSS24BFVBootCKKS}
\providecommand{\citeBFV}{\expandafter\cite\expandafter{\keysBFV}}

\providecommand{\keysCKKS}{lu2021pegasus,mouchet2020lattigo,ozcan2024heongpu,chen2019efficient,ebel2025orion,cheon2017homomorphic,ding2026apache,fan2025fast,bts22,agrawal2023fab,de2021does,craterlake22,f1_21,Jung21CKKS100x,ark22,sharp23,lee2021high,kim2022approximate,dathathri2019chet,dathathri2020eva,park2025fhendi,kim2025anaheim,CHKKS18Bootstrap,bae2024bootstrapping,drucker2024bleach,boura2020chimera,CHKKS18FullRNS,CCS19ImprovedBootstrap,TenSEAL21,IbarrondoViand21Pyfhel,nGraphHE19,nGraphHE2_19,Fhelipe24PLDI,LeeMPCNN22,CryptoGCN22,SavPoseidon21,Bossuat21EUROCRYPT,TensorFHE23HPCA,Shen23CARM,HEAX20,poseidon23,FAST25FPGA,MAD23,alexandru2025general,li2024evalcomp,hexl,heaan,han2020better,xiang2023fast,jayashankar2025cinnamon,Lee22PPMLCACM,Cheon19ChebyshevACrypt,Bae22MetaBTS,cheon2024dacapo,Kim22EvalRound,BKSS24DiscreteCKKS,Trinity24MICRO,Alchemist24DAC,WarpDrive25HPCA,Neo25ISCA,FHEFusion26CGO,TensorFHEPlus25TC,WPC25CCS,KSS24BFVBootCKKS,HHC19ImprovedDFTBoot,LLKK22HighPrecErrVar,BTP22BootNegligibleFail,CHKS25SHIP,OverModRaise25CIC,NeuJeans23CRYPTO,HERMES23CRYPTO,Grafting25CCS,BootSurveyCybersec25}
\providecommand{\citeCKKS}{\expandafter\cite\expandafter{\keysCKKS}}

\providecommand{\keysTFHE}{lu2021pegasus,bon2024optimized,aziz2024secure,petrean2024homomorphic,ding2026apache,nam2025affinity,chillotti2016faster,chillotti2021improved,chillotti2021programmable,chillotti2017improving,morshed2020cpu,pradel2021privacy,gupta2022memfhe,chillotti2020concrete,chillotti2017faster,chillotti2020tfhe,stoian2023deep,sanyal2018tapas,bourse2018fast,ducasfhew,micciancio2018ring,liu2023amortized,boura2020chimera,CGGI20TFHE,MP21BootstrappingFHEW,singh2025efficient,Trinity24MICRO,Alchemist24DAC,MNEMOS26ISCA,LMP22LargePrecSign,LMK23EfficientFHEWBoot,NTRU4ms24TCHES,BlockBinaryTFHE23ASIACCS,TFHEAutomorphBoot25ASIACRYPT,JW22LibTFHE,XZDDF23FastBlindRot}
\providecommand{\citeTFHE}{\expandafter\cite\expandafter{\keysTFHE}}

\providecommand{\keysENCDB}{HE3DB23,zhang2024arcedb,HEDA22,engorgio25,jung2026nshedb,boneh2013private,kim2016efficiency,kim2017private,cheon2015search,TawoseHE23,kim2021efficient,ren2016secure,dawoud2014privacy,raj2020web}
\providecommand{\citeENCDB}{\expandafter\cite\expandafter{\keysENCDB}}

\providecommand{\keysENCGENOMICS}{kim2015private,titus2018sig,park2019secure,aziz2024secure,celsystems2021he,KimEtAl21Genotype,de2013secure,ziegeldorf2017bloom,wood2020homomorphic,aziz2022privacy}
\providecommand{\citeENCGENOMICS}{\expandafter\cite\expandafter{\keysENCGENOMICS}}

\providecommand{\keysENCGRAPH}{CryptoGCN22}
\providecommand{\citeENCGRAPH}{\expandafter\cite\expandafter{\keysENCGRAPH}}

\providecommand{\citesetAA}{\cite{KimEtAl21Genotype,LauterNaehrigVaikuntanathan11,GraepelLauterNaehrig12,CryptoGCN22,SavPoseidon21,nambiar2006making,chan1998bitmap,wu-icde-1998,oneil-ideas-2007,shao2007bitmap,hsieh2018focus,huang2020tidb,ankerdb,goodwin-SIGIR-2017,lee2017parallel,htap-survey,batchdb,peloton,pelkonen2015gorilla,sql-htap,lahiri2015oracle,li-vldb-2014,wu2014q100,yustaring,kocberber2013meet,li-sigmod-2013,le2012memory,Teubner:2013:MHJ:2510649.2511320,wu2013navigating,ChungDL13,sap-hana-evolution,balkesen2013multi,stonebraker2013bigdata,RDD,labrinidis2012challenges,hyper,Abadi_2009,bloom1970space,boncz.1999,ailamaki1999dbmss,wu2009fastbit,idreos2012monetdb}}%
\providecommand{\citesetAB}{\cite{RAD78PrivacyHomo,Regev09LWE,lpr10,gentry09,BV11LWEFHE,bgv12,SV14FHESIMD,GSW13,DGHV10,Brakerski12ScaleInv,gentry2011implementing,AAUC18Survey,Peikert16Decade,rivest1978method,elgamal1985public,paillier1999public,cheon2017homomorphic,chillotti2016faster,ducasfhew,chillotti2020tfhe,boura2020chimera,cryptoeprint:2024/1587,mankali2025glitchfhe,KimPolyakovZucca21,lyubashevsky2013toolkit,GHS12AES,BV11RLWE,aharonov2005lattice,bossuat2024security,Marcolla22Survey}}%
\providecommand{\citesetAC}{\cite{zhang2024arcedb,HE3DB23,engorgio25,jung2026nshedb,iz21,HEDA22,boneh2013private,kim2016efficiency,kim2017private,cheon2015search,TawoseHE23,kim2021efficient,ren2016secure,dawoud2014privacy,raj2020web}}%
\providecommand{\citesetAD}{\cite{SoKFHEAccel24,ark22,sharp23,bts22,f1_21,craterlake22,athena25,FAST25FPGA,WarpDrive25HPCA,park2025fhendi,kim2025anaheim,ding2026apache,zhou2025fhemem,fheins26,ciphermatch25,barik2026long,gupta2023evaluating,nam2025affinity,gupta2021accelerating,ozcan2024heongpu,mwaisela2024evaluating,Jung21CKKS100x,Falcon26ASPLOS,MNEMOS26ISCA,HierarchicalGPUFHE26ISCA,NTPFPGA26HPCA,Libra26Security,TensorFHEPlus25TC,BitwiseNTT26TCAD,BarrettMult25TCAD,fan2025fast,jayashankar2025cinnamon,Neo25ISCA,HAWK25MICRO,AllMod25DAC,chen2024hmc,Trinity24MICRO,Alchemist24DAC,agrawal2023fab,pal2023fully,poseidonndp24,TensorFHE23HPCA,Shen23CARM,poseidon23,FxHENN23HPCA,MAD23,basalisc23,bpntt,park2023ntt,reagen2021cheetah,HEAX20,gupta2022memfhe,dramaton,hexl,wang2012accelerating}}%
\providecommand{\citesetAE}{\cite{mutlu2022modern,boroumand.asplos18,mutlu2023dac,mutlu.nsfpim20,gholami2020ai,mutlu2019enabling,mutlu2025memory,mutlu2024memory,ghiasi2022alp,devic2022pim,mutlu2021intelligent,tang.micro17,wang.micro2016,balasubramonian-micro-2014,weinberg2005quantifying,saulsbury1996missing,jino1978magnetic,wulf1995hitting,ghose2019processing,mutlu2019processing,ghose2022road,Kim2018HowMC}}%
\providecommand{\citesetAF}{\cite{park2025fhendi,kim2025anaheim,ding2026apache,zhou2025fhemem,gomez2022benchmarking,singh2021fpga,wang2024ndsearch,park2024lpddr,li2024stream,ham2024low,schwedock2024leviathan,tianndpbridge2024,seo2024ianus,wang2023affinity,zhou2023dimm,eggermann202316,orenes2023dalorex,boroum2019conda,ahn2015scalable,ahn2015pim,denzler2021casper,niu2022isscc,ke2021near,kim2022aquabolt,lee20221ynm,feng2022menda,lee2021hardware,kwon202125,asgarifafnir,park2021trim,sun2021abc,sadredini2021sunder,gu2020ipim,newtonpim,oliveira2021anew,rezaei2020nom,jang2019charon,huang2019active,zhang2018minnow,drumond-isca-2017,patterson-ieeemicro-1997,kogge1994,gokhale1995processing,devaux2019true,kwon2022system,kim2021aquabolt,impica,oskin1998active,gao2016hrl,kim2016isca,asghari2016chameleon}}%
\providecommand{\citesetAG}{\cite{ghiasi2022genstore,ghiasi2024megis,mailthody2019deepstore,nadig2026conduit,ghiasi2026sage,flashcosmos22,AresFlash24,parabit21,ghiasi2026grains,Chen2025REIS,Park_ASPLOS2025,kim2025crossbit,lee2025aif,mahapatra2025rag,pan2024instattention,wong2025anvil,lincoln-hpca,jang2024smart,gouk2024dockerssd,kang2024isp,wang2024beacongnn,chen2024search_tcad,leepresto2024,mahapatra2024storage,Duffy_PVLDB2023,Kim_HPCA2023,li2023ecssd,yang2023lambda,li2023optimizing,ghiasi2026enabling,Soysal2025MARS,Lee_ISCA2022,Liang_DAC2022,hu2022ice,kang-tc-2021,kang-micro-2021,kim-fast-2021,park2021sas,Matam_ISCA2019,jun-isca-2018,koo2017summarizer,lee2017extrav,istvan2017caribou,gu2016biscuit,jo-vldb-2016,jun2015bluedbm,seshadri2014willow,do-sigmod-2013,tiwari-fast-2013,acharya-asplos-1998,keeton-sigmod-1998,riedel-vldb-1998,lee2020smartssd,insider19,barbalace2021computational}}%
\providecommand{\citesetAL}{\cite{gomez2022benchmarking,singh2021fpga,wang2024ndsearch,park2024lpddr,li2024stream,ham2024low,schwedock2024leviathan,tianndpbridge2024,seo2024ianus,wang2023affinity,zhou2023dimm,eggermann202316,orenes2023dalorex,boroum2019conda,ahn2015scalable,ahn2015pim,denzler2021casper,niu2022isscc,ke2021near,kim2022aquabolt,lee20221ynm,feng2022menda,lee2021hardware,kwon202125,asgarifafnir,park2021trim,sun2021abc,sadredini2021sunder,gu2020ipim,newtonpim,oliveira2021anew,rezaei2020nom,jang2019charon,huang2019active,zhang2018minnow,drumond-isca-2017,patterson-ieeemicro-1997,kogge1994,gokhale1995processing,devaux2019true,kwon2022system,kim2021aquabolt,impica,oskin1998active,gao2016hrl,kim2016isca,asghari2016chameleon,yuksel2024simultaneous,olgun2022pidram,mutlu2024memory,oliveira2024mimdram,yuksel2024functionally,hajinazar2021simdram,orosa2021codic,seshadri-micro-2017,GS-DRAM,seshadri-micro-2013,gao2022fracdram,rohbani-dac-2022,lee20223d,zahedi2022system,wan2022compute,jung2022crossbar,zhang2021max,truong-micro-2021,lin-vlsidat-2021,huang2021mixed,leitersdorf2021efficient,jain2020rxnn,kim2021colonnade,caminal2021cape,yuan2021forms,wen2020ckfo,lenjani_fulcrum_2020,xin-hpca-2020,ramanathan-micro-2020,wang-micro-2020,kim2020mvid,ankit2020panther,zha2020hyper,su202015,luo2020accelerating,luo2020benchmark,jiang2020c3sram,imani2020dual,jia2020programmable,challapalle2020gaas,angizi2019mrima,ankit2019puma,gao-micro-2019,fujiki-isca-2019,imani2019floatpim,deng-dac-2018,song2018graphr,fujiki-asplos-2018,eckert-isca-2018,angizi2018pima,li2018scope,li-micro-2017,aga-hpca-2017,song2017pipelayer,li-dac-2016,Shafiee-isca-2016,ping-isca-2016,gao2016draf,xin2019rocdrambased,borghetti2010memristive,kvatinsky2014imply,de2025proteus,leitersdorf2023aritpim,seshadri2017simple,seshadri-ieeecal-2015,ma20232,garzon20234,stone-tc-1970,kautz-tc-1969,angizi2019redram}}%

\newcommand{\sysname}{HESTIA}

\title{\sysname{}: Storage-Centric Algorithm-Hardware Co-Design\\ for Efficient Query Processing \\ on Homomorphically Encrypted Databases}

\author{
    Mayank Kabra\textsuperscript{1} \quad
    Harshita Gupta\textsuperscript{1} \quad
    Phillip Widdowson\textsuperscript{1} \quad
    Eirini Tzermpou\textsuperscript{1} \\
    Rakesh Nadig\textsuperscript{1} \quad
    Ataberk Olgun\textsuperscript{1} \quad
    Rakesh Kumar\textsuperscript{2} \quad
    Onur Mutlu\textsuperscript{1,3} \vspace{0.5em} \\
    \textsuperscript{1}\emph{ETH Z{\"u}rich} \quad
    \textsuperscript{2}\emph{NTNU} \quad 
    \textsuperscript{3}\emph{New York University}
}

\begin{document}
\bstctlcite{IEEEexample:BSTcontrol}  %

\maketitle

\sloppypar

\begin{abstract}
Homomorphic encryption (HE) enables relational queries to run directly on an
encrypted database without decryption, providing strong privacy \pw{guarantees} for \shorten{analytics} over sensitive data (e.g., financial or health records).
\textcolor{purple}{Filter-aggregate queries select rows using conditions called predicates and aggregate the matches.}
\hgc{However,} \mkc{query processing on homomorphically encrypted databases} suffers from two key \textcolor{purple}{limitations}.
\mkrev{\agy{First, \mkfb{prior encrypted \textcolor{purple}{database systems} fix the operand width of every column at encryption time, which forces a tradeoff between the} two critical relational filtering operations (\textcolor{purple}{equality and range} comparisons). \mkfb{\textcolor{purple}{The operand} values are fixed to 16 bits to keep equality cheap but make range comparisons deep and slow, whereas small sliced digits \textcolor{purple}{slow down equality but make range comparisons shallow}. \textcolor{purple}{Fitting a polynomial to each column's domain}} requires knowing every domain before encryption and still requires deep polynomials for wide columns.}}
Second, HE increases the database size by \mkrev{\mkfb{$100$--$1000\times$, so \textcolor{purple}{storage} I/O dominates execution time \textcolor{purple}{for large encrypted scans}.}}
\mkrev{\mkfb{\textcolor{purple}{Compute-centric and main-memory-centric accelerators still read ciphertexts across the external storage interface. Processing inside a solid-state drive (SSD) avoids that transfer, but the accelerator must fit the drive's power and thermal budget.} \textcolor{purple}{Existing} in-storage HE designs either cannot evaluate relational predicates or leave much of their logic idle~\textcolor{purple}{ while moving intermediate data within the SSD}.}}

\abs{We propose} \sysname{}, a storage-centric algorithm-hardware co-designed system \mkfb{for high-performance and energy-efficient} relational analytics on encrypted databases. \mkc{\sysname{} builds on two key ideas. First, \textcolor{purple}{\sysname{}} lays out each wide database column as small fixed-width digits before encryption\mkfb{. This replaces} one deep homomorphic comparison with several shallow ones and \mkfb{reduces} the number of \mkfb{costly} homomorphic multiplications. \abs{When a query tests several columns for equality,} \sysname{} merges \mkfb{them at runtime} into a single homomorphic \mkrev{equality \textcolor{purple}{test}\mkfb{ whenever its cost model predicts a gain},} further reducing the multiplication count.}
\mkrev{\mkfb{Second, because shallow predicates keep every ciphertext and \textcolor{purple}{its evaluation keys} small, \sysname{} fits \textcolor{purple}{the proposed} accelerator inside the power and thermal budget of a NAND-flash-based \textcolor{purple}{SSD}. The accelerator streams ciphertexts \textcolor{purple}{directly from NAND flash} and holds \textcolor{purple}{the active evaluation keys} in on-chip SRAM.}}

\mkrev{\shorten{\mkfb{\textcolor{purple}{We evaluate \sysname{} on} nine TPC-H and TPC-DS filter-aggregate queries. \textcolor{purple}{Our} software-only implementation outperforms \textcolor{purple}{state-of-the-art exact software} by $5.9\times$ on a CPU and $5.8\times$ on a GPU (up to $28.7\times$ and $57.5\times$\textcolor{purple}{, respectively}). Our \textcolor{purple}{modeled} in-SSD accelerator further outperforms the GPU \textcolor{purple}{running the same algorithm} by $152\times$ and the best-performing prior \textcolor{purple}{ASIC configured with a $15.6$\,GB/s storage link} by $1.5\times$ on average, and reduces energy consumption by $23.6\times$.}}}

\end{abstract}

\section{Introduction}
\label{sec:intro}

Many cloud applications \mksnp{run \emph{relational queries}} over highly sensitive data, such as financial transactions, electronic health records, and business data~\citesetAA{}. \mksnp{\textcolor{purple}{A filter-aggregate query} selects the database rows that satisfy a set of conditions and aggregates them into a result (e.g., \emph{``the total revenue of all orders shipped in 1994 with a quantity below 24''}~\cite{tpch}).} Traditional encryption schemes (e.g., AES~\cite{DR02AESRijndael}) \textcolor{purple}{protect records at rest. Decrypting the records for computation exposes plaintext} in untrusted or shared environments~\cite{Bella22CloudThreats}. \emph{Homomorphic encryption (HE)}~\citesetAB{} \mksnp{eliminates this exposure} by evaluating relational queries directly on \mksnp{encrypted data} (\S\ref{sec:bg-he}).

\mkrev{\mkfb{Each \textcolor{purple}{filtering} condition in a relational query is a \emph{predicate}, \textcolor{purple}{such as a range comparison} (e.g., quantity $<24$) or an equality (e.g., ship year $=1994$). \textcolor{purple}{Arithmetic HE schemes can add and multiply encrypted values (ciphertexts). To compare a database value with a query constant, we subtract their ciphertexts and evaluate a polynomial on the encrypted difference. The polynomial tests for zero in an equality comparison and uses the sign of the difference in a range comparison}~\cite{iz21,KimPolyakovZucca21} (\S\ref{sec:bg-pred}). \textcolor{purple}{A predicate's multiplicative depth is the length of the longest chain of sequential homomorphic multiplications ($\mathrm{HMul}$s). Comparing wider values can require deeper circuits. Deeper circuits need more primes in the ciphertext modulus chain (RNS limbs), which increases ciphertext size and the amount of arithmetic and auxiliary metadata needed during evaluation.}}}

Unfortunately, homomorphic operations, especially $\mathrm{HMul}$, are $10^4$--$10^5\times$ slower than their unencrypted counterparts on CPUs~\citecat{barrier_fhe_overhead}. \mkfb{Prior works adopt one of \textcolor{purple}{the} two strategies to improve the performance of HE. (1)}~\emph{Algorithmic} works (e.g.,~\citesetAC{}) build encrypted database \mksnp{systems that reduce the $\mathrm{HMul}$ count of each query.} \textcolor{purple}{For example, digit decomposition reduces the degree of the comparison polynomials~\cite{iz21}.} \mksnp{(2)}~\emph{Hardware} works (e.g.,~\citesetAD{}) propose custom accelerators that deploy thousands of parallel compute lanes and \mkfb{reduce or hide the data movement, which improves both the performance and the energy efficiency} (\S\ref{sec:bg-ssd}, \S\ref{sec:key-related}). \textcolor{purple}{Two costs remain for large encrypted scans. The operand layout determines the cost of evaluating predicates, and the location of the accelerator determines how far ciphertexts must travel.}

\textbf{Key Problem 1.} \mkfb{\emph{\textcolor{purple}{A fixed operand width forces a tradeoff between equality and range comparisons.}}} \mkrev{\mkfb{NSHEDB~\cite{jung2026nshedb} encodes every column as a $16$-bit value by padding zeros, \textcolor{purple}{even when the values in a column need only $3$--$4$ bits.} \textcolor{purple}{Fermat equality ($\mathrm{EQ}$) uses $16$ squarings at \textcolor{purple}{NSHEDB's native} plaintext modulus $t{=}65537$. Range comparison ($\mathrm{LT}$) evaluates a sign polynomial over the valid differences between the operands (\S\ref{sec:bg-pred}). The polynomial degree grows with the operand domain. Unsliced values keep $\mathrm{EQ}$ inexpensive, while slicing wide values requires combining digit equality tests and makes $\mathrm{LT}$ shallower. The data owner chooses the stored layout before encryption} (\S\ref{sec:motiv-algo}). Hence, an efficient algorithm that captures the benefits of both layouts is required.}}

\textbf{Key Problem 2.} \emph{\textcolor{purple}{The external storage interface can limit scans of encrypted columns that exceed available memory.}} HE increases \textcolor{purple}{the database size} by $100$--$1000\times$~\cite{jung2026nshedb,HE3DB23}, which \textcolor{purple}{increases} data movement between storage, main memory, and compute units~\citesetAE{}. Prior compute-centric (e.g.,~\cite{sharp23,ark22,bts22,f1_21,FAST25FPGA,craterlake22}) and main-memory-centric (e.g.,~\citesetAF{}) designs reduce \textcolor{purple}{compute and memory-level data movement costs. When the encrypted columns being scanned exceed available memory, the accelerator must read those columns from storage (\S\ref{sec:motiv-io}). In our model, the external storage link limits Athena~\cite{athena25} and FHENDI~\cite{park2025fhendi} to $1$--$36\%$ logic utilization on scan-heavy queries (\S\ref{sec:eval-hw}).}

Storage-centric computing reduces \textcolor{purple}{the data movement bottleneck} by performing computation inside storage systems~\citesetAG{}. \textcolor{purple}{An in-SSD accelerator reads ciphertexts over the internal NAND flash interface. The accelerator shares the SSD power and thermal budget, which limits how much compute and SRAM can be provisioned. Prior storage-centric designs face two limitations for these workloads. \emph{First}, CIPHERMATCH~\cite{ciphermatch25} performs homomorphic addition for string matching, so homomorphic comparisons that require multiplication must execute elsewhere. \emph{Second}, in our mapping of \sysname{} predicates to FHEIns~\cite{fheins26}, \textcolor{purple}{the evaluation keys and intermediates exceed} the SRAM of each channel-level accelerator. The resulting transfers to internal SSD DRAM limit compute utilization (\S\ref{sec:motiv-codesign} and \S\ref{sec:eval-hw}).}

\textbf{Our goal} is to enable \mkrev{high-performance\mkfb{ and} energy-efficient} \textcolor{purple}{exact filter-aggregate query processing} on homomorphically encrypted databases. To this end, we propose \sysname{},
a new storage-centric algorithm-hardware
co-designed system~\textcolor{purple}{ that reduces predicate evaluation cost and uses the resulting smaller working set to execute queries inside the SSD.}

\textbf{Key Insight.} \textcolor{purple}{Shallower predicates need fewer ciphertext limbs, which reduces both ciphertext size and the auxiliary metadata needed for homomorphic multiplication. The smaller working set fits in on-chip SRAM, reducing transfers to the SSD's internal DRAM. Matching the on-chip memory to this working set lets \sysname{} process ciphertexts inside the drive within its power and thermal budget.}

\textbf{Key Algorithmic Approach.} \mkl{\sysname{} \textcolor{purple}{reduces comparison latency and the number of homomorphic multiplications needed to evaluate $\mathrm{EQ}$ and $\mathrm{LT}$ from} a \emph{single} encrypted database layout, in two steps. \emph{First},
building on~\cite{iz21}, \sysname{} slices each database column \textcolor{purple}{into small fixed-width digits} \emph{before} encryption, replacing one large-degree polynomial (for $\mathrm{LT}$) with several low-degree polynomials followed by lexicographic
aggregation~\cite{iz21}. 
\emph{Second}, \sysname{} \textcolor{purple}{packs the digits from several columns into a single value per slot at query time when the query requires all corresponding equality conditions to hold, replacing separate $\mathrm{EQ}$ checks} with a \emph{single} \mkfb{Fermat zero-test}~\cite{KimPolyakovZucca21,jung2026nshedb}. \textcolor{purple}{Our cost model estimates the latency of each plan using the platform's homomorphic multiplication latency at each ciphertext level and its data bandwidth (\S\ref{sec:algo-opt}). \sysname{} merges the digits when the model predicts that the merged plan is faster than evaluating separate interpolation polynomials~\cite{sauer1995multivariate}.} Slicing is fixed
at encryption while merging is decided per query \mksnp{and per platform}, \textcolor{purple}{so \sysname{} stores the encrypted layout without knowing future queries and adapts the evaluation plan at runtime}~(\S\ref{sec:hestia}).}

\textbf{Key Hardware Mechanisms.} \textcolor{purple}{\sysname{} assigns each ciphertext limb to a compute lane. The lanes keep their active operands and partial accumulators in banked on-chip SRAM and share the SRAM capacity with the evaluation keys (\S\ref{sec:hw-scaling}).} \sysname{} scales this datapath to multiple lanes and connects \textcolor{purple}{the lanes} directly to the flash controllers under two principles. First, \sysname{} sizes its lanes and on-chip SRAM to the power and thermal budget of the SSD, because a larger accelerator \textcolor{purple}{can exceed} this budget and \textcolor{purple}{trigger} throttling, which lowers the NAND flash bandwidth. Second, \sysname{} exploits the ciphertext reuse inherent to predicate evaluation~\cite{PS73Polynomial,CCS19ImprovedBootstrap,Bossuat21EUROCRYPT,iz21}. \textcolor{purple}{The accelerator keeps the powers of a ciphertext (i.e., $z, z^2, \dots, z^d$) in on-chip SRAM for repeated use during weighted accumulation. Keeping the active data in SRAM reduces transfers to internal SSD DRAM. Our model estimates an average NAND flash bandwidth utilization of $71\%$ across the nine evaluated queries (\S\ref{sec:eval-hw}).}

\textbf{Key Results.} \textcolor{purple}{We measure the \sysname{} algorithm on a CPU and a GPU and model the performance of the full in-SSD accelerator (\S\ref{sec:meth}). We evaluate nine filter-aggregate queries from TPC-H and TPC-DS~\cite{tpch,tpcds} on a large encrypted database. We functionally validate one accelerator lane on the DaisyPlus OpenSSD platform~\cite{daisyplus}, which connects NAND flash directly to the FPGA.}
\mkfb{(i)}~\textcolor{purple}{The \sysname{} algorithm} outperforms \textcolor{purple}{state-of-the-art exact software, represented by the range-aware NSHEDB variant~\cite{jung2026nshedb} (\S\ref{sec:key-related}),} by $5.9\times$ on the CPU and by $5.8\times$ on the GPU.
(ii) We compare \sysname{}'s algorithm running on our proposed in-storage accelerator (\sysname{}-SC) against prior compute-centric~\cite{athena25}, \textcolor{purple}{main-memory-centric}~\cite{park2025fhendi}, and storage-centric~\cite{fheins26} systems. \textcolor{purple}{Our model estimates that \sysname{}-SC improves performance by $1.5\times$ and reduces energy consumption by $23.6\times$ over the best-performing prior ASIC with a $15.6$\,GB/s storage link. Both figures are geometric means across the nine queries (\S\ref{sec:eval}).}

This paper makes the following key contributions.
\squishlist

\item We propose the \sysname{} algorithm\textcolor{purple}{, which builds on Iliashenko and Zucca~\cite{iz21}. \sysname{} aligns digits of the same significance across database rows, so the algorithm combines digit comparisons without homomorphic rotations. The same encrypted layout supports query-time merging of equality tests and requires only the stored width of each column} (\S\ref{sec:hestia}).

\item We propose the \sysname{} hardware\textcolor{purple}{, an in-SSD accelerator for exact filter-aggregate queries that pairs a limb-parallel datapath with banked SRAM sized for the algorithm's active working set. The accelerator reads ciphertexts directly from NAND flash within the drive's power and thermal budget} (\S\ref{sec:hw}).

\item We evaluate the \sysname{} algorithm on \textcolor{purple}{CPU and GPU platforms}, functionally validate one accelerator lane on \textcolor{purple}{an FPGA-based SSD}, and evaluate the full accelerator with an analytical performance model \textcolor{purple}{that compares compute-centric, main-memory-centric, and storage-centric designs across nine filter-aggregate queries} (\S\ref{sec:meth}).
\squishend

\section{Background}
\label{sec:bg}

\subsection{Homomorphic Encryption}
\label{sec:bg-he}

Homomorphic encryption (HE)~\cite{gentry09} \pw{allows computation} on encrypted data without decryption.
\textcolor{purple}{Arithmetic HE schemes encode raw input (\emph{cleartext}) as a polynomial (\emph{plaintext}) and encrypt the plaintext to produce a \emph{ciphertext}.}

\label{sec:BFV_background}
\textcolor{purple}{In FHE, the plaintext polynomial $m(X)$ belongs to \(R_t=\mathbb{Z}_t[X]/(X^N+1)\), where $t$ is the plaintext modulus and $N$ is the power-of-two ring degree.}
\textcolor{purple}{When prime $t$ satisfies $t\equiv1\pmod{2N}$, the Chinese remainder theorem maps the coefficients to $N$ independent plaintext slots~\cite{SV14FHESIMD}, enabling SIMD batching.} \textcolor{purple}{FHE encrypts $m(X)$ into a pair of polynomials} \((\mathbf{c}_0,\mathbf{c}_1)\in R_Q^2\), \textcolor{purple}{where \(R_Q=\mathbb{Z}_Q[X]/(X^N+1)\) and \(Q\gg t\) is the ciphertext modulus. The pair satisfies} \(\mathbf{c}_0+\mathbf{c}_1s=m(X)+te\pmod{Q}\), where $s$ is the secret key and $e$ is encryption noise.
\textcolor{purple}{The residue number system (RNS)~\cite{halevi2019improved,bajard2016full} represents coefficients modulo $Q$ using $\ell$ word-sized prime moduli, one per RNS limb.}

\mkfb{HE schemes differ in the arithmetic they perform on these slots. BGV~\cite{bgv12} and B/FV~\cite{fan2012somewhat} perform \emph{exact} modular arithmetic on integers. CKKS~\cite{cheon2017homomorphic} performs \emph{approximate} arithmetic on real or complex numbers, trading exactness for a small numerical precision loss. In this work, we focus on exact arithmetic schemes (i.e., B/FV or BGV)}

\noindent \textbf{Homomorphic Operations.}
\mkfb{All three} schemes support homomorphic addition ($\mathsf{HAdd}$), multiplication ($\mathsf{HMul}$)\hghpca{, and \emph{homomorphic rotation ($\mathsf{HRot}$)}}. $\mathsf{HAdd}$ adds the two ciphertexts component-wise. $\mathsf{HMul}$ produces a three-component ciphertext \( (\mathbf{d}_0, \mathbf{d}_1, \mathbf{d}_2) \in R_Q^3 \) \textcolor{purple}{because the product contains a term in $s^2$.} \emph{Relinearization}~\cite{BV11LWEFHE} reduces the product to two components \textcolor{purple}{under the original key $s$}. \hghpca{$\mathsf{HRot}$ cyclically shifts the SIMD slots via a Galois automorphism, moving values across slots for operations such as rotate-and-sum aggregation.} \hghpca{The modular polynomial multiplications underlying these operations are computed with the \emph{Number-Theoretic Transform} (NTT)~\cite{cooley1965algorithm}, which is the dominant arithmetic kernel in HE and its hardware accelerators~\cite{SoKFHEAccel24,f1_21}.} \textcolor{purple}{Noise grows during evaluation, especially across multiplications. BGV manages noise by switching to smaller moduli~\cite{bgv12}. The modulus chain must support the circuit's multiplicative depth, the maximum number of sequential multiplications.} Bootstrapping~\cite{gentry2012better} \textcolor{purple}{refreshes a ciphertext when the remaining noise budget cannot support further operations}.

\textbf{Key switching.}
\textcolor{purple}{Relinearization and rotation use an evaluation key to switch back to the original key without decryption.}
RNS decomposition~\cite{gentry2012fully,halevi2019improved} splits the $\ell$-limb operand into $\mathrm{dnum}$ \textcolor{purple}{decomposition digits. Operand digits instead represent slices of database values (\S\ref{sec:algo-split}).}
\textcolor{purple}{Base extension (ModUp) adds $k$ auxiliary primes with product $P$ and represents each decomposition digit modulo $QP$}, so the working set grows from $\ell$ limbs to $\mathrm{dnum}\cdot(\ell+k)$ limbs.
Key switching requires limb NTTs and a $\mathrm{dnum}$-wide evaluation-key product.
\textcolor{purple}{Increasing $\mathrm{dnum}$ reduces the required $P$ but increases the arithmetic and working set. The security bound on $QP$ limits the choice of $P$~\cite{sealcrypto,HomomorphicEncryptionSecurityStandard}.}\footnote{For example, the bound on $\log_2(QP)$ is $881$ bits at $N=32768$ for $128$-bit security (\S\ref{sec:meth-workloads}).}
Key switching sets the on-chip working set of the \sysname{} hardware (\S\ref{sec:hw-scaling}).

\subsection{Relational Queries over HE} 
\label{sec:bg-pred}
Analytical workloads such as TPC-H~\cite{tpch} and TPC-DS~\cite{tpcds} \hghpca{\emph{filter} rows of large tables with a WHERE clause, then \emph{aggregate} over \pw{matched} rows (\texttt{COUNT}, \texttt{SUM}, \texttt{AVG})}. A WHERE clause is a Boolean combination of \emph{equality} ($x=c$), \emph{set membership} ($x\in S$), and \emph{range} ($lo\le x\le hi$) predicates.
\pw{Each predicate is computed as} an encrypted 0/1 \emph{mask} per row, masks combine via homomorphic AND/OR, and payloads are gated by the mask and \textcolor{purple}{summed across rows}. \textcolor{purple}{To evaluate a comparison, the server subtracts the ciphertexts of the database value $x$ and the query constant $c$, then evaluates a polynomial on the encrypted difference $z=x-c$.}

\textbf{A less-than predicate} returns \mkrev{$\mathrm{LT}(x,c)=[\,x<c\,]$,}
and is realized by interpolating
the \emph{sign} function. Writing $z=x-c$ and restricting operands to the
half-range \mkrev{$S=[0,(t-1)/2]$} so the ordering is unambiguous modulo \mkrev{$t$,}
\(
    \mkrev{\mathrm{LT}(x,c)=\tfrac{1}{2}\bigl(1-\operatorname{sgn}(x-c)-\mathrm{EQ}(x,c)\bigr),}
 \)
 \(
 \mkrev{\operatorname{sgn}(z)=\!\!\sum_{\substack{i\ \mathrm{odd}}}^{t-2}\!} c_i\,z^{\,i},
\)
where the $\mathrm{EQ}$ term removes the value $\tfrac{1}{2}$ that $\mathrm{LT}$ would otherwise take at $z{=}0$, where the odd $\operatorname{sgn}$ is zero, and $\operatorname{sgn}$ is the odd Lagrange interpolant~\cite{iz21} of the sign over
\mkrev{$S_0=[-\tfrac{t-1}{2},\tfrac{t-1}{2}]$}, \textcolor{purple}{whose values have distinct residues modulo $t$}.
\textcolor{purple}{The polynomial contains only odd powers}, so $\operatorname{sgn}$ has
degree \mkrev{$t-2$} and is evaluated in \mkrev{$O(\sqrt{t})$} non-scalar multiplications at
multiplicative depth \mkrev{$\approx\log_2 t$} via Paterson--Stockmeyer~\cite{PS73Polynomial}.

\textbf{The equality predicate} returns $\mathrm{EQ}(x,c)=\mathds{1}[z{=}0]$ on the
difference $z=x-c$.
The zero-indicator can be evaluated in two ways.
\textcolor{purple}{First, interpolation over the $D$ possible values of $z$, including zero,} gives a degree-$(D-1)$ interpolant, evaluated by Paterson--Stockmeyer~\cite{PS73Polynomial} in $O(\sqrt{D})$ non-scalar multiplications.
\textcolor{purple}{Second, for prime $t$,} Fermat's little theorem~\cite{KimPolyakovZucca21} gives the zero-test over the full field, $\mathrm{EQ}(x,c)=1-(x-c)^{t-1}$. \textcolor{purple}{When $t-1$ is a power of two, this test uses exactly} $\log_2(t-1)$ squarings.
\mkfb{The efficiency of the Fermat form depends on the plaintext modulus. With batching, the modulus must satisfy \mkrev{$t\equiv1\pmod{2N}$,} which ties it to the ring degree $N$. At $N=2^{15}$, the smallest such prime is the Fermat prime \mkrev{$t=2^{16}+1$,} so equality takes exactly $16$ squarings. At $N=2^{16}$, batching requires \mkrev{$t\equiv1\pmod{2^{17}}$,} which $2^{16}+1$ does not satisfy. The smallest compliant prime is $786{,}433=3\cdot2^{18}+1$, which requires $19$ squarings and an extra $\mathrm{HMul}$.}

\subsection{Modern SSDs and Storage-Centric Computing}
\label{sec:bg-ssd}

\begin{figure}[h!]
\centering
\includegraphics[width=\linewidth]{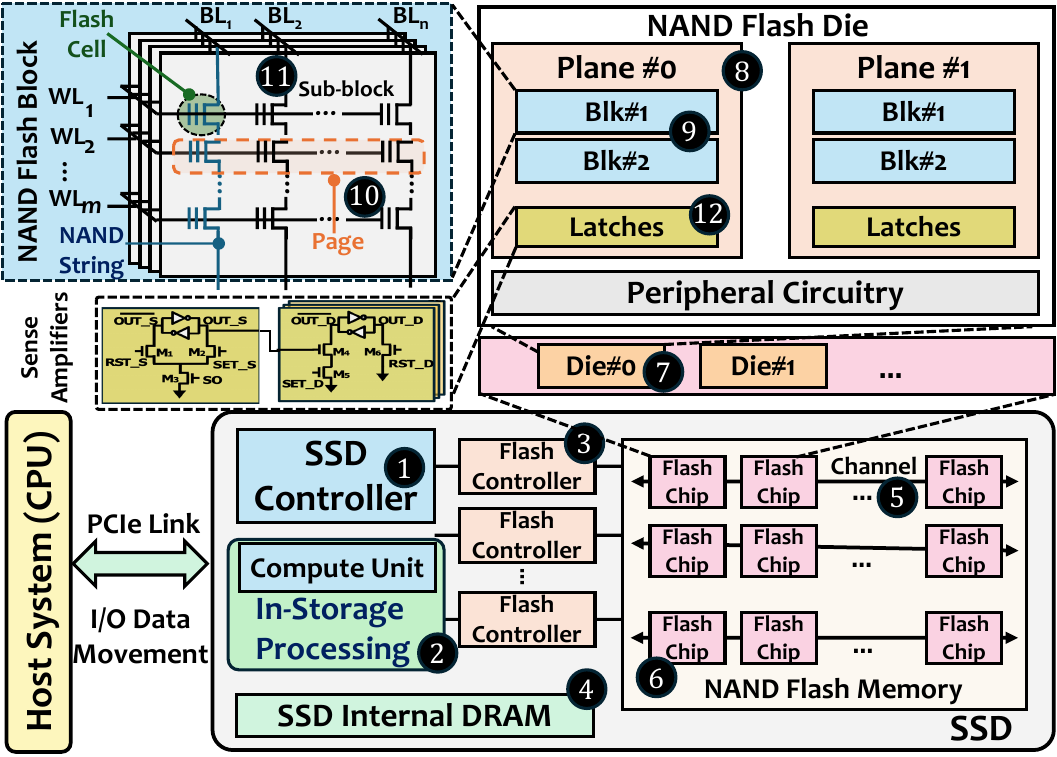}
\caption{NAND flash organization \textcolor{purple}{and data paths for host and in-storage processing}.}
\label{fig:bg-ssd}
\end{figure}

Figure~\ref{fig:bg-ssd} shows the organization of a modern SSD \textcolor{purple}{and the paths to the host and the in-storage compute unit}.

\subsubsection{SSD organization}
A modern SSD \textcolor{purple}{uses} an SSD controller~\circled{1} \textcolor{purple}{to connect} a compute unit for in-storage processing~\circled{2}, per-channel flash controllers~\circled{3}~\cite{tavakkol.isca18,cai2013program}, and internal DRAM~\circled{4}.
Each channel~\circled{5} drives several NAND flash chips~\circled{6}. \textcolor{purple}{Each chip contains} several independent dies~\circled{7}, \textcolor{purple}{and each die contains} planes~\circled{8}~\cite{cai2012flash,micheloni-insidenand-2010}.
\textcolor{purple}{Each plane contains erase blocks}~\circled{9}. \textcolor{purple}{A block is organized into sub-blocks}~\circledd{11} \textcolor{purple}{and contains} 4--16\,KiB read/write pages~\circledd{10}. Per-plane latches~\circledd{12} buffer accesses.
Channels, dies, and planes operate concurrently, so an SSD's \emph{internal} flash bandwidth \textcolor{purple}{can exceed the bandwidth of} its \emph{external} host interface~\cite{insider19,ghiasi2022genstore}.

\subsubsection{Storage-centric computing}
Conventional systems move data from storage to the host \textcolor{purple}{over the external link}.
\textcolor{purple}{Storage-centric computing instead performs computation where the data resides, which is one form of near-data processing~\cite{mutlu2022modern}. It uses two kinds of resources inside the SSD.}
Prior works~\cite{gu2016biscuit,koo2017summarizer,seshadri2014willow,insider19,mailthody2019deepstore,lee2020smartssd,ghiasi2022genstore,ghiasi2024megis} compute on the SSD's compute unit~\circled{2}, such as \textcolor{purple}{embedded cores, an FPGA, or} a custom accelerator (in-storage processing, ISP).
\textcolor{purple}{In-flash processing (IFP) performs bulk bitwise operations inside the NAND flash chips by controlling the sensing and latch circuitry of each plane~\circledd{12}~\cite{parabit21,flashcosmos22}. An SSD thus provides several compute-capable resources (i.e., controller cores, internal DRAM, and flash chips), and recent work offloads each operation to the resource that best matches its operation type and operand location~\cite{nadig2026conduit}.}

\textcolor{purple}{Storage-centric computing provides two key benefits. First, an in-storage compute unit reads data at the internal flash bandwidth instead of the lower external bandwidth. Second, the SSD sends only the results to the host, which reduces data movement and energy when the output is much smaller than the input, as in filtering~\cite{ghiasi2022genstore,ghiasi2024megis,ciphermatch25}. However, an in-storage compute unit shares the limited power, thermal, area, and cost budget of the drive, and IFP efficiently supports only simple bitwise operations~\cite{ciphermatch25}. Hence, storage-centric designs co-design the algorithm with the hardware, reshaping the data layout and computation so that lightweight hardware inside the SSD can keep up with the internal flash bandwidth~\cite{ciphermatch25,ghiasi2026sage,ghiasi2026grains}. For example, CIPHERMATCH~\cite{ciphermatch25} restricts HE-based string matching to homomorphic additions that IFP can execute, and SAGe~\cite{ghiasi2026sage} co-designs a compression format with lightweight decompression hardware that fits inside the SSD.}
\textcolor{purple}{Filter-aggregate queries over encrypted columns fit this model. An in-storage accelerator can read ciphertexts over the internal flash interface and send only the reduced results across the external link. However, their predicates require homomorphic multiplications, so \sysname{} co-designs its predicate algorithm with a lightweight in-storage accelerator (\S\ref{sec:hw}).}

\section{Threat Model and Scope}
\textcolor{purple}{We establish the assumptions under which the server evaluates encrypted queries and identify the software and hardware baselines that expose the costs of predicate evaluation and ciphertext movement.}

\textcolor{purple}{The client holds the secret key, encrypts the database and query constants, and decrypts the results.} The server evaluates fixed, public query circuits and never decrypts. \textcolor{purple}{The SSD firmware and accelerator are part of the server, which holds the encrypted inputs and evaluation keys.}
\textcolor{purple}{Database values, query constants, and intermediate values remain encrypted. The server learns the table size, column widths, queried columns, predicate types and their Boolean structure, and the number of constants in each set-membership predicate (\texttt{IN}). The server scans the queried columns in full. Its plan depends on the public query structure and hardware platform (\S\ref{sec:algo-opt}).}
We adopt the semi-honest threat model of prior encrypted databases~\cite{HE3DB23,engorgio25}. \textcolor{purple}{A malicious server that deviates from the protocol is outside this model.}

\sysname{} targets filter-aggregate queries \textcolor{purple}{over a single table. These queries select rows using} conjunctions and disjunctions of equality, membership, and range predicates \textcolor{purple}{and return aggregates over the selected rows. Joins, sorting, and top-$k$ queries require additional encrypted matching or ordering operators (\S\ref{sec:limits}).}
\textcolor{purple}{Before encryption, a per-column dictionary assigns each of the $k$ distinct values a unique integer code from $0$ to $k-1$. This encoding uses $\lceil\log_2 k\rceil$ bits per value. For columns used in range predicates, the codes preserve the order of the original values.}

\section{Key Related Work}
\label{sec:key-related} 

\subsection{\textcolor{purple}{Software Baselines}}
\textcolor{purple}{We select Engorgio and NSHEDB because both evaluate relational predicates on packed ciphertexts and cover the equality and range operations in our filter-aggregate workloads. \S\ref{sec:related} discusses other encrypted databases.}

\begin{figure}[h!]
\centering
\includegraphics[width=\linewidth]{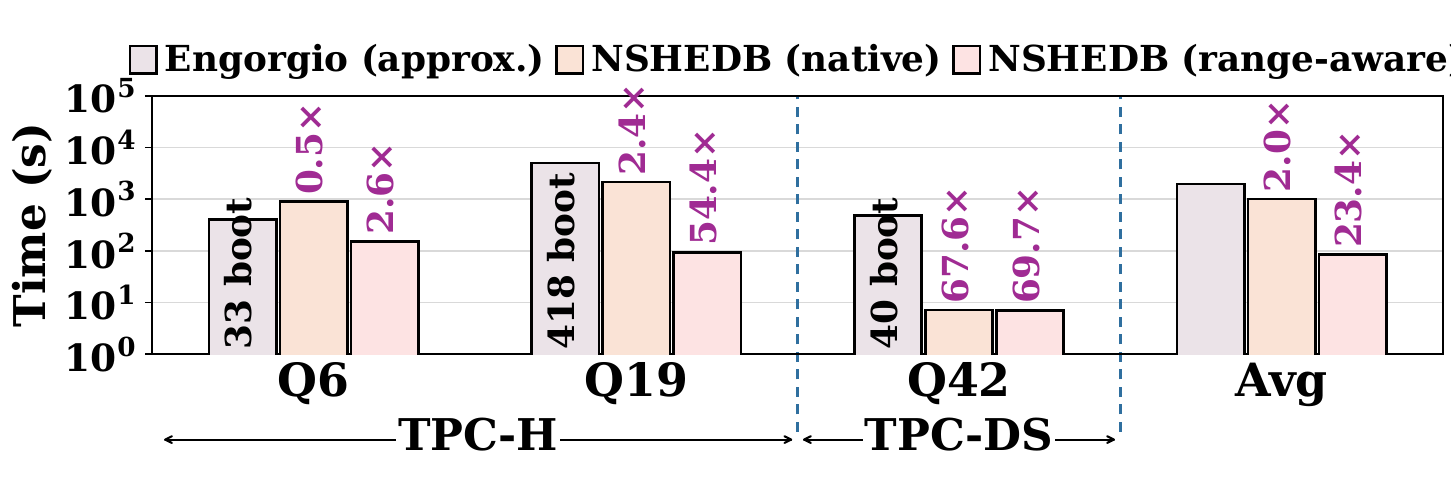}
\caption{Baseline execution time across \textcolor{purple}{TPC-H Q6 and Q19 and TPC-DS Q42}. \textcolor{purple}{The labels report speedup over Engorgio. Both NSHEDB variants use our BGV port.}}
\label{fig:baseline-profile}
\end{figure}

\noindent\emph{Engorgio}~\cite{engorgio25} serves both relational and vector-search queries using CKKS~\cite{cheon2017homomorphic}. \textcolor{purple}{Engorgio splits wide operands} into fixed-width digits and compares them using composite minimax polynomials that approximate the sign function. \textcolor{purple}{The published equality circuit evaluates $4u(1-u)$ on the approximate comparison output $u$. The polynomial maps $u\approx1/2$ to a value near one and maps $u\approx0$ or $u\approx1$ to a value near zero. Our CKKS implementation tests equality with a narrow tolerance interval. When a comparison circuit requires more levels than remain in the ciphertext modulus chain, our implementation bootstraps. Figure~\ref{fig:baseline-profile} reports the total number of bootstraps per query.}

\noindent\emph{NSHEDB}~\cite{jung2026nshedb} uses exact leveled arithmetic (B/FV) and checks equality with the Fermat zero-test (\S\ref{sec:bg-pred}). \textcolor{purple}{We measure both NSHEDB variants in our BGV port. A query-agnostic layout fixes the encoding before future queries are known. \textcolor{purple}{This profile uses NSHEDB's native $t=65{,}537$.} With the half-range in \S\ref{sec:bg-pred}, the sign polynomial has degree $t-2=65{,}535$. \textcolor{purple}{In the main evaluation (\S\ref{sec:eval}), deeper parameters force our NSHEDB port to $N=2^{16}$ and $t=786{,}433$ (\S\ref{sec:algo-opt}).} The less-than circuit adds an equality correction.}

Figure~\ref{fig:baseline-profile} shows the execution time of both engines on \textcolor{purple}{TPC-H Q6 (range predicates), TPC-H Q19 (mixed predicates), and TPC-DS Q42 (equality predicates)}. We evaluate Engorgio and two NSHEDB variants. NSHEDB (native) uses a fixed 16-bit comparison domain. \textcolor{purple}{To give NSHEDB the benefit of known column domains, we also evaluate a range-aware variant. Both variants use the same BGV implementation, a fixed encrypted layout, and Fermat equality. The range-aware variant sizes the interpolation polynomial to the largest domain among the columns used in each query's range predicates.} \textcolor{purple}{We use the same CPU, inputs, and evaluation-only timing, and check the results against plaintext execution (\S\ref{sec:meth-sw} and \S\ref{sec:meth-workloads}).} We make three key observations.

\squishlist
\item First, \textcolor{purple}{our Engorgio implementation performs 33--418 bootstraps per query. On TPC-H Q6, the fixed-domain NSHEDB variant takes $893.23$\,s, and the CKKS implementation takes $402.04$\,s including 33 bootstraps. The exact range comparisons account for $864.16$\,s of the fixed-domain runtime.}

\item Second, the NSHEDB range-aware baseline \textcolor{purple}{executes Q19 $22.9\times$ as fast as the fixed-domain variant ($92.63$\,s versus $2{,}125.08$\,s)}. Q19 uses 6-bit \textcolor{purple}{quantity and size} ranges.

\item Third, both NSHEDB baselines perform similarly on queries using only $\mathrm{EQ}$ (e.g., TPC-DS Q42) because both use the same Fermat test and take about $7$\,s.
\squishend

\noindent \textcolor{purple}{We use our range-aware NSHEDB port as the exact software baseline because it is the fastest exact variant in Figure~\ref{fig:baseline-profile}.}

\subsection{\textcolor{purple}{Hardware Baselines}}

\noindent\textbf{\textcolor{purple}{Compute-Centric Acceleration.}} Existing HE accelerators provision substantial on-chip storage. For example, CraterLake~\cite{craterlake22} provides a $256$\,MB register file and BTS~\cite{bts22} provides a $512$\,MB scratchpad. Athena~\cite{athena25} targets quantized convolutional neural networks under FHE. \textcolor{purple}{Our Athena configuration represents a host-attached ASIC that fetches ciphertexts over the host storage link. \S\ref{sec:motiv-io} shows how this link limits scans when the referenced columns exceed host memory.}

\noindent\textbf{\textcolor{purple}{Main-Memory-Centric Acceleration.}} Prior designs place HE computation near main memory (e.g., Anaheim~\cite{kim2025anaheim}, FHENDI~\cite{park2025fhendi}, and Apache~\cite{ding2026apache}). \textcolor{purple}{We use FHENDI to evaluate this placement. FHENDI executes homomorphic operations near DRAM, and queries whose working sets exceed host memory still fetch ciphertexts from storage.}

\noindent\textbf{\textcolor{purple}{Storage-Centric Acceleration.}} Poseidon-NDP~\cite{poseidonndp24} places its FHE accelerator on the SmartSSD's integrated FPGA. \textcolor{purple}{Intermediate data moves among storage, DRAM, and the FPGA within the device.} CIPHERMATCH~\cite{ciphermatch25} performs homomorphic addition inside NAND flash for encrypted string matching. FHEIns~\cite{fheins26} \textcolor{purple}{executes FHE kernels for encrypted database search inside the SSD.} \textcolor{purple}{We model \sysname{}'s leveled BGV queries on FHEIns to assess how its datapath and scratchpad organization affect query performance when both designs read from internal flash channels.} \textcolor{purple}{\S\ref{sec:motiv-codesign} explains the role of scratchpad capacity.}

\textcolor{purple}{We compare three accelerator placements to determine which data transfers limit encrypted query performance.} \textcolor{purple}{Our evaluated hardware baselines are Athena~\cite{athena25} (compute-centric), FHENDI~\cite{park2025fhendi} (main-memory-centric), and FHEIns~\cite{fheins26} (storage-centric).}

\section{Motivational Analysis}
\label{sec:motiv}

\textcolor{purple}{We motivate our co-design in three steps. First, we quantify the cost of evaluating equality and range predicates as operand width increases (\S\ref{sec:motiv-algo}). Second, we identify when ciphertext transfers limit scans (\S\ref{sec:motiv-io}). Third, we explain how the in-SSD working set and the drive's power and thermal constraints shape the accelerator (\S\ref{sec:motiv-codesign}).}

\subsection{Unrealized Algorithmic Opportunities}
\label{sec:motiv-algo}

\begin{figure}[h!]
\centering
\includegraphics[width=\linewidth]{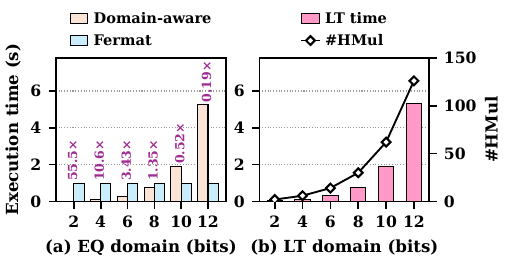}
\caption{\hgc{(a) $\mathrm{EQ}$ latency for domain-aware interpolation versus Fermat equality. (b) $\mathrm{LT}$ latency (bars, left y-axis) and $\mathrm{HMul}$ count (line, right y-axis).}}
\label{fig:motiv-poly}
\end{figure}

\textcolor{purple}{The cost of an encrypted equality test depends on the operand width and the polynomial used to evaluate the test.} Figure~\ref{fig:motiv-poly}(a) compares \textcolor{purple}{domain-aware interpolation and Fermat equality} on a CPU (Lattigo~v6 BGV~\cite{lattigo}, \S\ref{sec:meth}) as the column width $w$ grows from $2$ to $12$ bits. Interpolation evaluates the zero-test of $x-c$ as one polynomial \textcolor{purple}{whose degree grows with the number of possible differences}, so its $\mathrm{HMul}$ count, multiplicative depth, and limb count all grow with the width. Fermat equality uses $1-(x-c)^{t-1}$, i.e., exactly $16$ squarings ($t=2^{16}+1$) at depth $16$, independent of width. Interpolation is $55.5\times$ faster at $2$ bits ($\approx18$\,ms vs.\ $\approx1.0$\,s), whereas Fermat is $1.9\times$ faster at $10$ bits and $5.3\times$ faster at $12$ bits. \textcolor{purple}{The two methods exchange rank between the $8$- and $10$-bit measurements.}

\takeaway{\textcolor{purple}{A common layout should preserve shallow equality tests on narrow columns and efficient Fermat equality on wide values.}}

\textcolor{purple}{The number of homomorphic multiplications for direct range interpolation grows exponentially with operand width.} Figure~\ref{fig:motiv-poly}(b) shows the latency and $\mathrm{HMul}$ count of less-than evaluation. A single $12$-bit comparison costs $\approx5.3$\,s and $\approx128$ homomorphic multiplications. \textcolor{purple}{For two encrypted $w$-bit operands, the difference set has at most $2^{w+1}-1$ elements if the plaintext modulus represents every difference uniquely. Direct interpolation has degree at most $2^{w+1}-2$ and uses $O(2^{w/2})$ non-scalar multiplications with Paterson--Stockmeyer evaluation~\cite{PS73Polynomial}.}

Prior work by Iliashenko and Zucca~(IZ)~\cite{iz21} proposes a digit-decomposed comparator. The operand is sliced into $\lceil w/s\rceil$ \textcolor{purple}{base-$2^s$ digits, where $s$ is the slice width}. The comparison is decided by the most significant digit that differs, so each digit needs only a comparator of degree \textcolor{purple}{at most} $2^{s+1}-2$. This reduces the $\mathrm{HMul}$ count from $O(2^{w/2})$ to $O(\lceil w/s\rceil 2^{s/2})$ and the depth to $O(s+\log\lceil w/s\rceil)$.

\textcolor{purple}{A database layout based on digit comparisons must address three challenges. First, aligning each row's digits across ciphertexts avoids rotations when combining digit comparisons. Second, testing equality with Fermat on each digit repeats the full zero-test, so the engine must retain an efficient option for whole values. Third, slicing increases ciphertext count per column. Shorter modulus chains reduce bytes per ciphertext, so the total storage cost depends on the column widths (\S\ref{sec:algo-opt}). Our evaluated layout fixes $s=4$. The platform-aware model decides when to merge digits at query time.}

\takeaway{\textcolor{purple}{Store corresponding digits in the same slots to keep range comparisons shallow, and choose the equality circuit at query time.}}

\subsection{Opportunity for In-Storage Co-Design}
\label{sec:motiv-io}

\textcolor{purple}{Ciphertext expansion increases the amount of data a host-attached accelerator must read from storage once the referenced columns exceed host memory.} A $10$\,MB BGV~\cite{bgv12} ciphertext encodes only $32{,}768$ 16-bit values \textcolor{purple}{in this example, expanding the data by about $150\times$}. \textcolor{purple}{A filter-aggregate query scans entire referenced columns even when only a small fraction of rows qualify. Caching these columns can avoid storage reads across queries while the columns remain resident. Once the working set exceeds memory capacity, the host must fetch the nonresident ciphertexts over PCIe.}

\begin{figure}[h!]
\centering
\includegraphics[width=\linewidth]{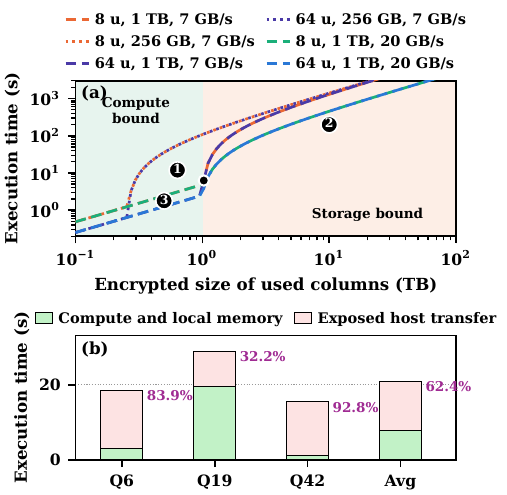}
\caption{\textcolor{purple}{(a) Roofline analysis for total execution time with encrypted database size. (b) Breakdown of total execution time of Athena~\cite{athena25} running NSHEDB~\cite{jung2026nshedb} in computation v/s I/O movement time.}}
\label{fig:motiv-io}
\end{figure}

Figure~\ref{fig:motiv-io}(a) shows TPC-H Q6 scan execution time as the encrypted working set grows. \textcolor{purple}{We model 8 or 64 accelerator units, 256\,GB or 1\,TB of host memory, and a 7 or 20\,GB/s storage link. Figure~\ref{fig:motiv-io}(b) separates computations from exposed storage transfer on Athena\cite{athena25}. We make three observations.}

\textcolor{purple}{First, Q6 becomes storage-bound when the time to fetch nonresident ciphertexts exceeds the computation time (Figure~\ref{fig:motiv-io}(a), \circled{1}). Raising host-memory capacity from $256$\,GB to $1$\,TB postpones the crossover because a larger fraction of the scanned columns remains resident.}

\textcolor{purple}{Second, increasing the storage-link bandwidth from $7$ to $20$\,GB/s reduces latency in the storage-bound regime (Figure~\ref{fig:motiv-io}(a), \circled{2}). Increasing the number of accelerator units from $8$ to $64$ reduces latency where computation dominates (\circled{3}). Once storage transfers dominate, configurations with the same storage-link bandwidth converge as the working set grows.}

\textcolor{purple}{Third, at $7$\,GB/s, exposed storage transfers account for $83.9\%$ of modeled Q6 runtime and $92.8\%$ of Q42 runtime (Figure~\ref{fig:motiv-io}(b)). For Q19, the exposed fraction is $32.2\%$ because more computation overlaps the transfer. \S\ref{sec:eval-hw} examines how this balance changes with the query and platform.}

The internal flash bandwidth of an SSD grows with the number of channels and dies inside the drive~\cite{insider19,ghiasi2022genstore}. Each added SSD contributes its own internal NAND bandwidth. \textcolor{purple}{The modeled drive provides $38.4$\,GB/s internally and $15.6$\,GB/s over the host link (\S\ref{sec:meth-hw}). An in-SSD accelerator can use the internal channels to scan ciphertexts and return partial aggregates across the host link.}

\takeaway{Computing near flash memory streams ciphertexts at the internal bandwidth and sends only \textcolor{purple}{partial aggregates} across the external link.}

\subsection{Limitations of Existing HE-based Storage-Centric Designs}
\label{sec:motiv-codesign}

\textcolor{purple}{Bringing HE computation closer to NAND reduces host-link traffic, but the accelerator must still support the operations and working sets of exact relational predicates. Poseidon-NDP~\cite{poseidonndp24} implements FHE kernels on the SmartSSD's integrated FPGA. Intermediate data moves within the device among flash, DRAM, and the FPGA.} CIPHERMATCH~\cite{ciphermatch25} performs \textcolor{purple}{homomorphic addition inside NAND flash} for string matching. \textcolor{purple}{Exact equality and range predicates also require ciphertext-ciphertext multiplications (\S\ref{sec:bg-pred}).}

\textcolor{purple}{FHEIns~\cite{fheins26} accelerates homomorphic kernels for database search inside an SSD.} Its published workloads include private information retrieval and similarity scoring. \textcolor{purple}{For our leveled BGV workloads, ciphertext-ciphertext multiplications require relinearization (\S\ref{sec:bg-he}). When we map the same query plans to FHEIns, the modeled key-switching working set ($8.3$--$14.5$\,MB) exceeds the $7$\,MB scratchpad per accelerator. The resulting spills consume internal DRAM bandwidth and limit throughput.} \S\ref{sec:eval-hw} quantifies this effect.

\noindent\textbf{\textcolor{purple}{Power and Thermal Constraints.}} \textcolor{purple}{The flash array, controller, DRAM, and accelerator share the drive's power budget and dissipate heat through the same enclosure.} SSD firmware throttles the drive once a component reaches its temperature limit~\cite{wdthrottle21}. Throttling lowers the NAND flash bandwidth. \textcolor{purple}{We target the EDSFF E3.L~2T form factor for its power and cooling headroom and size the datapath within the drive's limits (\S\ref{sec:hw-scaling}).}

\textbf{Our goal} is to co-design a predicate evaluation algorithm and an in-SSD accelerator \textcolor{purple}{that uses the drive's internal NAND bandwidth for exact encrypted queries within the SSD's power and thermal limits}.

\section{\sysname{}: Algorithm}
\label{sec:hestia}

\shorten{We propose \textbf{\sysname{}, an algorithm-hardware co-designed system} for
\mkrev{high-performance\mkfb{ and} energy-efficient\mkfb{ relational analytics}} on encrypted databases.
\mkfb{\sysname{} consists of two key components. First, the \sysname{} algorithm (\S\ref{sec:algo}) uses an efficient data layout that benefits both types of predicates, $\mathrm{LT}$ and $\mathrm{EQ}$. It slices wide columns into small digits, which makes range comparisons shallow, and it merges narrow equality columns at runtime into a single Fermat zero-test, while it limits the growth in storage. Second, the \sysname{} hardware (\S\ref{sec:hw-arch}) is an in-storage processing (ISP) architecture that integrates directly into modern SSDs to further improve the performance and energy efficiency.}}

\subsection{Detailed Algorithm}
\label{sec:algo}
\mkfb{Database columns have different widths, so neither slicing nor \mkrev{\mkfb{keeping}} whole values is the best layout for every predicate. Wide range columns benefit from slicing, whereas narrow equality columns benefit from the cheap Fermat zero-test on whole values. Fitting the lowest-degree polynomial to the domain of each column (i.e., the domain-aware approach) \mkrev{\mkfb{requires the domain of every column in advance and a separate polynomial for each domain, and wide columns still need deep polynomials}} (\S\ref{sec:key-related}). Hence, \sysname{} starts from a single sliced layout and merges sliced columns at runtime whenever merging is cheaper. \S\ref{sec:algo-split} describes slicing for range predicates, and \S\ref{sec:algo-merge} describes merging for equality predicates.}

\subsubsection{\hgc{Range Predicates (using Digit-Slicing)}}
\label{sec:algo-split}

\hgc{A range predicate compares a wide (large domain) database column against a query constant; \pw{evaluating this using polynomial interpolation requires a very high-degree}
(\S\ref{sec:bg-pred}).}
\sysname{} builds on the Iliashenko and Zucca (IZ~\cite{iz21}) digit-decomposition approach.
Each value~\hgc{is written} in base \mkrev{$B{=}2^{s}$~\hgc{as} $x = \sum_j x_j B^j$,~\hgc{and the two operands are compared}}
digit by digit from most \pw{to least} significant.
\(
\mathrm{LT}(x,c) = \sum_{j} \Big( \prod_{k>j} \mathrm{EQ}(x_k,c_k) \Big)
\cdot \mkrev{\mathrm{LT}_B(x_j,c_j)} ,
\). 
\hgc{The most-significant digit at which $x$ and $c$ differ decides the outcome. 
\pw{Every term above that digit vanishes because its \mkrev{$LT_B$} factor is zero on equal digits, every term below it is masked out by the EQ factor, and only the deciding digit survives.}
}
\hghpca{For instance, comparing $x=53$ and $c=58$ in base 10, the tens digits are equal, so only the units term contributes \mkrev{($\mathrm{LT}_B(3,8){=}1$)} and $\mathrm{LT}{=}1$. Each digit needs only two small polynomials, both equality $\mathrm{EQ}$ and less-than \mkrev{$\mathrm{LT}_B$} of degree \mkrev{$2(B{-}1)$,} 
and cheap because the digit domain is tiny. 
Additionally, both functions mask over the
same digit-difference. Hence, both polynomials can be evaluated \pw{using} one
Paterson-Stockmeyer power basis $\{d,d^2,\dots\}$~\cite{PS73Polynomial}. The $O(\sqrt{d})$ baby-step multiplications are computed
once and reused.
}

\hghpca{
\mkrev{\mkfb{\textbf{Rotation-free column layout.} Our key layout change is where the digits live. It removes every rotation that IZ needs to combine the digits, so slicing pays off inside a database.}} \mkfb{IZ-based digit decomposition stores} the decomposed digits of one value across the SIMD slots of a single ciphertext\mkfb{. Hence,} combining the per-digit results needs homomorphic rotations to~\hgc{align them.}
\sysname{} instead~\hgc{packs the decomposed column, ciphertext-wise. \mkfb{This means that each} ciphertext holds \pw{a given digit for} $N=2^{15}$ consecutive rows of a single column, one row per SIMD slot (slot $s$ holds row $s$'s \pw{digit}). Every homomorphic operation therefore works on all $32{,}768$ rows at once, and a table with more rows is split into independent chunks of $32{,}768$ rows that run in parallel. Combining is then elementwise and rotation-free, and one homomorphic operation compares a chosen digit across all $N$ rows at once.} \mkfb{For example, in Figure~\ref{fig:primitives}, ciphertext $c_0$ holds the low digit of column Col1 for every row, and ciphertext $c_1$ holds its high digit. Hence, combining the two digit results of row V1 multiplies slot $1$ of $c_0$ with slot $1$ of $c_1$, without any rotation.} Slicing \mkrev{\mkfb{is}} performed before encryption\mkfb{. Otherwise,} slicing on ciphertexts requires bit extraction, which requires \pw{costly polynomial interpolation}.  
}

\subsubsection{\hgc{Equality Predicates (using Merging)}}
\label{sec:algo-merge}
\hgc{\hgc{A \texttt{WHERE} clause often tests several narrow equality columns at
once. Evaluating each independently costs one zero-test per column plus a
depth-$\lceil\log_2 k\rceil$ AND-tree over the $k$ masks.}}
\hgc{\sysname{} instead fuses these columns, whenever \pw{optimal}, to use a single Fermat equality test. Since each column is}
\pw{
\emph{dictionary-encoded}~\cite{Abadi_2009}~\hgc{to a fixed, known domain \mkrev{(\S\ref{sec:key-related}),} \sysname{} concatenates the sliced columns into one block per row using place-value shifts, so columns of widths $w_1,\dots,w_g$}}
\pw{
become one $\approx(\sum_i w_i)$-bit integer per
slot. \mkrev{\mkfb{The merger fuses columns only while $\sum_i w_i\le16$. Hence, the difference of two packed blocks stays below the plaintext modulus $t=2^{16}+1$, and the Fermat zero-test remains exact.}} 
\hgc{The whole multi-column predicate then reduces to a single zero-test on the difference between the packed block and the packed query constants.}}
Hence, merging $k$ columns costs one
constant-cost Fermat zero-test, whereas evaluating them separately costs
$\sum_i O(\sqrt{d_i})$ multiplications over the individual domains $d_i$
(Paterson-Stockmeyer~\cite{PS73Polynomial}) plus a depth-$\lceil\log_2 k\rceil$
\textsc{and}-tree. \mkcr{Merging \mkrev{\mkfb{is}} performed online during query evaluation, as 
\pw{doing it before encryption forces} sub-optimal performance for range comparisons. \pw{Furthermore, fusing offline a priori assumes no future query requires the columns to be separate.}} 

\subsubsection{\hgc{Putting It Together}}
\label{sec:algo-e2e}
\begin{figure}[h!]
\centering
\includegraphics[width=\linewidth]{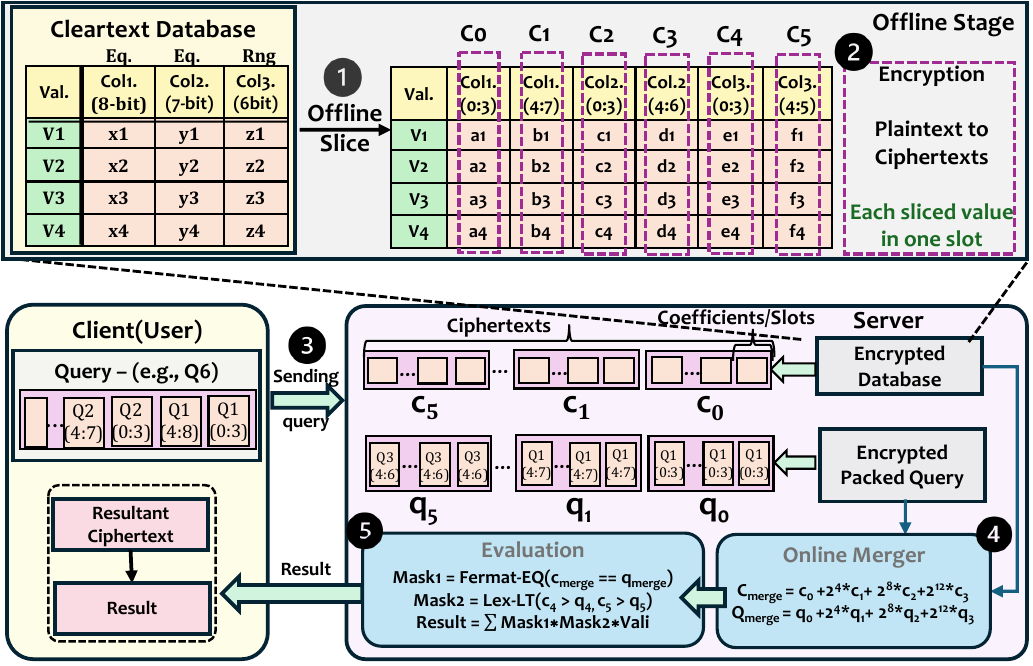}
\caption{Visualization of the \sysname{} mechanism in a client-server architecture.}
\label{fig:primitives}
\end{figure}

\mkrev{\mkfb{Figure~\ref{fig:primitives} shows how \sysname{} applies these principles in a client-server architecture, in five steps. First, in an offline phase, \sysname{} digit-slices each wide database column~\circled{1}. For example, a $w{=}8$-bit column becomes $w/\log_2 B=2$ base-$B$ digits, where $B{=}16$. Each digit's zero-test is then a polynomial whose degree depends only on $B$. Small-domain database columns ($w\le\log_2 B$) are left unchanged. Second, the columns are encrypted under the standard arithmetic scheme and stored on the server~\circled{2}. Third, during online evaluation, the client sends the query in the same sliced form~\circled{3}. Fourth, the online merger on the server decides whether to fuse the equality columns, and how many to fuse, using a cost model of the target platform~\circled{4} (\S\ref{sec:algo-opt}). Fifth, the homomorphic evaluator evaluates both predicate types and combines them~\circled{5}. The fused equality block gives $\mathrm{Mask}_1$ through a Fermat zero-test, the range column's slices give $\mathrm{Mask}_2$ through a digit-wise $\mathrm{LT}$, and the $\mathrm{result}=\sum_i \mathrm{Mask}_{1,i}\cdot\mathrm{Mask}_{2,i}\cdot\mathrm{Val}_i$ is sent back.}\footnote{\sysname{} aggregates across these masks using $\mathrm{HAdd}$ and performs final reduction across slots on the client side to avoid homomorphic rotations.}}

\subsection{\mkfb{Overheads, Parameter Choices, and Correctness}}
\label{sec:algo-opt}

\mkfb{\textbf{Compute overhead.} Slicing replaces one wide polynomial with \mkrev{$\lceil w/s\rceil$} narrow polynomials and a combine step. Paterson--Stockmeyer~\cite{PS73Polynomial} evaluates a degree-$d$ polynomial in $\Theta(\sqrt{d})$ homomorphic multiplications. Hence, a full-domain comparison on a \mkrev{$w$-bit} column (NSHEDB~\cite{jung2026nshedb}) costs \mkrev{$\Theta(2^{w/2})$,} whereas \sysname{}'s \mkrev{$w/s$} digit polynomials of degree $\mathcal{O}(2^{s})$ cost \mkrev{$\Theta(\tfrac{w}{s}2^{s/2})$.} Slicing thus turns a multiplication count that is exponential in the column width into one that is linear in it. For an equality on a narrow column, the gain is smaller, because \mkrev{\mkfb{NSHEDB evaluates every equality with the Fermat test, whose cost does not depend on the column width, and narrow ranges with low-degree polynomials}}. Hence, the queries dominated by equalities or narrow ranges (Q17, Q19, Q73, and Q84) gain only $2.1$--$3.4\times$ on the CPU (\S\ref{sec:eval-sw}).}

\begin{figure}[h]
\centering
\includegraphics[width=\linewidth]{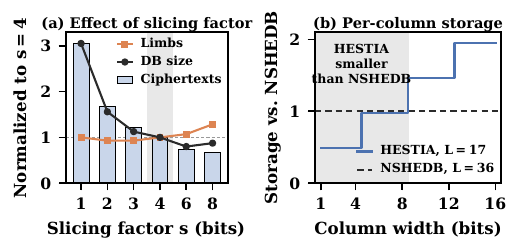}
\caption{\mkfb{Encrypted storage of \sysname{}. (a) Ciphertexts per row group, limbs per ciphertext, and database size (their product) versus the slicing factor $s$, normalized to $s{=}4$. (b) Storage of one column relative to NSHEDB versus column width, for \sysname{} ($s{=}4$) stored at $L{=}17$ and NSHEDB stored at $L{=}36$.}}
\label{fig:storage-explain}
\end{figure}

\mkfb{\textbf{Choosing the slicing factor ($s$).} We use $s{=}4$, which gives the lowest product of latency and storage. To choose $s$, we measure one private equality and one private less-than on a $16$-bit column for $s\in\{1,2,3,4,6,8\}$ on the CPU and the GPU. For both operators on both platforms, $s{=}4$ minimizes this product, and the closest alternative ($s{=}3$) is $4$--$17\%$ worse. The slicing factor trades compute against storage. On the compute side, the comparison cost of an \mkrev{$w$-bit} column grows as \mkrev{$\tfrac{w}{s}\sqrt{2^{s}}$,} which is minimized at $s^{\star}{=}2/\ln 2{\approx}2.9$ bits. Hence, $s{=}2$ and $s{=}3$ are the fastest, e.g., $s{=}2$ is up to $24\%$ faster than $s{=}4$. Figure~\ref{fig:storage-explain}a shows that $s$ has two opposite effects on storage. A larger $s$ needs fewer digit ciphertexts. However, a larger $s$ also needs more limbs, because each digit polynomial has degree $2^{s+1}{-}2$. Hence, the database is $1.56\times$ larger at $s{=}2$ than at $s{=}4$, but only $20\%$ smaller at $s{=}6$. In addition, wide slices are slow, e.g., $s{=}8$ is up to $6.3\times$ slower than $s{=}4$. Finally, $s{=}4$ splits a $16$-bit column into exactly four digits, so a merged equality block fits the $16$-bit plaintext field.}

\mkfb{\textbf{Database storage overhead.} \mkrev{Slicing makes the encrypted database smaller, not larger, because shallow predicates need fewer limbs per ciphertext.} Slicing stores $1.79\times$ more ciphertexts than NSHEDB, but each ciphertext is \textcolor{purple}{$2.06\times$ ($37/18$)} smaller\textcolor{purple}{, since it keeps $18$ instead of $37$ limbs. This ratio counts limbs, so it holds for both the $45$-bit primes of our software and the $36$-bit primes of \sysname{}-SC}. Overall, \sysname{}'s encrypted database is $1.15\times$ smaller than NSHEDB's ($1.73$ vs.\ $1.99$\,TB at $80$M rows, see \S\ref{sec:meth-workloads}).}

\mkfb{\mkrev{\mkfb{Slicing costs storage only on wide columns. A column of up to $8$ bits is no larger in \sysname{} than in NSHEDB, and a $16$-bit column is $1.95\times$ larger.}} Figure~\ref{fig:storage-explain}b shows the storage of one column relative to NSHEDB versus its width. Two opposite effects explain this result. \emph{First, slicing increases the number of ciphertexts.} An \mkrev{$w$-bit} column becomes \mkrev{$\lceil w/s\rceil$} digit ciphertexts in \sysname{} but stays one ciphertext in NSHEDB. Our schema has $36$ predicate columns of $1$--$16$ bits and a $24$-bit payload, which both systems store as six $4$-bit digits. Hence, slicing yields $75$ instead of $42$ ciphertexts per row group ($1.79\times$). \emph{Second, slicing shrinks every ciphertext.} A BGV ciphertext at ring dimension $N$ and level $L$ has two polynomials with $L{+}1$ limbs of $64$-bit coefficients\mkrev{\mkfb{ (as our software stores them)}}, i.e., $16N(L{+}1)$ bytes, and it holds one row in each of its $N$ slots. Hence, every row costs $16(L{+}1)$ bytes, independent of $N$. \sysname{} stores the database at $L{=}17$. This level covers the deepest plan that \sysname{} runs, a merged equality, which needs $16$ levels for the Fermat zero-test and one level for the final product of the mask and the payload (\emph{Choosing when to merge} below). In contrast, NSHEDB needs $L{=}36$ for its deepest TPC query\textcolor{purple}{ (Q6 and Q12 on the GPU)}, because it evaluates each range comparison as one full-width polynomial. This depth has a second cost. A $37$-limb modulus exceeds the ${\approx}881$ bits that $N{=}2^{15}$ admits at $128$-bit security~\cite{HomomorphicEncryptionSecurityStandard}, so NSHEDB must use $N{=}2^{16}$. At $N{=}2^{16}$, batching rules out the Fermat prime $t{=}65537$ and forces $t{=}786433$, so even NSHEDB's equality needs $19$ squarings and an extra $\mathrm{HMul}$ instead of $16$ squarings (\S\ref{sec:bg-pred}). Hence, slicing keeps \sysname{} at $N{=}2^{15}$ with $t{=}65537$, and each \sysname{} ciphertext is $18/37{\approx}0.49\times$ the size of an NSHEDB ciphertext per row. Over our schema, the two effects give $1.79\times0.49{\approx}0.87$.}

\mkfb{\textbf{Each query reads only the limbs it needs.} BGV lets the server lower the level of a ciphertext by dropping its top limbs, without the client or any key. Hence, each query reads its input ciphertexts only up to its own working level. The storage level sets the capacity of the database, but not the bytes that a query scans. For example, Q27 reads only $7$--$8$ of the $18$ stored limbs. This is because Q27 tests only narrow equality columns, so its sliced plan has a multiplicative depth of only $6$--$7$ and needs one limb per level plus the base limb.}

\mkfb{\textbf{Choosing when to merge.} Merging trades depth for compute. A merged block uses one Fermat zero-test, whose $\log_2(t{-}1){=}16$ squarings consume $16$ levels. The sliced alternative uses $\lceil w/s\rceil$ shallow digit zero-tests and an \textsc{and}-tree. Hence, a merged plan needs fewer multiplications, but it runs at a higher working level and reads more limbs per ciphertext. Merging therefore pays off when compute limits the query, and slicing pays off when the data movement of ciphertexts limits it. Which case applies depends on the workload and the hardware platform. Hence, a simple latency model picks the plan for each query. The query circuit is public and data-independent (i.e., its compute graph is known before runtime), so the model obtains each plan's multiplication count and depth in advance. The model predicts each plan's latency from the platform's per-level multiplication latency and its data movement bandwidth, and it triggers the online merger accordingly (\S\ref{sec:eval}).}

\textbf{Security and Correctness.} \sysname{} inherits BGV's semantic security under
RLWE~\cite{bgv12,lpr10}, since \pw{we change only the plaintext encoding and add no
new assumptions.} We target $\lambda{=}128$-bit security per the HE
standard~\cite{HomomorphicEncryptionSecurityStandard}\mkfb{. At} $N{=}2^{15}$\mkfb{,} a
modulus of $\log_2 \mkrev{\mkfb{QP}} \approx 881$ bits is admissible, accommodating $L$.
\sysname{}'s predicates are \mkfb{exact} interpolation polynomials
\mkfb{over their domains}. \pw{We ensure}
\mkrev{disjoint merge fields, \pw{and} decryption recovers the exact result \mkfb{as long as the noise stays within the budget that the parameters provision. Hence, unlike CKKS, \sysname{} introduces no approximation error. We} verify \mkfb{exactness} against a}
plaintext oracle on every experiment (\S\ref{sec:meth-sw}). \mkrev{\mkfb{Aggregates must also stay below $t$. A $4$-bit payload digit summed over the $2{,}442$ chunks of $80$M rows reaches at most $36{,}630<65{,}537$. A table with more than ${\sim}143$M rows returns one partial sum for every $4{,}369$ chunks, and the client adds them. \mkrev{\mkfb{\sysname{}-SC returns one partial sum every $1{,}024$ chunks (${\sim}34$M rows), because its $36$-bit primes leave a noise budget of only ${\sim}11$ bits (\S\ref{sec:meth-workloads}), and summing $1{,}024$ chunks costs at most $10$ bits.}}}}

\section{\sysname{}: Hardware Design}
\label{sec:hw}

\begin{figure}[h]
    \centering
    \includegraphics[width=\linewidth]{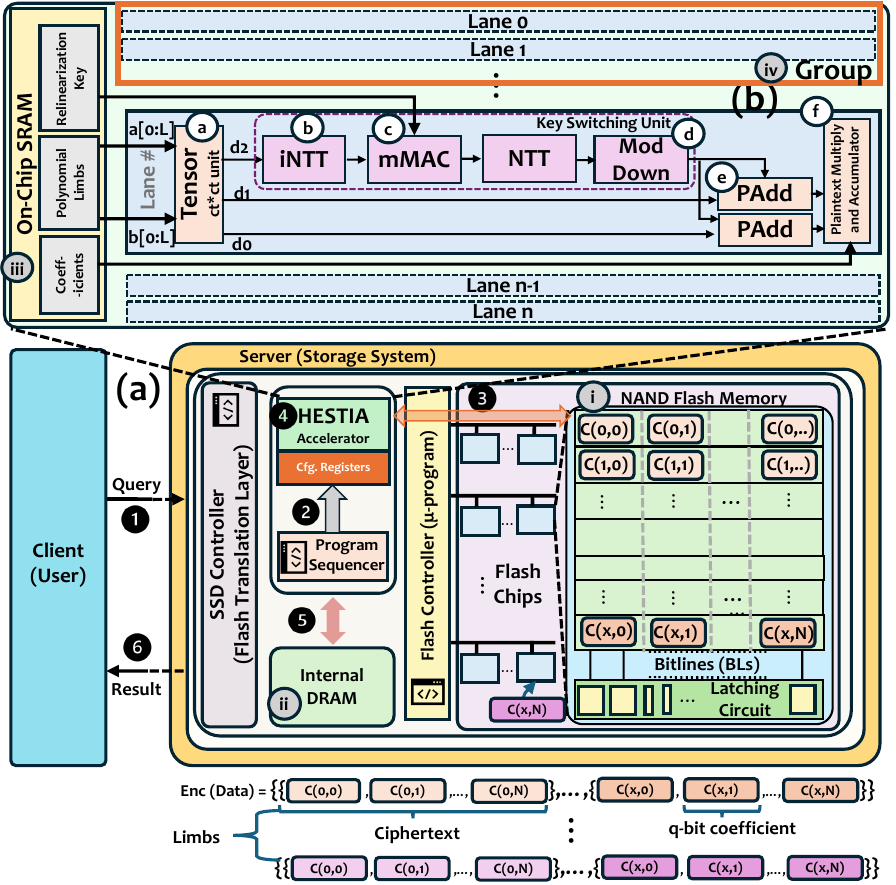}
    \caption{\sysname{}'s hardware accelerator (data flow) design and its integration with modern storage systems.}
    \label{fig:hw-arch}
\end{figure}

\sysname{} \mkfb{further} improves the performance and energy efficiency of its algorithm \mkfb{with} a small, unified accelerator placed inside an SSD\shorten{, so encrypted database transfer uses internal NAND flash bandwidth}. We implement \mkfb{the \sysname{} algorithm in} BGV~\cite{bgv12} rather than B/FV because BGV level reduction maps directly to
RNS modulus switching on the existing NTT/Barrett datapath, whereas B/FV
multiplication requires additional scale-and-round logic, increasing hardware complexity. Figure~\ref{fig:hw-arch} shows \mkfb{the \sysname{} hardware} and its integration within the SSD. 
The SSD receives the client query~\circled{1}, selects the corresponding microprogram and FHE parameters~\circled{2}, and streams ciphertexts through the accelerator~\circled{3}. The accelerator constructs powers of ($z=x-c$) for predicate evaluation using multiple lanes (Lane 0$\ldots$n), where $x$ is \pw{from} the encrypted database and $c$ is the encrypted query constant~\circled{4}. \shorten{\mkrev{\mkfb{The internal DRAM holds the evaluation keys of every working level and the running aggregates, and the accelerator loads the keys of the current level into on-chip SRAM}}~\circled{5}. Finally, it aggregates the ciphertexts and returns the result to the client~\circled{6}.}  

\subsection{Architecture Details}
\label{sec:hw-arch}

\subsubsection{Hardware Components in Each Lane}
We describe \mkrev{\mkfb{five}} hardware components used to construct \sysname{}'s accelerator\mkfb{, which Figure~\ref{fig:hw-arch}(b) labels~\circleddcolor{a}--\circleddcolor{f}}. All units use Barrett reduction~\cite{barrett1987implementing} for modular arithmetic over \mkrev{\mkfb{$36$-bit primes (the short-word size of SHARP~\cite{sharp23}, \S\ref{sec:hw-scaling})}.}

\textbf{(i)NTT unit\mkfb{~\circleddcolor{b}}.} A negacyclic NTT unit~\cite{athena25} that performs both the forward and inverse number-theoretic transforms with per-prime
twiddle factor tables. Each unit performs one radix-2 butterfly~\cite{mukhanov1995implementation} per cycle. 

\textbf{Modular Multiply \mkfb{(Tensor)} unit\mkfb{~\circleddcolor{a}}.} This unit performs $a*b$mod$q_i$, which is further used to form the
\mkrev{BGV} ciphertext-ciphertext degree-2 product
$(d_0{=}a_0b_0,$ $\ d_1{=}a_0b_1{+}a_1b_0,$ $\ d_2{=}a_1b_1)$ with the plaintext-modulus scaling and used to construct $\mathrm{HMul}$. 

\mkrev{\mkfb{\textbf{mMAC unit~\circleddcolor{c}.} An array of modular multiply-accumulate (mMAC) units performs base conversion (ModUp and ModDown) and the digit$\times$key inner product next to the NTT unit, like the BConv unit of SHARP~\cite{sharp23}. Hence, the NTT and the element-wise work of a key switching overlap.}}

\textbf{ModDown unit\mkfb{~\circleddcolor{d}}.}
\shorten{It} performs the modulus
switch~\cite{bgv12,CHKKS18FullRNS} that divides out the special prime $P$ (used during the key switching operation), followed by a $\cdot P^{-1}$ scaling per $Q$-limb.

\hghpca{\textbf{Reconfigurable \pw{Adder} unit\mkfb{~\circleddcolor{e}\circleddcolor{f}}.}} \shorten{This unit} reads the precomputed interpolation coefficients $\{c_k\}$ of the
active predicate polynomial from the coefficient table (plaintext scalars in
$\mathbb{Z}_t$), multiplies each power of the relinearized basis by its
coefficient (plaintext-scalar $\times$ ciphertext), and accumulates the running result $P(d)=\sum_k c_k\,d^k$.

\subsubsection{\textbf{HE subroutines}} \mkrev{\mkfb{Two subroutines, key switching and power basis generation, build every predicate of the \sysname{} algorithm.}} Figure~\ref{fig:hw-arch}(b) describes the data flow inside a single lane of the \sysname{} accelerator. \mkrev{\mkfb{The NTT unit and the mMAC unit run in parallel, and the other units are time-shared}} to construct these routines.

\textbf{Key Switching.} \pw{This} 
unit \pw{reduces} the degree-2 term generated after $\mathrm{HMul}$ (using \pw{the} multiply unit) \pw{back} to degree-1 \pw{(relinearization)}. It
orchestrates (i) the iNTT unit~\circleddcolor{b}, (ii) \mkrev{\mkfb{uses the mMAC unit~\circleddcolor{c} to compute the hoisted decompose and multiply-accumulate inner sum}}, (iii) performs NTT, \pw{and} (iv) \pw{uses} the modulus down unit~\circleddcolor{d}. 
\pw{The relinearization} inner
loop, \pw{performs} the RNS decomposition~\cite{halevi2019improved} of the input and the
digit$\times$evaluation-key multiply-accumulate. The evaluation key is
\emph{hoisted}~\cite{HS18FasterLin}, i.e., computed once \pw{in} $\mathrm{dnum}$ digits and reused across both output components. Finally, the result from the key switching unit is added to the remaining partial products from the multiply unit to complete the relinearization.

\textbf{Power Basis Generation.}
This routine evaluates the range and equality polynomials over
$\mathbb{Z}_t$ with a Paterson--Stockmeyer baby-step--giant-step optimization~\cite{PS73Polynomial}. It calls \pw{the tensor multiply~\circleddcolor{a} which uses modular multiply units to construct degree-2 ciphertext and key switching unit}
to build the baby powers of $d$, then applies the coefficient
table as \pw{plaintext$\times$ciphertext multiply-and-adds} using a reconfigurable adder unit~\circleddcolor{f} to generate the accumulated sum that represents the polynomial evaluation. Equality and less-than are two tables over the \emph{same} basis, so both masks come from one power-basis construction.

\subsection{\mkrev{\mkfb{Scaling under SSD Constraints}}}
\label{sec:hw-scaling}

\mkrev{\mkfb{The power and thermal budget of the SSD bound the performance of an in-storage accelerator. Hence, we first minimize the number of modular operations per homomorphic operation using optimizations from prior works. We then derive the accelerator power allowed by the power and thermal budget, and allocate it to lane width, on-chip SRAM, and lane count, in this order.}}

\mkrev{\mkfb{\textbf{Hardware algorithmic optimizations.} We adopt \textcolor{purple}{five optimizations, the first four from prior work}. First, we use one $36$-bit prime per level, following SHARP~\cite{sharp23} instead of a full 60-bit prime to reduce the cost (area, power, and latency) of each hardware component. Second, each working level uses its own hybrid key-switching key with the number of digits ($\mathit{dnum}$) that minimizes modular operations~\cite{halevi2019improved}. Third, both output components of a key switching reuse one hoisted ModUp~\cite{HS18FasterLin}. Fourth, lazy relinearization~\cite{lee2022highprecision} applies one key switching to each sum of products in the comparator and in the Paterson--Stockmeyer evaluation. This removes $13$--$33\%$ of the key switches. Fifth, each query processes its ciphertexts only at its working level, according to our algorithm (\S\ref{sec:algo-opt}).}}

\mkrev{\mkfb{\textbf{Power and thermal budget.} An EDSFF E3.L~2T drive, the form factor intended for accelerators and computational storage, can draw up to $70$\,W~\cite{kioxia-e3-wp}, whereas a conventional $25$\,W drive (e.g., U.2 or E3.S) leaves only about $5$\,W for an accelerator. Hence, we target a computational SSD in this form factor. After the $20$\,W of the SSD (Table~\ref{tab:ssd-config}), $50$\,W remain for the accelerator. However, the accelerator uses the drive enclosure as its heat sink, and SSD firmware throttles the drive once a component reaches $82\,^{\circ}$C~\cite{wdthrottle21}, which lowers the NAND flash bandwidth. We therefore keep the junction below $80\,^{\circ}$C. Our thermal model (\S\ref{sec:meth-hw}) shows that this allows only about $22$\,W at $34$\,mm$^2$, and a larger die adds little ($28$\,W at $117$\,mm$^2$), because the enclosure resistance does not shrink with die area.}}

\begin{figure}[h]
  \centering
  \includegraphics[width=\linewidth]{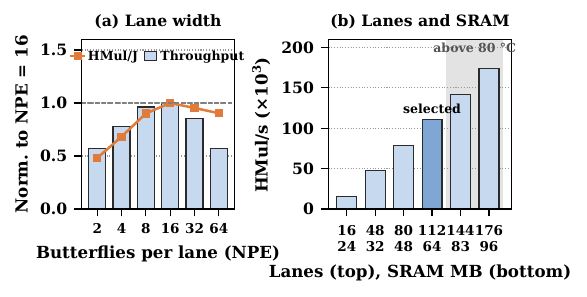}
  \caption{\mkrev{\mkfb{Scaling \sysname{}-SC within the thermal budget. (a) The highest HMul throughput within $80\,^{\circ}$C, and its energy efficiency, for each lane width. (b) HMul throughput as lanes and SRAM grow together.}}}
  \label{fig:scaling}
\end{figure}

\mkrev{\mkfb{We allocate this power with a design-space sweep. We vary the lanes, butterflies per lane ($\mathit{NPE}$), mMAC units per butterfly, and SRAM capacity, for $7{,}744$ designs in total. For each design, we compute the sustained HMul throughput over working levels $6$--$14$ and the peak power consumption (Methodology in \S\ref{sec:meth-asic}). Figure~\ref{fig:scaling} shows the two decisions that the sweep makes.}}

\mkrev{\mkfb{\textbf{Lane width.} Figure~\ref{fig:scaling}a shows that $16$ butterflies per lane maximize both throughput and HMul/J within the thermal budget. Narrower lanes need more lanes for the same work, and each lane keeps its own limbs in SRAM. Wider lanes need more SRAM banks and a larger crossbar to connect between SRAM and logic units, which increase power. Each lane also has one mMAC unit per butterfly for base conversion and element-wise products, like the BConv unit of SHARP~\cite{sharp23}. Each lane sustains about $1{,}000$ HMul/s at $0.19$\,W.}}

\mkrev{\mkfb{\textbf{On-chip SRAM.} A lane is busy only when the limbs of its key switching are in SRAM, i.e., its input, ModUp digits, and two accumulators. These are \mkrev{\mkfb{$2$--$2.3$ limbs per lane at our working levels}}. In addition, a lane of $16$ butterflies needs $64$ single-ported banks of at least $8$\,KB. Hence, we size SRAM to the lane count. Less SRAM idles lanes, and more SRAM only adds power.}}

\mkrev{\mkfb{\textbf{Lane count.} Figure~\ref{fig:scaling}b shows that throughput grows linearly as lanes and SRAM grow together, until the junction reaches $80\,^{\circ}$C. More lanes add both power and area, so the power that the thermal budget allows also grows slightly with the lane count. With $128$ lanes, the junction reaches $82.9\,^{\circ}$C, and the SSD would throttle. Hence, we select $112$ lanes with $64$\,MB of SRAM. This design sustains $110.4$k HMul/s at $21.2$\,W and $33.8$\,mm$^2$. \S\ref{sec:eval-sens} shows performance analysis of a larger accelerator, which exceeds the thermal budget.}}

\mkrev{\mkfb{\textbf{One limb per lane.} \sysname{}-SC assigns each RNS limb of a ciphertext to its own lane, so the $\ell$ limbs of a ciphertext occupy $\ell$ independent lanes. Hence, every NTT and element-wise multiplication runs inside one lane, and no lane waits for another. The $112$ lanes form $7$ groups of $16$. We stripe the limbs of a ciphertext across the $16$ NAND channels, so one NAND-flash read delivers one limb to each lane of a group (Figure~\ref{fig:hw-arch}~\circleddcolor{i}). A group shares one banked SRAM whose crossbar serves both the NTT and base conversion. Each key switching spreads its $8.3$--$14.5$\,MB working set over $\mathit{dnum}(\ell{+}k)$ lanes, so the $112$ lanes run two to four key switchings at a time. These in-flight key switchings need at most $2.3$ limbs per lane, i.e., $38$\,MB in total, and the evaluation keys of the working level need $7$--$12$\,MB. Hence, $64$\,MB of SRAM holds both. Only base conversion needs every limb of a ciphertext. Hence, \sysname{}-SC exchanges limbs between lanes through a global interconnect.}}

\subsection{\shorten{End-to-End SSD Integration}}
\label{sec:hw-e2e}

\sysname{} sits beside the flash controllers as a programmable datapath managed by firmware on the SSD's on-board ARM cores, which we extend with
\texttt{HST-LOAD} and \texttt{HST-QUERY} commands that configure the
accelerator, issue flash reads, and return the result ciphertext. 
\fix{The \sysname{} namespace is}
bulk-loaded as sequential column extents, so firmware records only the base
address, length, and stripe geometry of each encrypted column and hence needs no page-granular address translation~\cite{dftl09}. 
\sysname{} targets read-mostly
databases\shorten{, since updating a column requires the host to re-encrypt and reload it.}
\shorten{Frequent updates are therefore out of scope, and query execution is
read-only and never triggers garbage collection.} \mkfb{Hence, \sysname{} leaves garbage collection and wear leveling to the existing firmware. The new commands need no new hardware, and the accelerator adds area and power to the SSD, which we evaluate in \S\ref{sec:eval-util}.}

\section{Methodology}
\label{sec:meth}

\mkrev{\fix{We use \mkfb{four} \mkrev{\mkfb{methods}} \mkfb{to evaluate the benefits of \sysname{}}, each for a different purpose. First, we measure the \sysname{} algorithm on real CPU and GPU systems to isolate its algorithmic benefit from any hardware support (\S\ref{sec:meth-sw}). Second, we prototype a single lane on a real FPGA-based SSD to validate functional correctness and our FTL changes (\S\ref{sec:meth-fpga}). Third, we implement\mkfb{, synthesize, and place-and-route} \mkrev{\mkfb{one lane of the accelerator in RTL, and we size the full accelerator with $7$\,nm unit costs derived from SHARP~\cite{sharp23,whet26}}} (\S\ref{sec:meth-asic}). Fourth, we evaluate \mkfb{the end-to-end performance and energy of the multi-lane accelerator against prior accelerators} with \mkrev{\mkfb{an analytical performance model}} (\S\ref{sec:meth-hw}). \mkfb{\S\ref{sec:meth-workloads} describes our workloads.}}}

\subsection{Real-System Evaluation Methodology}
\label{sec:meth-sw}

\textbf{Evaluated Systems.} We evaluate the software-based \sysname{} algorithm implemented using Lattigo v6~\cite{lattigo} and compare its performance against
the best arithmetic approach (NSHEDB~\cite{jung2026nshedb}) (\mkrev{\S\ref{sec:key-related})\mkfb{, which we implement in BGV with the same library}.} We evaluate \sysname{} on a GPU using \pw{the} Phantom-FHE library~\cite{PhantomFHE23}.  

\textbf{Real CPU and GPU system.} Table \ref{tab:config1} presents the 
\hs{CPU and GPU system configurations} used in our experiments. The CPU system comprises an AMD EPYC 7742 CPU, and the GPU system comprises an Nvidia A100 GPU. Both systems are connected to a PCIe 4.0 NVMe SSD.

\textbf{Performance Measurements.} %
\hs{We measure the execution time of homomorphic operations (excluding encryption and encoding overheads) for our baselines and \sysname{} on both CPU and GPU using performance counters.} \mkrev{\mkfb{We check the result of every run against a plaintext oracle that evaluates the same query on the unencrypted data.}}\footnote{\mkfb{We load the encrypted database in batches and overlap data transfers with homomorphic computation. For the evaluated GPU workloads, computation hides the transfer latency and determines query throughput.}}

\begin{table}[h]
   \centering
   \footnotesize
   \renewcommand{\arraystretch}{1.05}
   \resizebox{\columnwidth}{!}{
   \begin{tabular}{c|l}
   \hline
   \multirow{5}{*}{\centering \shortstack{\textbf{CPU:} \\ \textbf{AMD EPYC} \\ \textbf{7742 }} } 
   & \textit{Microarchitecture:} AMD Zen 2~\cite{suggs2020amd} \\ \cline{2-2} 
   & x86-64~\cite{jowani2010x8664,gillespie2014steam}, \textcolor{purple}{32 of 64~cores used}, out-of-order, \textcolor{purple}{2.25\,GHz (3.4\,GHz boost)}  \\ \cline{2-2}
   & \emph{L1 Data + Inst. Private Cache:} 32kB, 8-way, 64B line \\ \cline{2-2}
   & \emph{L2 Private Cache:} \textcolor{purple}{512kB, 8-way}, 64B line \\ \cline{2-2}
   & \emph{L3 Shared Cache:} \textcolor{purple}{256MB}, 16-way, 64B line \\
   \hline
   \multirow{3}{*}{\centering \shortstack{\textbf{GPU:} \\ \textbf{NVIDIA A100} } } 
   & \textit{Microarchitecture:} Ampere~\cite{choquette2021nvidia} \\ \cline{2-2} 
   & \emph{Streaming Multiprocessors:} 108 \\ \cline{2-2}
   & \emph{Memory:} \mksnp{80}~GB  \\
   \hline
   \textbf{Main Memory} & 1~TB DDR4-3200, 8~channels \\
   \hline
   \textbf{Storage (SSD)} & Samsung 980 Pro PCIe 4.0 NVMe SSD 2 TB~\cite{samsung-980pro} \\
   \hline
   \textbf{Operating System (OS)} & Ubuntu 22.04.1 LTS\\
   \hline
   \end{tabular}
   }
   \caption{\mkrev{Real CPU \mkfb{and GPU} system configuration\mkfb{s}.}}
   \label{tab:config1}
\end{table}

\subsection{FPGA Prototype and Functional Validation}
\label{sec:meth-fpga}

\begin{figure}[h]
\centering
\newlength{\protoht}\setlength{\protoht}{88pt}
\begin{subfigure}[t]{0.54\columnwidth}
  \vspace{0pt}
  \centering
  \includegraphics[height=\protoht]{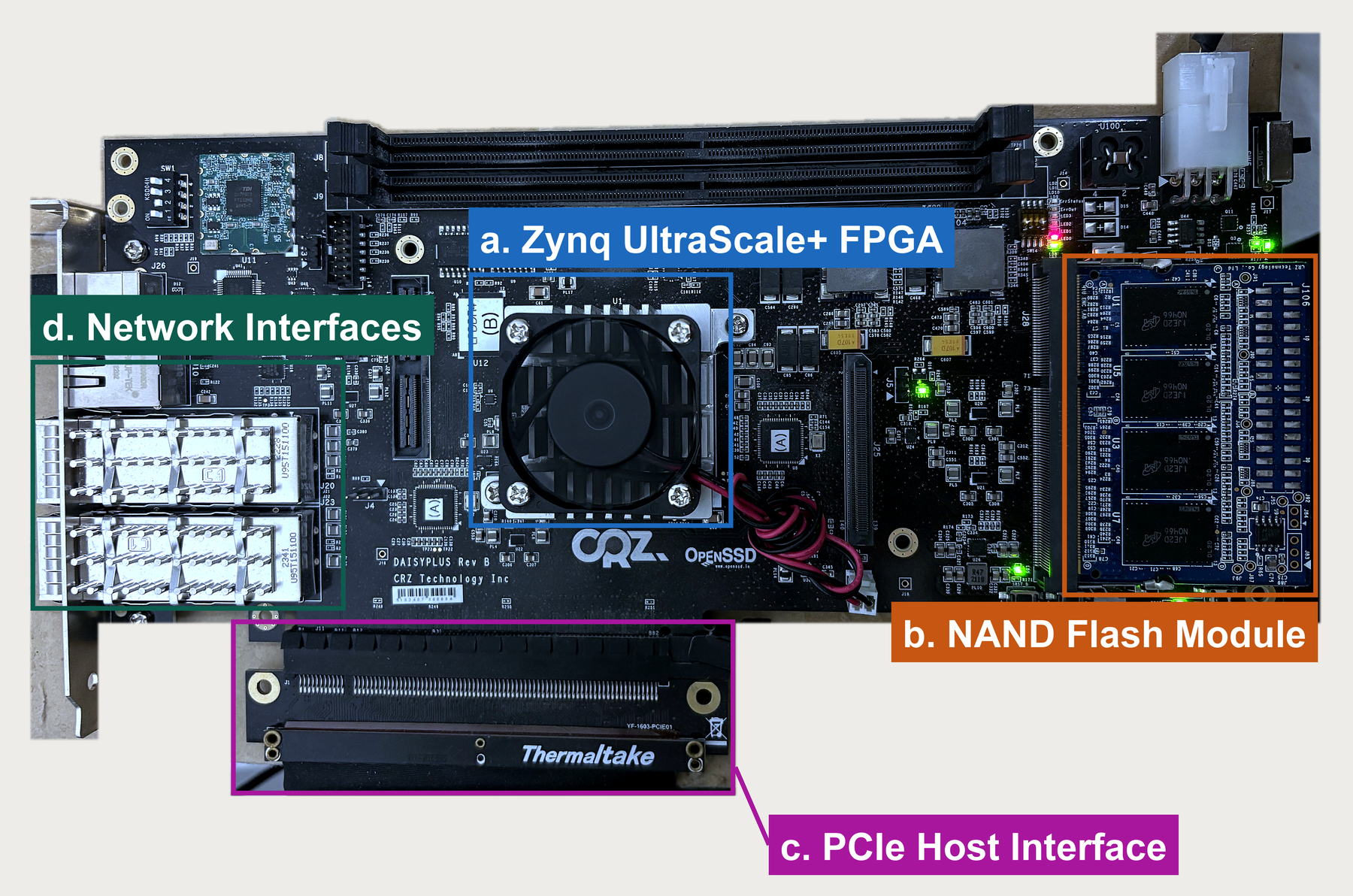}
  \caption{\shorten{DaisyPlus prototype with (a) FPGA, (b) NAND flash, and (c) PCIe.}}
  \label{fig:fpga}
\end{subfigure}\hfill
\begin{subfigure}[t]{0.44\columnwidth}
  \vspace{0pt}
  \centering
  \includegraphics[height=\protoht]{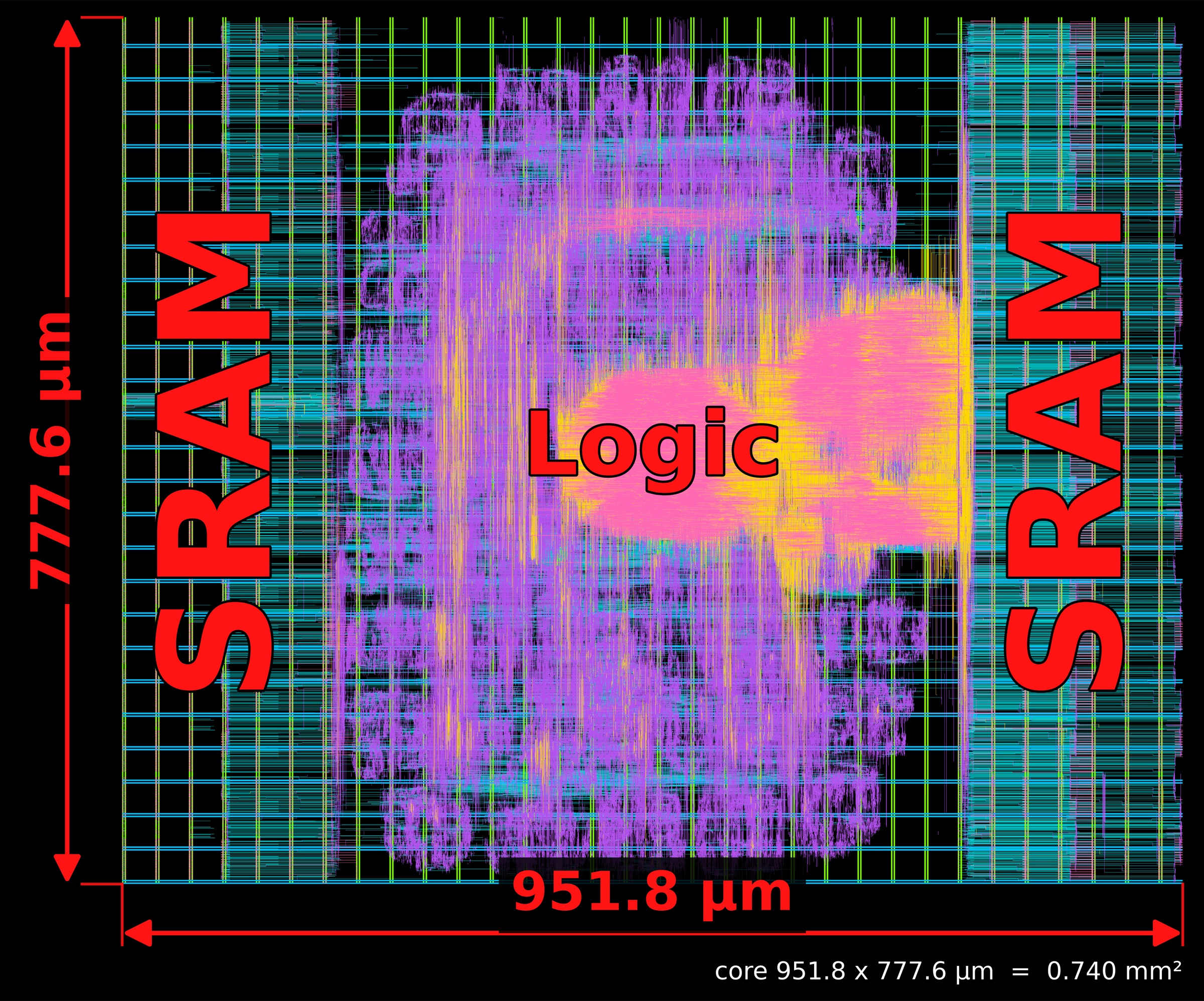}
  \caption{Single-lane $22$\,nm post place-and-route layout.}
  \label{fig:pnr}
\end{subfigure}
\caption{\sysname{} prototypes.}
\label{fig:proto}
\end{figure}

\fix{We prototype} the \sysname{} accelerator on the DaisyPlus OpenSSD~\cite{daisyplus}\mkfb{\footnote{DaisyPlus is an open-source SSD research platform. Its Zynq UltraScale+ FPGA runs the SSD controller firmware and hosts our accelerator logic, and it connects to NAND flash modules and a PCIe host interface (Figure~\ref{fig:proto}(i)).}}, instantiating a single lane (\S\ref{sec:hw-arch}) on FPGA logic connected with internal NAND flash channels via reusing AXI DMA~\fix{\cite{xilinxaxidma}}. \fix{We} evaluate TPC-H Q6 end-to-end on encrypted
data \fix{with} our \sysname{} algorithm.
Table~\ref{tab:fpga} shows the FPGA utilization, and Figure~\ref{fig:proto}(i) shows our FPGA infrastructure.  Note that the NAND flash and DRAM in this infrastructure are not
state-of-the-art, and FPGA resource constraints prevent us from instantiating
all lanes. 
\fix{Therefore, this prototype is used only to validate functional correctness against plaintext for the one-lane accelerator logic, and verifies our FTL modifications (\S\ref{sec:hw-e2e}).}

\begin{table}[h]
  \centering
  \caption{Single-lane FPGA details.}
  \label{tab:fpga}
  \scriptsize
  \setlength{\tabcolsep}{3pt}
  \setlength{\aboverulesep}{0pt}\setlength{\belowrulesep}{0pt}
  \setlength{\extrarowheight}{.2ex}
  \begin{tabular}{@{}ll|ll@{}}
  \toprule
  \multicolumn{2}{@{}c|}{\textbf{FPGA implementation}} & \multicolumn{2}{c@{}}{\textbf{Measured latency}} \\
  \midrule
  FPGA & Zynq UltraScale+ ZU17EG &  DRAM & LPDDR4-3200\\
  LUT     & 131,565 (31.1\%) & MLC NAND read (per die) & \fix{${\approx}208$\,$\mu$s/$16$\,KB} \\
  CLB FF  & 130,835 (15.4\%) & NTT ($N{=}2^{15}$)  & \fix{$6.78$\,ms} \\
  BRAM    & 523 (65.8\%)     & Tensor ($L{=}4$)    & \fix{$44.31$\,$\mu$s} \\
  DSP48E2 & 1,017 (64.0\%)   & ModDown             & \fix{$5.16$\,$\mu$s} \\
  Clock   & 66.67\,MHz       & KeySwitch           & \fix{$5.29$\,s} \\
  Module & Micron 64GB MLC & Power   & 1.71\,W        \\
  \bottomrule
  \end{tabular}
\end{table}

\subsection{\fix{ASIC Implementation}}
\label{sec:meth-asic}

We implement our proposed accelerator logic (\sysname{}-SC) in Verilog and verify it bit-exactly against golden \fix{test} \mkfb{input and output} vectors
from our software implementation. We synthesize, place, and route the design in
$22$\,nm~\cite{gf22fdx16} with \fix{\emph{Synopsys} Design Compiler and IC~Compiler~II}~\cite{synopsysdc} and scale the \mkfb{latency,} power\mkfb{,} and area results to 7nm following the methodology \fix{proposed} by prior works~\cite{stillmaker17}. Figure~\ref{fig:proto}(ii) shows the final routed design of a single lane. \mkfb{The \sysname{} accelerator achieves a clock frequency of $1$\,GHz.} \mkrev{\mkfb{To size the full $112$-lane accelerator (\S\ref{sec:hw-scaling}), we use the $7$\,nm area and power of each NTT butterfly, mMAC unit, SRAM megabyte, and crossbar that SHARP~\cite{sharp23} reports, broken down as in~\cite{whet26}.}} All SRAMs are single-ported. \mkfb{We integrate} this design with \mkfb{the} state-of-the-art SSD system \fix{described} in Table~\ref{tab:ssd-config} \mkfb{in a performance model (\S\ref{sec:meth-hw})}. \mkrev{\mkfb{We take the NAND flash organization and the controller of this enterprise SSD, and we assume that it is packaged as a computational SSD in the E3.L~2T form factor, which provides the power budget of the accelerator.}}

\begin{table}[h]
  \centering
  \caption{Target SSD specification.}
  \label{tab:ssd-config}
  \scriptsize
  \setlength{\tabcolsep}{3pt}   %
  \setlength{\aboverulesep}{0pt}\setlength{\belowrulesep}{0pt}
  \setlength{\extrarowheight}{.2ex}
  \begin{tabular}{@{}ll|ll@{}}
    \toprule
    \multicolumn{2}{@{}c|}{\textbf{SSD organization}} & \multicolumn{2}{c@{}}{\textbf{Bandwidth, Timing, and Power}} \\
    \midrule
    SSD          & SM8366 MonTitan\fix{\cite{montitan}} & Internal Channel BW       & 38.4\,GB/s \\
    Interface-1  & PCIe5.0$\times$4, NVMe2   & Internal DRAM             & DDR5-5600, 12\,GB \\
    Interface-2  & PCIe4.0$\times$4, NVMe2   & DRAM BW                   & \mkrev{45.6\,GB/s} \\
    Capacity     & 7.5\,TB (TLC)             & SSD power                 & 20\,W~\mkrev{\mkfb{\cite{mailthody2019deepstore}}} \\
    Controller   & 8$\times$A55 @1.4\,GHz    & \mkrev{Accel.\ budget}            & \mkrev{\mkfb{50\,W~\cite{kioxia-e3-wp}}} \\
    NAND Flash   & Micron B58R, 232-L        & T$_{\mathrm{NAND}}$ (TLC) & 55\,$\mu$s \\
    Configuration & 16 @ 2400\,MT/s,         & E$_{\mathrm{NAND}}$ (TLC) & $\sim$89.6\,$\mu$J/channel \\
                 & 8 chips, 8 dies, 6 planes & E$_{\mathrm{DRAM}}$       & 20\,pJ/B \\
                 & 16\,KB page size          &                           & \\
    \bottomrule
  \end{tabular}
\end{table}

\subsection{Simulation-based Evaluation Methodology}
\label{sec:meth-hw}

\textbf{Evaluated Systems.} We compare \sysname{}-SC against \mkfb{(i)} the \sysname{} algorithm running on a GPU and \mkfb{(ii)} three state-of-the-art accelerators in each processing paradigm\textcolor{purple}{, all on cold-cache scans}.

\squishlist
\item \textbf{Athena}~\cite{athena25} \textbf{(compute-centric)}, a
  host-attached B/FV and \mkrev{BGV} accelerator with an SSD (Table~\ref{tab:ssd-config}), to quantify external-I/O data
  movement.
  \item \textbf{FHENDI}~\cite{park2025fhendi} \textbf{(memory-centric)}, which computes near main memory, to expose the storage-to-memory
  bottleneck.
  \item \textbf{FHEIns}~\cite{fheins26} \textbf{(storage-centric)}, which
  places general-purpose units in the SSD controller, to isolate our
  architectural contribution.\footnote{Although some of these designs target CKKS, their units are generic across CKKS
and \mkrev{BGV,} so we use them directly. Relational queries require no BGV
bootstrapping, as the available limb count suffices and bootstrapping is prohibitively expensive.}
\squishend

\textbf{Performance Modeling.} We develop \mkrev{\mkfb{an analytical performance model. We model each prior design and validate our model against the latency numbers that its paper reports. We then}} replay
real TPC queries (homomorphic operations) on an encrypted database.  
For \sysname{}, we model our accelerator logic (\S\ref{sec:hw-arch}) from the numbers obtained from ASIC implementation (scaled at 7nm) with an in-house NAND flash model
(Table~\ref{tab:ssd-config}). 
We attach all prior works to the same SSD and two PCIe configurations (PCIe 4.0~\cite{specification2002pci} and 5.0~\cite{pcie5spec}).

\textbf{Energy Modeling.} To model energy consumption, we combine per-component power consumption with our performance models. \mkrev{\mkfb{We obtain logic and SRAM power from the $7$\,nm unit costs of \S\ref{sec:meth-asic}}}, NAND flash read power
from~\cite{ciphermatch25,flashcosmos22}, DRAM power from~\cite{drampower5,luo2023ramulator}, and
PCIe power from~\cite{pcie-2017}.

\mkrev{\mkfb{\textbf{Thermal Modeling.} We use HotSpot~6~\cite{skadron2003temperature} to estimate the junction temperature of the accelerator. The accelerator has no dedicated heat sink, so its heat flows through the drive enclosure to the inlet air. We assume a $35\,^{\circ}$C inlet~\cite{ashrae21} and an enclosure-to-air resistance $R_{\mathrm{conv}}=0.5$\,K/W, which is the cooling that a $70$\,W drive already needs to keep its NAND flash at or below $70\,^{\circ}$C~\cite{sff-ta-1023}. An accelerator with power $P$ and area $A$ then reaches $T_j = 35\,^{\circ}\mathrm{C} + 20\,\mathrm{W}\cdot R_{\mathrm{conv}} + P\,(R_{\mathrm{conv}}+R_{\mathrm{int}}(A))$, where $20$\,W is the rest of the SSD and $R_{\mathrm{int}}(A)$ is the die-to-enclosure resistance. HotSpot gives $R_{\mathrm{int}}=1.0$\,K/W at $45$\,mm$^2$ and $0.77$\,K/W at $117$\,mm$^2$, which we fit with a power law. Our design-space sweep (\S\ref{sec:hw-scaling}) requires $T_j\le80\,^{\circ}$C.}}

\subsection{Workloads}
\label{sec:meth-workloads}

We evaluate \mkrev{\mkfb{nine filter-aggregate queries from TPC-H and TPC-DS}}~\cite{tpch,tpcds} over a single denormalized fact table with \mksnp{$20$} categorical/equality columns
(\mksnp{$1$--$10$\,b}), \mksnp{$16$} numeric/range columns (\mksnp{$3$--$16$\,b}), \mksnp{and a $24$-bit payload stored as six $4$-bit digits},
dictionary-encoded and packed $2^{15}$ rows per ciphertext (\S\ref{sec:algo}). For prior work (NSHEDB~\cite{jung2026nshedb}), we use $N =2^{16}$ \textcolor{purple}{and $t=786{,}433$} as the limb size required goes beyond the maximum range of \fix{$N =2^{15}$}.
\mkrev{\mkfb{Table~\ref{tab:workloads} lists the predicate structure of each query, its limb count, and its remaining noise budget. The queries span range conjunctions (Q6), \textsc{in} with ranges (Q12, Q73), a disjunction of conjunctions (Q19), equality conjunctions (Q27, Q42, Q53), \textsc{in} with equality (Q84), and an equality core with a computed range bound (Q17). The strongest prior encrypted database, NSHEDB~\cite{jung2026nshedb}, evaluates only our four TPC-H queries and none of our five TPC-DS queries. Every query keeps $30$ bits of noise budget in software. With the $36$-bit primes of \sysname{}-SC, every query needs the same limb count as in software except Q19, which needs one more, and every query keeps at least $11$ bits, so \sysname{}-SC returns one partial sum every $1{,}024$ chunks (\S\ref{sec:algo-opt}).}}

\begin{table}[h]
  \centering
  \caption{\mkrev{\mkfb{Workloads (\textsc{eq}: equality, \textsc{in}: set membership, \textsc{rng}: range; column widths in bits). Limbs are the minimum for an exact result \textcolor{purple}{in our CPU runs}, and every \sysname{} plan stays within $18$ limbs.}}}
  \label{tab:workloads}
  \scriptsize
  \setlength{\tabcolsep}{2.5pt}
  \begin{tabular}{@{}llcc@{}}
  \toprule
  \mkrev{Query} & \mkrev{Predicates} & \mkrev{\shortstack{Limbs\\(\sysname{}/NSHEDB)}} & \mkrev{\shortstack{Noise\\budget (b)}} \\
  \midrule
  \mkrev{TPC-H Q6} & \mkrev{3 \textsc{rng} (4--12\,b)} & \mkrev{11 / 35} & \mkrev{30} \\
  \mkrev{TPC-H Q12} & \mkrev{\textsc{in} $\wedge$ \textsc{rng} (3, 12\,b)} & \mkrev{10 / 35} & \mkrev{30} \\
  \mkrev{TPC-H Q17} & \mkrev{2 \textsc{eq} $\wedge$ \textsc{rng} (5--6\,b)} & \mkrev{10 / 25} & \mkrev{30} \\
  \mkrev{TPC-H Q19} & \mkrev{\textsc{or} of 3$\times$(2 \textsc{eq}, 2 \textsc{in}, 2 \textsc{rng})} & \mkrev{14 / 31} & \mkrev{30} \\
  \mkrev{TPC-DS Q27} & \mkrev{4 \textsc{eq} (1--3\,b)} & \mkrev{7 / 24} & \mkrev{30} \\
  \mkrev{TPC-DS Q42} & \mkrev{3 \textsc{eq} (3--7\,b)} & \mkrev{10 / 25} & \mkrev{30} \\
  \mkrev{TPC-DS Q53} & \mkrev{3 \textsc{eq} (3--8\,b)} & \mkrev{10 / 25} & \mkrev{30} \\
  \mkrev{TPC-DS Q73} & \mkrev{3 \textsc{in} $\wedge$ 2 \textsc{rng} (3--5\,b)} & \mkrev{11 / 26} & \mkrev{30} \\
  \mkrev{TPC-DS Q84} & \mkrev{2 \textsc{in} $\wedge$ \textsc{eq} (3--6\,b)} & \mkrev{9 / 24} & \mkrev{30} \\
  \bottomrule
  \end{tabular}
\end{table}

Slicing keeps every predicate shallow, so \sysname{} runs at a 
shorter chain ($L{=}\mksnp{6}$--$\mksnp{17}$ vs.\ $\mksnp{22}$--$\mksnp{36}$ for NSHEDB\textcolor{purple}{ across our CPU and GPU runs}). \mksnp{Hence, \sysname{} stores the database at $L_{\text{store}}{=}17$ ($18$ limbs, \S\ref{sec:algo-opt}), whereas NSHEDB stores it at $L{=}36$ ($37$ limbs).} \mkfb{\S\ref{sec:algo-opt} discusses the resulting storage overhead.} \mkrev{\mkfb{All configurations meet $128$-bit security~\cite{HomomorphicEncryptionSecurityStandard}, i.e., $\log_2 QP$ is at most $875$ in software (a $55$-bit base prime, $45$-bit level primes, one special prime, and $L{+}1$ key-switching digits), $864$ on \sysname{}-SC ($36$-bit primes, $4$--$7$ special primes, and $2$--$3$ digits), and $1730$ for NSHEDB, against bounds of $881$ at $N{=}2^{15}$ and $1772$ at $N{=}2^{16}$.}} \textcolor{purple}{We set the parameters such that the decryption failure probability is zero.}

\section{Evaluation}
\label{sec:eval}

\subsection{Software Algorithm Performance}
\label{sec:eval-sw}

\begin{figure}[h]
\centering
\includegraphics[width=\linewidth]{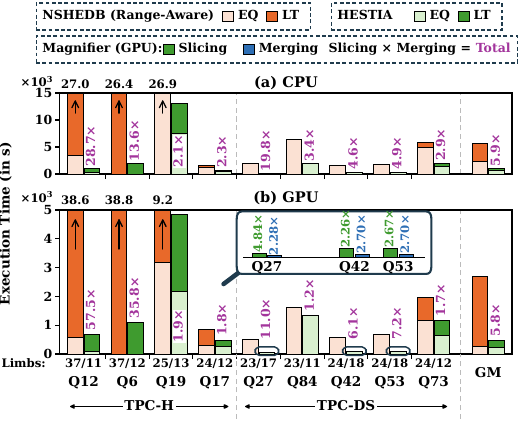}
\caption{\shorten{Execution time (in s\mksnp{, 80M rows}) of the software algorithm\mksnp{ on (a) CPU and (b) GPU. Purple numbers show the speedup of \sysname{} over NSHEDB}. \textcolor{purple}{Numbers below (b) give the limbs (NSHEDB/\sysname{}) of the GPU runs.}}}
\label{fig:eval-sw}
\end{figure}

Figure~\fix{\ref{fig:eval-sw}} presents the end-to-end execution time across \mksnp{nine} TPC queries, on the CPU (top) and GPU (bottom)\mksnp{, for NSHEDB (range-aware)~\cite{jung2026nshedb} and \sysname{}. For each query, \sysname{} runs the plan that our cost model picks, either slicing only or slicing with merging (\S\ref{sec:algo-opt}). Each bar stacks} the \mkfb{homomorphic} equality (EQ) and range (LT) contributions. \mksnp{On the GPU, the cost model merges three queries (Q27, Q42, and Q53). For these queries, a magnifier splits the speedup into its slicing and merging parts.} \mkrev{\mksnp{Both systems evaluate private queries (i.e., an encrypted database and encrypted query constants) and compute exact aggregates, and we exclude encryption time.} \mkrev{\mkfb{Each average is the geometric mean of the per-query speedups.}}\footnote{The online merge (plaintext-weighted shifts and additions, no $\mathrm{HMul}$), the mask combine ($\mathrm{AND}$-tree), and \emph{COUNT}/\emph{SUM} aggregation together contribute $<3\%$ of end-to-end latency, so we fold them into our reported totals.}} We make \mksnp{three} key observations.

\squishlist
\item \textbf{First}, \sysname{} \mksnp{with slicing only} outperforms the
NSHEDB (range-aware) baseline~\cite{jung2026nshedb} on every query, by \mksnp{$2.1$--$28.7\times$ (\mkrev{\mkfb{$5.9\times$}}} on
average) on the CPU and by \mksnp{$1.2$--$57.5\times$ (\mkrev{\mkfb{$4.2\times$}}} on average) on the GPU. \mkrev{\mkfb{This gain relies on our rotation-free layout, because it combines the digit results without the rotations that IZ needs (\S\ref{sec:algo-split}).}}
\item \mksnp{\textbf{Second}, the slicing speedup grows with the width of the queried range. NSHEDB evaluates each private range comparison as one polynomial whose degree grows exponentially with the column width, so wide ranges force it to deep parameters ($35$--$37$ limbs on Q12 and Q6). In contrast, \sysname{}'s digit slicing makes the comparison cost grow linearly with the column width, so the same queries need only $10$--$12$ limbs, yielding the largest speedups \mkrev{($13.6$--$57.5\times$\mkfb{ across both platforms}).} Queries dominated by equalities or narrow ranges (Q17, Q19, Q73, and Q84\textcolor{purple}{, and on the GPU also Q42 and Q53 before merging}) gain \mkrev{\mkfb{the least} ($1.2$--$3.4\times$\mkfb{ across both platforms}),} since \mkrev{\mkfb{NSHEDB evaluates equalities with the fixed-cost Fermat test and narrow ranges with low-degree polynomials}}.}
\item \textbf{\mksnp{Third}}, the \mksnp{merging speedup} is hardware-dependent. \mksnp{\mkfb{A merged block runs its Fermat zero-test at a high level, whereas sliced digits run at low levels. Hence, merging pays off only when an $\mathrm{HMul}$ at a high level is not much slower than at a low level.} On the CPU, the latency of one $\mathrm{HMul}$ grows by $23\times$ from the lowest to the highest level\mkfb{. This is because the CPU processes the limbs of a ciphertext one after another, and the key-switching work grows faster than the limb count. As a result,} the deep Fermat zero-test of a merged block never pays off. The cost model keeps every query sliced, and the merging speedup is $1.0\times$. On the GPU, the same latency grows by only $4.5\times$\mkfb{. This is because the GPU processes all limbs of a ciphertext in parallel, and a low-level ciphertext has too few limbs to fill the GPU. Hence, a low-level $\mathrm{HMul}$ is not much faster than a high-level one, and} the cost model merges \mkrev{\mkfb{the queries that test only equality predicates}} (Q27, Q42, and Q53). Merging speeds up these three queries by a further $2.3$--$2.7\times$, raising their end-to-end speedups from $4.8$/$2.3$/$2.7\times$ to $11.0$/$6.1$/$7.2\times$, and raises the average GPU speedup from \mkrev{\mkfb{$4.2\times$ to $5.8\times$}}. Overall, \sysname{} improves performance by \mkrev{\mkfb{$5.9\times$ on the CPU (all from slicing) and by $5.8\times$ on the GPU ($4.2\times$ with slicing only)}}.}
\squishend

\begin{summarybox}
\mkfb{\textbf{Summary.} \sysname{} provides significant speedups over the strongest exact baseline, NSHEDB (range-aware), on both the CPU and the GPU, while it remains query-agnostic and \mkrev{\mkfb{uses one fixed digit domain for every column instead of one polynomial per column domain}}. Native NSHEDB is \mkrev{\mkfb{never faster than}} NSHEDB (range-aware) (Figure~\ref{fig:baseline-profile}), so \sysname{} outperforms it by an even larger margin.}
\end{summarybox}

\subsection{Comparison of Hardware Utilization }
\label{sec:eval-util}

Table~\ref{tab:fhe-accel} compares \sysname{} \mkfb{(with its in-storage accelerator,} \sysname{}-SC) with five state-of-the-art FHE
accelerators. CraterLake~\cite{craterlake22}, SHARP~\cite{sharp23}, and Athena~\cite{athena25} are HBM-backed ASICs tuned for bootstrapping\mkrev{. They provide large on-chip SRAM (e.g., $180$--$256$\,MB in SHARP and CraterLake) and high NTT
throughput,} whereas \sysname{} \mkfb{uses} a throughput-oriented approach \mkrev{\mkfb{with $112$ lanes and $64$\,MB of SRAM}}. 
FHENDI~\cite{park2025fhendi} moves compute
near-DRAM, and FHEIns~\cite{fheins26} \textcolor{purple}{accelerates homomorphic kernels for database search inside an SSD}. \sysname{} does not require bootstrapping, so unlike Athena it needs no
functional-reduction unit ($42.6$\,mm$^2$/$89$\,W in Athena alone). \mkrev{\mkfb{\sysname{} pairs each NTT butterfly with one modular multiply-accumulate (mMAC) unit, so the NTT and the base conversion (BConv) and element-wise work of a key switching overlap.}}
These choices make \sysname{}
\mkrev{\mkfb{$1.3$--$6.9\times$ smaller \textcolor{purple}{(counting one FHENDI die)} and $2.0$--$30\times$ lower power}} while computing on the
SSD's internal bandwidth.

\begin{table}[h]
\centering
\caption{\mkrev{\mkfb{Resources of FHE accelerators. On-chip Cap is $X{+}Y$\,MB (working set $+$ keys); w/c is words per cycle; M/A are modular multipliers/adders; n.r.\ is not reported.}}}
\label{tab:fhe-accel}
\scriptsize
\setlength{\tabcolsep}{3pt}\renewcommand{\arraystretch}{1.0}
\setlength{\aboverulesep}{0pt}\setlength{\belowrulesep}{0pt}
\setlength{\extrarowheight}{.2ex}
\resizebox{\columnwidth}{!}{%
\begin{tabular}{@{}l|ccc|cc|c@{}}
\toprule
Resource & CLake & SHARP & Athena & FHENDI & FHEIns & \textbf{\sysname{}-SC} \\
\midrule
Word (bit)         & 28 & 36 & 32 & 51 & $>$40 & \mkrev{36} \\
Freq (GHz)         & 1 & 1 & 1 & 1 & 1 & 1 \\
\# lanes           & 2048 & 1024 & 2048 & 2048$^{d}$ & \mkrev{640} & \mkrev{112} \\
DRAM type          & HBM2E & HBM & HBM2E & HBM3E & LPDDR5 & DDR5 \\
DRAM Cap (GB)      & 16 & 16 & 16 & 32 & 8 & 12 \\
Off-chip BW (TB/s) & 1 & 1 & 1 & --$^{d}$ & .051 & \mkrev{.046} \\
On-chip Cap (MB)   & 256+26 & 180+18 & 45+15 & 2$^{d}$ & \mkrev{28+13}$^{a}$ & \mkrev{64$^{s}$} \\
On-chip BW (TB/s)  & 84 & 36+36 & 180 & DRAM$^{d}$ & n.r. & \mkrev{32} \\
\midrule
NoC BW (w/c) & 8192 & 1024 & n.r. & n.r. & n.r. & \mkrev{1792$^{s}$} \\
NTTU TP (w/c)      & 4096 & 1024 & 2048 & 2048 & \mkrev{640} & \mkrev{1792} \\
BConvU/lane        & 60MAC & 16MAC & 16MAC & \mkrev{CU}$^{d}$ & \mkrev{0.03}$^{a}$ & \mkrev{16MAC}\\
Elem./lane         & 5M5A & 4M2A & 16M16A & 4M4A & 0.06MODU$^{a}$ & \mkrev{16M16A$^{s}$} \\
\midrule
Residency          & HBM & HBM & HBM & HBM3E & NAND & NAND \\
Power (W)          & 207 & 94.7 & 148 & \mkrev{629}$^{d}$ & \mkrev{41.4} & \textbf{\mkrev{21.2}} \\
Area (mm$^2$)      & 222.7 & 178.8 & 116.4 & \mkrev{232.2}$^{d}$ & \mkrev{43.7} & \textbf{\mkrev{33.8}} \\
\bottomrule
\end{tabular}}
\vspace{1pt}
{\raggedright\scriptsize
\mkrev{\mkfb{$^{d}$FHENDI computes in HBM3E (no scratchpad or off-chip link); lanes and area per die, power for $8$ dies; BConv runs on its compute units (CU)~\cite{park2025fhendi}.}}\\
\mkrev{\mkfb{$^{a}$FHEIns on a $16$-channel SSD: \textcolor{purple}{four $7$\,MB channel-level accelerators that scan the database and one $13$\,MB SSD-level accelerator that aggregates their results, each of $128$ lanes}; power and area from its Table~II.}}\\
\mkrev{\mkfb{$^{s}$HESTIA-SC: one $64$\,MB pool holds the working set and keys; a global interconnect exchanges limbs for BConv; mMAC units do BConv and element-wise work.}}\par}
\end{table}

\mkrev{\mkfb{\textbf{Area and Power Overhead.} \sysname{}-SC occupies $33.8$\,mm$^2$ and dissipates $21.2$\,W in $7$\,nm. It is $1.3$--$6.9\times$ smaller and draws $2.0$--$30\times$ less power than the other accelerators in Table~\ref{tab:fhe-accel} ($44$--$232$\,mm$^2$ and $41$--$629$\,W\textcolor{purple}{, with the area of one FHENDI die and the power of all eight}), and its junction stays at $78.7\,^{\circ}$C, within the thermal budget of the SSD (\S\ref{sec:hw-scaling}). SRAM dominates area. The $64$\,MB of SRAM take $23.9$\,mm$^2$, and the $112$-lane$\times16$-NPE datapath with its mMAC units takes $9.8$\,mm$^2$. The datapath consumes $16.9$\,W, and SRAM consumes $4.3$\,W.}}

\mkfb{\textbf{Comparison with FHEIns.} FHEIns~\cite{fheins26} also computes inside the SSD, but it differs from \sysname{}-SC in \textcolor{purple}{two} fundamental ways. First, \textcolor{purple}{FHEIns accelerates homomorphic kernels for database search, and its published workloads (e.g., PIR and similarity scoring)} mostly multiply plaintexts with ciphertexts. Hence, it provisions $8$ modular multiplication units but only $4$ NTT and $4$ base-conversion engines per accelerator. In contrast, \sysname{}-SC targets relational predicates, which multiply two ciphertexts and need a key switching for each multiplication. Hence, every \sysname{}-SC lane has \mkrev{\mkfb{$16$ NTT butterflies and $16$ mMAC units}}, and \mkrev{\mkfb{base conversion exchanges limbs between lanes through a global interconnect}} (\S\ref{sec:hw-scaling}). Second, FHEIns gives each of its four channel-level accelerators a private $7$\,MB scratchpad and spills their key switchings to DRAM, whereas \sysname{}-SC sizes its \mkrev{\mkfb{$64$\,MB of SRAM to hold the in-flight key switchings and the evaluation keys}}. \textcolor{purple}{FHEIns also uses the approximate CKKS scheme, but our evaluation runs the exact \sysname{} BGV algorithm on both accelerators, so the scheme does not affect the comparison.} \S\ref{sec:eval-hw} shows the performance impact of these differences.} 

\begin{figure*}[t]
\centering
\includegraphics[width=\linewidth]{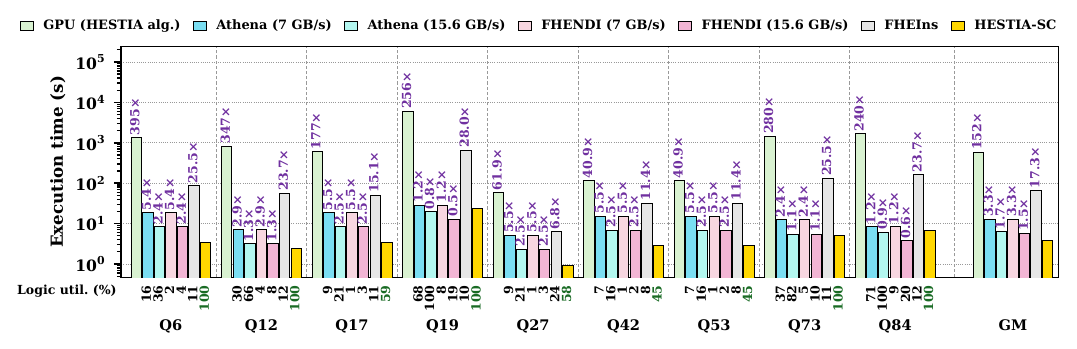}
\caption{\mkrev{\mkfb{Execution time (in s, log scale) of the \sysname{} algorithm on each hardware design. Purple numbers give the speedup of \sysname{}-SC over each design, and the numbers below the bars give logic utilization (\%). GM is the geometric mean.}}}
\label{fig:eval-hw}
\end{figure*}

\subsection{Simulation-Based Hardware Performance Analysis}
\label{sec:eval-hw}

Figure~\ref{fig:eval-hw} presents the execution time analysis of all prior works \mkfb{running the \sysname{} algorithm on} \mkrev{\mkfb{all nine TPC queries. Each average is the geometric mean of the per-query speedups. \sysname{}-SC is $152\times$ faster than the GPU running the same algorithm, and it uses $71\%$ of the NAND flash bandwidth on average ($22$--$100\%$ per query). Every query scans whole columns, so the execution time of every system grows linearly with the number of rows\textcolor{purple}{. Hence, once the scanned columns exceed host memory (\S\ref{sec:motiv}), these speedups do not depend on the database size}.}} \pw{We} make \mksnp{four} key observations.

\squishlist
\item \mkrev{\mkfb{\textbf{First}, reading ciphertexts inside the SSD makes \sysname{}-SC faster than the host-attached accelerators on average. \sysname{}-SC outperforms Athena~\cite{athena25} and FHENDI~\cite{park2025fhendi} by $3.3\times$ when they are fed over a $7$\,GB/s link, and by $1.65\times$ and $1.5\times$ (up to $2.5\times$) when they are fed over a $15.6$\,GB/s link. On queries that read many ciphertexts but need little compute (Q6, Q17, Q27, Q42, and Q53), PCIe bounds both baselines, and their logic utilization is only $1$--$36\%$. However, on the compute-heavy queries Q19 and Q84, the power and thermal budget of the drive limits the compute of \sysname{}-SC, which becomes compute-bound, and the larger datapath of FHENDI makes FHENDI up to $1.8\times$ faster. \S\ref{sec:eval-sens} shows that a larger \sysname{}-SC would not close this gap, because it exceeds this budget.}}
\item \mkrev{\mkfb{\textbf{Second}, \sysname{}-SC outperforms FHEIns~\cite{fheins26} by $17.3\times$ on average, even though FHEIns also computes inside the SSD. In every query, the key-switching working set ($8.3$--$14.5$\,MB) exceeds the $7$\,MB scratchpad of an FHEIns channel-level accelerator. Hence, every key switching spills to the $51.2$\,GB/s LPDDR5 DRAM that all FHEIns accelerators share. This spill traffic takes $6.8$--$125\times$ longer than reading the database from NAND flash memory. As a result, DRAM bandwidth bounds FHEIns, and FHEIns utilizes only $8$--$24\%$ of its logic (Figure~\ref{fig:eval-hw}). In contrast, the $64$\,MB SRAM of \sysname{}-SC holds the in-flight key switchings and the evaluation keys, so \sysname{}-SC utilizes $45$--$100\%$ of its logic.\textcolor{purple}{ SRAM residency explains most, but not all, of this gap. If we pool the $41$\,MB of SRAM of all five FHEIns accelerators into one scratchpad, FHEIns no longer spills, yet \sysname{}-SC remains $2.1\times$ faster on average ($1.3$--$2.8\times$ per query) while drawing half the power, because it provides $2.8\times$ the NTT throughput of FHEIns (Table~\ref{tab:fhe-accel}).}}}

\item \mkrev{\mkfb{\textbf{Third}, the advantage of \sysname{}-SC over FHEIns grows with query depth, from $6.8\times$ on Q27, our shallowest query, to $28.0\times$ on Q19, our deepest query. This is because a deeper query keeps more limbs per ciphertext, so its key-switching working set grows from $8.3$ to $14.5$\,MB. The spill of FHEIns grows with the working set, whereas the SRAM of \sysname{}-SC still holds it. This matters because deep queries dominate real suites. For example, Q19 alone accounts for $46\%$ of the execution time of \sysname{}-SC.}} 
\item \mksnp{\textbf{Fourth}, whether \sysname{}-SC merges \mkfb{sliced digits} depends on the workload. For a single query, the cost model keeps every query sliced, because \mkrev{\mkfb{the queries that can merge (Q27, Q42, and Q53) are bound by the NAND flash bandwidth on \sysname{}-SC,}} and a merged plan reads $1.5$--$2.1\times$ more bytes. When several queries share one scan, \sysname{}-SC becomes compute-bound, so merging pays off. For example, with four queries per scan, merging speeds up Q42 and Q53 by \mkrev{\mkfb{$1.20\times$, and with eight queries by $1.42\times$}}.}

\squishend

\begin{summarybox}
\mkrev{\mkfb{\textbf{Summary.} Reading ciphertexts at the internal NAND flash bandwidth makes \sysname{}-SC faster than the host-attached accelerators on average, because they wait on PCIe. Holding the whole key-switching working set in on-chip SRAM makes \sysname{}-SC faster than FHEIns, which spills to DRAM, and this advantage grows with query depth.}}
\end{summarybox}

\subsection{Energy Consumption Analysis}
\label{sec:eval-energy}

\begin{figure}[h]
\centering
\includegraphics[width=\linewidth]{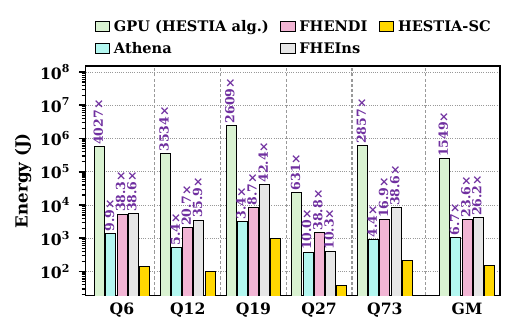}
\caption{\mkrev{\mkfb{End-to-end energy consumption (in J, log scale) for five representative queries, with Athena and FHENDI fed over a $15.6$\,GB/s link. Purple numbers give the energy reduction of \sysname{}-SC. GM is the geometric mean over all nine queries.}}}
\label{fig:eval-energy}
\end{figure}

Figure~\ref{fig:eval-energy} presents the energy consumption of \sysname{}\mkfb{-SC}. \mkrev{\mkfb{We observe that \sysname{}-SC reduces energy consumption by $23.6\times$ on average over the best-performing baseline (FHENDI with a $15.6$\,GB/s link), by $6.7\times$ over Athena with the same link, and by $26.2\times$ over FHEIns. Each average is the geometric mean of the per-query reductions.}} \mkfb{\mkrev{\mkfb{This is because \sysname{}-SC draws far less power \textcolor{purple}{and finishes sooner on most queries}, whereas the host-attached accelerators keep drawing their full power while they wait for ciphertexts on PCIe.}}} \mkrev{\mkfb{In addition, \sysname{}-SC draws only $21.2$\,W, $7\times$ less than Athena and $30\times$ less than FHENDI.}}

\subsection{\mkrev{\mkfb{Sensitivity Studies}}}
\label{sec:eval-sens}

\begin{figure}[h]
  \centering
  \includegraphics[width=\linewidth]{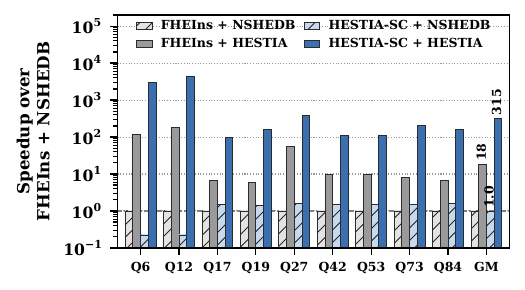}
  \caption{\mkrev{\mkfb{Speedup of FHEIns and \sysname{}-SC, each running the NSHEDB and the \sysname{} algorithm, over FHEIns running NSHEDB (log scale). GM is the geometric mean.}}}
  \label{fig:sens-alg}
\end{figure}

\mkrev{\mkfb{\textbf{Effect of the query algorithm.} The benefit of in-SSD acceleration depends on whether the key-switching working set fits in on-chip SRAM. To isolate the effects of the query algorithm and the accelerator, we run NSHEDB~\cite{jung2026nshedb} and \sysname{} on both FHEIns~\cite{fheins26} and \sysname{}-SC. Figure~\ref{fig:sens-alg} normalizes each configuration to FHEIns running NSHEDB. We report geometric means of per-query speedups and make two key observations.}}

\squishlist
\item \mkrev{\mkfb{\textbf{First}, deep predicates make both accelerators DRAM-bound. With NSHEDB, \sysname{}-SC achieves $0.98\times$ the performance of FHEIns on average. NSHEDB's deep predicates require ciphertexts with ring dimension $N=2^{16}$ and long modulus chains. The resulting key-switching working sets exceed the available on-chip SRAM, so both accelerators depend on the SSD's internal DRAM bandwidth.}}
\item \mkrev{\mkfb{\textbf{Second}, shallower predicates improve both accelerators, and SRAM residency amplifies the improvement on \sysname{}-SC. Replacing NSHEDB with \sysname{} improves performance by $18.2\times$ on FHEIns and by $323\times$ on \sysname{}-SC, each relative to the same accelerator running NSHEDB. \sysname{}'s shallower predicates reduce the key-switching working set enough to fit in \sysname{}-SC's on-chip SRAM. FHEIns continues to spill key-switching data to internal DRAM (\S\ref{sec:eval-hw}). With both accelerators running \sysname{}, \sysname{}-SC outperforms FHEIns by $17.3\times$ on average.}}
\squishend

\begin{summarybox}
\mkrev{\mkfb{\textbf{Summary.} We conclude that predicate depth determines how effectively an in-SSD accelerator can use its compute resources. Shallower predicates reduce the working set, and \sysname{}-SC provisions enough on-chip SRAM to keep that working set resident during key switching.}}
\end{summarybox}

\begin{figure}[h]
  \centering
  \includegraphics[width=\linewidth]{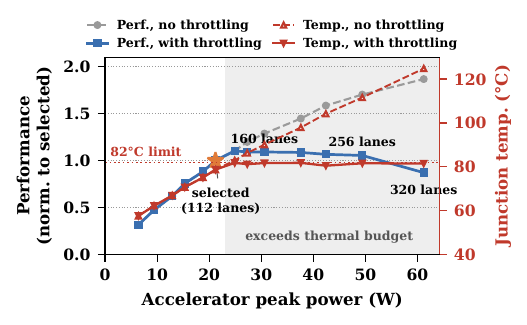}
  \caption{\mkrev{\mkfb{\textcolor{purple}{Performance on the nine TPC queries (left axis) and junction temperature of the hottest query (right axis) of} larger \sysname{}-SC designs, \textcolor{purple}{with performance} normalized to the selected design ($112$ lanes, $21.2$\,W), with and without SSD thermal throttling. The shaded region exceeds the thermal budget.}}}
  \label{fig:sens-power}
\end{figure}

\mkrev{\mkfb{\textbf{Effect of accelerator power.} Adding lanes increases compute throughput, but the SSD must sustain enough NAND flash bandwidth to supply those lanes. Figure~\ref{fig:sens-power} varies the lane count and scales SRAM capacity with the lane count. The figure reports performance \textcolor{purple}{on the nine TPC queries (total execution time)} relative to the selected $112$-lane, $21.2$\,W design, \textcolor{purple}{and the junction temperature of the hottest query,} with and without thermal throttling. We model the SSD firmware as disabling NAND flash channels until the junction temperature returns to $82\,^{\circ}$C~\cite{wdthrottle21}. Disabling channels lowers both the NAND flash bandwidth and the power of the drive. Our model assigns $12$ of the SSD's $20$\,W to its $16$ NAND flash channels and assumes that leakage accounts for $25\%$ of accelerator power. We make two key observations.}}

\squishlist
\item \mkrev{\mkfb{\textbf{First}, adding lanes improves performance when the SSD sustains NAND flash bandwidth. Without thermal throttling, the $256$-lane design achieves $1.70\times$ the performance of the selected design at $49.4$\,W.}}
\item \mkrev{\mkfb{\textbf{Second}, thermal throttling limits the benefit of adding lanes by reducing the bandwidth available to them. With throttling, the designs above the thermal budget improve performance by at most $10\%$. The $256$-lane design achieves only $1.05\times$ the performance of the selected design while drawing $2.3\times$ the accelerator power. The firmware disables an average of $4.8$ of the $16$ NAND flash channels, leaving lanes waiting for ciphertexts. At $61.2$\,W, \textcolor{purple}{the $320$-lane design exceeds the $50$\,W accelerator budget (\S\ref{sec:hw-scaling}), and} throttling makes \textcolor{purple}{it} $13\%$ slower than the selected design.}}
\squishend

\begin{summarybox}
\mkrev{\mkfb{\textbf{Summary.} We conclude that the useful lane count depends on how much NAND flash bandwidth the SSD can sustain within its thermal budget. Once the firmware disables flash channels, the remaining bandwidth can leave the additional lanes idle.}}
\end{summarybox}

\section{\mkrev{\mkfb{Discussion and Limitations}}}
\label{sec:limits}

\mkrev{\mkfb{\textbf{Scaling to multiple SSDs.} \sysname{}-SC scales out at low cost, because every added drive brings its own NAND flash bandwidth and its own accelerator. A database that exceeds one drive is partitioned by rows across the SSDs. Every predicate is row-local, so the drives exchange no masks or intermediate ciphertexts. Each drive returns only its partial-sum ciphertexts (\S\ref{sec:algo-opt}), and the host server adds them, or forwards them to the client once the sum could exceed the plaintext modulus. Hence, the external traffic per query stays at a few ciphertexts per drive, independent of the database size. Each drive is also efficient per watt. One SSD with \sysname{}-SC draws $41.2$\,W, including the $20$\,W of the drive, whereas FHENDI and Athena draw $649$ and $168$\,W with their SSD. Hence, \sysname{}-SC completes $23.6\times$ and $6.7\times$ more queries per joule on average (\S\ref{sec:eval-energy}). For example, $16$ \sysname{}-SC drives draw about as much power as one FHENDI system, and they scan the database at $16\times38.4{\approx}614$\,GB/s of internal NAND flash bandwidth, whereas a host-attached accelerator stays limited by its own PCIe link.}}

\mkrev{\mkfb{\textbf{Query scope.} \sysname{} evaluates filter-aggregate queries, i.e., conjunctions and disjunctions of equality, membership, and range predicates over dictionary-encoded columns of known size. \textcolor{purple}{Joins, sorting, and top-$k$ queries are out of scope. They return encrypted tables rather than aggregates and require homomorphic sorting or join circuits, which Engorgio provides for approximate CKKS evaluation~\cite{engorgio25}. Extending \sysname{}'s digit layout to these operations is future work.}}}

\mkrev{\mkfb{\textbf{Read-mostly data.} Updating a column requires the client to re-encrypt and reload it. Hence, \sysname{} targets read-mostly analytical databases and leaves garbage collection and wear leveling to the existing SSD firmware (\S\ref{sec:hw-e2e}).}}

\section{Other Related Work}
\label{sec:related}

\mkrev{\mkfb{To our knowledge, \sysname{} is the first work that co-designs an exact homomorphic query algorithm with an in-storage accelerator, so that relational queries run inside the SSD that holds the encrypted database. We compare \sysname{} against the closest encrypted query engines and storage-centric HE designs in \S\ref{sec:key-related}. We briefly discuss other related works in five areas.}}

\mkrev{\mkfb{\noindent\textbf{Encrypted Databases.} Prior encrypted databases~\citeENCDB{} evaluate SQL predicates with exact (e.g.,~\cite{jung2026nshedb,HE3DB23,HEDA22}) or approximate (e.g.,~\cite{engorgio25,zhang2024arcedb}) HE, and they extend exact evaluation to string search~\cite{BI20HEStringSearch}. Prior works also compare encrypted integers digit by digit over finite fields~\cite{tan2021pdq,cheon2015search,iz21} and pack several attributes into one plaintext to answer conjunctive equality queries~\cite{saha2017pcq}. \sysname{} builds on these ideas and differs in two ways. It stores every column in one sliced layout and decides per query and per platform whether to merge equality tests, and it co-designs this choice with an in-storage accelerator.}}

\mkrev{\mkfb{\noindent\textbf{HE Schemes and Libraries.} Prior works optimize the B/FV~\citeBFV{} and CKKS~\citeCKKS{} schemes through cross-scheme frameworks~\cite{KimPolyakovZucca21}, RNS variants~\cite{halevi2019improved,bajard2016full}, and faster bootstrapping~\cite{CHKKS18Bootstrap,BP23DemystifyBoot}, as implemented in CPU and GPU libraries~\cite{sealcrypto,lattigo,polyakov2017palisade}. These works speed up each homomorphic operation. \sysname{} reduces the number of operations and the size of each ciphertext, so it can use any of these libraries.}}

\mkrev{\mkfb{\noindent\textbf{Private Information Retrieval.} PIR hides \emph{which record} a client fetches rather than which predicate it evaluates. Prior works reduce its cost~\cite{SealPIR18,OnionPIR21,Spiral22}, extend it to keyword lookup~\cite{pantheon22}, and accelerate it on GPUs~\cite{gpir26} and inside computational storage~\cite{inspire22,smartpir25,conflux26}. A PIR query is a shallow selection-vector inner product, so it neither expresses predicates over attribute values nor pays the key-switching cost that dominates them.}}

\mkrev{\mkfb{\noindent\textbf{HE Acceleration.} Prior works accelerate HE~\citeHEACCEL{} on GPUs~\cite{Badawi18GPUFV,Jung21CKKS100x,TensorFHE23HPCA,Wang23HEBooster,HierarchicalGPUFHE26ISCA,GPUFHEFramework26ASPLOS}, FPGAs~\cite{HEAX20,RoyTuran19HPCA,poseidon23}, ASICs~\cite{bts22,ark22,basalisc23}, and processing-in-memory systems~\cite{CryptoPIM20,gupta2022memfhe,zhou2025fhemem}. These designs sit across PCIe or the memory bus from the SSD, so datasets larger than main memory still stream from storage~\cite{BleakFutureStorageFHE25APPT}, and the ASICs spend large on-chip SRAM on bootstrapping working sets. \sysname{} needs no bootstrapping and computes where the encrypted database resides.}}

\mkrev{\mkfb{\noindent\textbf{Near-Data Processing.} A large body of work reduces the data movement between memory, storage, and processors~\citePIMDATAMOVE{} by computing near or inside memory~\citesetAL{} and inside storage~\citeSTORISP{}, e.g., in-storage~\cite{insider19,ghiasi2022genstore,lee2020smartssd} and in-flash processing~\cite{flashcosmos22,parabit21,AresFlash24}, on unencrypted data. Trusted execution environments for in-storage computing (e.g., IceClave~\cite{kang-micro-2021}) protect data under a weaker trust model that trusts the SSD hardware. \sysname{} brings storage-centric computing to HE-based analytics, and it never exposes plaintext to the SSD.}}

\section{Conclusion}
\label{sec:conclusion}

\mkrev{\mkfb{We present \sysname{}, a storage-centric algorithm-hardware co-design for exact relational queries on homomorphically encrypted databases. Its key insight is that the multiplicative depth of a predicate sets not only its compute cost, but also the encryption parameters, the size of every ciphertext, and the key-switching working set, so shallow predicates make in-storage execution practical. \sysname{} combines an algorithm and an in-SSD accelerator. The algorithm slices wide columns into small digits before encryption, which keeps range predicates shallow, and it merges equality tests at runtime when a platform-aware cost model predicts a gain. The accelerator streams ciphertexts at the internal NAND flash bandwidth and holds the key-switching working set in on-chip SRAM, within the power and thermal budget of the SSD. Our evaluation on nine TPC-H and TPC-DS filter-aggregate queries shows that \sysname{} improves performance over \textcolor{purple}{state-of-the-art exact software} by $5.9\times$ on a CPU and $5.8\times$ on a GPU, and that its in-SSD accelerator further improves performance by $152\times$ over the GPU and by $1.5\times$ over the best-performing prior accelerator on average, while it reduces energy consumption by $23.6\times$. We hope that \sysname{} encourages future work to co-design encrypted query algorithms with the storage systems that hold the data.}}

\bibliographystyle{IEEEtran}
\bibliography{refs-merged}

\end{document}